\documentclass{aa}  

\usepackage{xcolor}
\usepackage{graphicx}
\usepackage{txfonts}
\usepackage{placeins}

\usepackage{hyperref}

\begin{document} 

\title{Planet formation in compact disks around low-mass M dwarfs: super-Earths abundance and giant planets scarcity}
\titlerunning{Insights from planet formation around late M dwarfs}
   \subtitle{}

   \author{M. Sanchez \thanks{Corresponding author \email{sanchezma@mps.mpg.de}}
          \inst{1,2}
          \and
          N. van der Marel\inst{1}
          \and
          M. Lambrechts\inst{3}
         \and
          G. D. Mulders \inst{4}
          }
 \institute{Leiden Observatory, Leiden University, P.O. Box 9513, 2300 RA Leiden,
The Netherlands
            \and
         Max-Planck-Institut für Sonnensystemforschung, Justus-von-Liebig-Weg 3, 37077 Göttingen, Germany
           \and
           Center for Star and Planet Formation, Globe Institute, University of Copenhagen, Øster Voldgade 5–7, 1350 Copenhagen, Denmark
\and
Instituto de Astrofísica, Pontificia Universidad Católica de Chile, Av. Vicuña Mackenna 4860, 7820436 Macul, Santiago, Chile}

   \date{Received 10 June 2026 / Accepted 1 December 2026}

 
  \abstract
  {Understanding the diverse exoplanet demographics around very low-mass stars requires considering their compact disks, as key planet formation processes depend sensitively on disk properties.}
   {We investigate planet formation around a 0.1\,M$_\odot$ star in compact dust disks (with radii $<40$\,au), assuming low gas disk turbulence ($\alpha_{\rm t} = 10^{-4}$). We vary the pebble reservoir (10–30\,M$_\oplus$), gas disk mass (1–10$\%$ of the stellar mass), and initial embryo distributions extending from 0.1\,au to outer edges of 2-10\,au. We assess how these initial conditions shape planetary systems and compare the outcomes with observed exoplanet demographics.}
   {We performed N-body simulations incorporating planet-disk interactions, with prescriptions for Type I and II migration in low-viscosity disks and a smooth transition between regimes. Planetary embryos grew through pebble and gas accretion. We analyzed the resulting systems in terms of planetary masses, orbital architectures, and occurrence rates.}
   {We find that disks with pebble reservoirs below 30\,M$_\oplus$ and gas masses above 5\,M$_{\rm {Jup}}$ reproduce key features of the observed close-in planet population, such as the common formation of Earth- and super-Earth-mass planets (1-3\,M$_\oplus$) and the less frequent formation of massive planets up to 66\,M$_\oplus$ within 0.2\,au. Higher pebble masses overproduce intermediate-mass planets, whereas lower gas disk masses yield overly ordered systems inconsistent with observed demographics.}
   {Simulated occurrence rates broadly match observations for close-in planets within 0.2\,au and giant planets ($M_{\rm {p}}>100$\,M$_\oplus$) out to 5\,au, although planets below 3\,M$_\oplus$ are overproduced. Our results suggest that the observed demographics around low-mass M dwarfs, particularly the abundance of super-Earths and scarcity of giant planets, may result from planet formation in low-viscosity gas and compact dust disks.}


   \maketitle
 

\section{Introduction}
\label{sec:intro}

Over the past decade, exoplanets have been discovered even around low-mass M dwarfs ($0.08 < M_\star/M_\odot < 0.2$). The most commonly detected population consists of rocky planets with masses below 3\,M$_\oplus$ \citep[e.g.,][]{Mulders2018,Sabotta2021,Ment2023}. More recently, discoveries have revealed that these stars can also host planets with masses below 1\,M$_\oplus$ \citep{Basant2025,Suarez2025}, as well as more massive ones, exceeding 10\,M$_\oplus$ within 0.1\,au \citep{Delrez2022,Stef2023,Hori2024}. In addition, giant planets on wider orbits of order 2\,au have been identified through microlensing and radial velocity surveys \citep[e.g.][]{Han2019,Han2024,Morales2025}.

In parallel, high-resolution observations of protoplanetary disks in the Lupus star-forming region using the Atacama Large Millimeter and sub-millimeter Array (ALMA) at spatial scales of $\sim$4\,au, show that compact dust disks with radius smaller than 30\,au and mainly ultra-compact dust disks with radii smaller than 5\,au are the most common around M dwarfs \citep{Osmar2025}. These disks have estimated dust masses between 0.2 and 23\,M$_\oplus$. Nearly 60$\%$ of disks with sizes between 8 and 30\,au show no visible substructures, while 90$\%$ of disk with radius below 8\,au lack any detectable substructure. For these compact disks, the observations are consistent with a drift-dominated dust evolution scenario, supporting previous suggestions that radial drift is efficient, and is associated with a high inward pebble flux \citep[e.g.][]{Pinilla2013,Banzatti2020,Banzatti2023}.

In recent years, significant effort has been devoted to understanding planet formation and the resulting exoplanet demographics around M dwarfs. Much of this work has focused on the formation of rocky and super-Earth planets, using population synthesis models \citep[e.g.][]{Liu2019,Mulders2021}, with some incorporating N-body simulations \citep[e.g.][]{Dugaro2016,Coleman2019,Miguel2019,Sanchez2022}. 
For instance, \cite{Burn2021} explored planet formation using a population-synthesis model that includes gas accretion but does not incorporate pebble accretion \citep{Emsen2021}. Their simulations predominantly produce low-mass planets and have difficulty forming giant planets around stars less massive than 0.5\,M$_\odot$. More recently, \cite{Sanchez2024} investigated the formation of close-in super-Earths in compact, low-viscosity disks using N-body simulations that include planet–disk and tidal interactions, starting from Moon-mass embryos growing via pebble or planetesimal accretion. Their results reproduce the observed properties of low-mass close-in planets in terms of mass and semi-major axis distributions, although their study is limited to planets below $\sim$10\,M$_\oplus$. 
In parallel, \cite{Pan2024} explored the formation of close-in giant planets around late M dwarfs with orbital periods shorter than 100 days, finding that such planets can form provided that the disks are sufficiently massive ($M_{\rm dust} > 50$\,M$_\oplus$, $M_{\rm gas} \sim 15$\,M$_{\rm Jup}=15\%M_\star$) and characterized by relatively high turbulent viscosities ($\alpha_{\rm t}>10^{-3}$). However, their models assume exclusively inward migration for giant planets \citep{Kanagawa2018}, which may not always apply. For example, \cite{Sanchez2025} found that, for low turbulent viscosities ($\alpha_{\rm t}=10^{-4}$), planets more massive than $\sim66$\,M$_\oplus$ around a 0.1\,M$_\odot$ star can instead undergo outward migration. Building on these results, \cite{Sanchez2026} showed that giant planets can form around late M dwarfs on close-in orbits, growing up to 66\,M$_\oplus$ before ending up at orbital separations between 1 and 5 au with final masses between Saturn and Jupiter.

Despite these advances, it remains unclear which formation pathways can fully explain the observed exoplanet population around late M dwarfs. Although population synthesis models have been used to reproduce occurrence rates inferred from observations \citep[e.g.][]{Mulders2021,Schlecker2022,Pan2025}, no single framework has yet been able to consistently explain the different occurrence rate estimates across the full range of planetary masses and orbital separations around late M dwarfs. Therefore, in this work, we aim to investigate which planet-formation pathways can give rise to the diversity of exoplanet populations observed around late M dwarfs in terms of planetary masses and orbital separations, and under which disk conditions these different populations can emerge. We used the properties of young disks inferred from recent observations to define the initial conditions of our simulations, and follow the subsequent formation and dynamical evolution of planetary systems with our N-body framework. To this end, we perform several sets of simulations including self-consistent planet–disk interactions, with a migration prescription that accounts for Type I migration, a revised description of Type II migration in low-viscosity disks, and a smooth transition between the two regimes. Our model also includes star–planet tidal interactions and an initial population of planetary embryos that grow through pebble and gas accretion within compact, low-viscosity disks.

This work is structured as follows. In Sect. \ref{sec:model}, we describe the planet formation model implemented in the N-body code, including the physical processes, disk model, initial embryo distribution, and code setup. In Sect. \ref{sec:simplanets}, we analyze the simulation outcomes by classifying planets into different mass and orbital separation regimes, and we explore their formation histories as well as the impact of varying initial dust and gas disk masses and embryo distributions in terms of planetary mass, orbital separation, and composition. In Sect. \ref{sec:obs}, we compare the simulated planets with the observed exoplanet sample in terms of masses, radius, orbital separations, and occurrence rates. In Sect. \ref{sec:discussions}, we discuss open questions, model caveats, and future directions. Finally, in Sect. \ref{sec:conclusions}, we summarize the key results and main conclusions of this work.

\section{Methodology}
\label{sec:model}

We describe all the physical process included in the $N$-body code used to perform the simulations, together with the characterization of the gas and dust disk model and the initial parameters required to set up the simulations.

\subsection{Physical processes}

We used the same modified version of the $N$-body code \texttt{Mercury} \citep{Chambers1999} as in \cite{Sanchez2026}. This version includes additional external forces acting on a population of planetary embryos that are allowed to grow through pebble and gas accretion. A detailed description of the model can be found in \citet{Sanchez2022,Sanchez2024,Sanchez2026}. The physical processes included are briefly summarized below:
\vspace{-1.5\baselineskip}
\paragraph{Star-planet tidal interactions and general relativistic effects.}Tidal interactions influence the orbital evolution of planetary orbits by modifying the semi-major axis, eccentricity, and argument of periastron, and have been shown to enhance collisions within the close-in planetary embryo population ($< 0.1$\,au) \citep{Sanchez2024}. General relativistic corrections are included to account for periastron precession. We adopt the equilibrium tidal model proposed by \citet{Hut1981} and \citet{Eggleton1998}, as reformulated by \citet{Bolmont2011,Bolmont2015} for planets orbiting M dwarfs. We also include acceleration corrections due to general relativity following \citet{Anderson1975}. 
\vspace{-1.5\baselineskip}
\paragraph{Planet–disk interactions.}We implemented the dynamical friction approach proposed by \citet{Ida2020} to account for the acceleration corrections experienced by planetary embryos and planets embedded in the disk. For low-mass planets that cannot open a gap in the disk, we calculated the torques using the non-isothermal torque prescriptions of \citet{Paardekooper2010,Paardekooer2011}. For gap-opening planets with planet-to-star mass ratios $q < 0.002$, we adopted the prescription from \citet{Kanagawa2018}, which applies when the gas gap-depth parameter satisfies $K < 10^{4}$, where $K$ is defined as:
\begin{equation}
    K = \left(\frac{M_{\rm{p}}}{M_\star}\right)^2 h^{-5} \alpha_{\rm{t}}^{-1}
\end{equation}
with $M_{\rm p}$ the planetary mass, $h$ the disk scale height, and $\alpha_{\rm t}$ the turbulent viscosity parameter. For more massive planets with $q > 0.002$, we applied the new torque prescription proposed by \citet{Sanchez2025}.
\vspace{-1.5\baselineskip}
\paragraph{Planetary growth by pebble accretion.}Planetary embryos were allowed to grow through pebble accretion following the model of \citet{LJM2014} for estimating the pebble density, pebble scale height, and Stokes number. We incorporated the accretion efficiencies for planets on eccentric orbits derived by \citet{OL2018} and \citet{LO2018}. We did not include pebble fragmentation in our model and adopt a time-dependent pebble flux that results in dust masses broadly consistent with the observations (further details in Sect. \ref{sec:diskmodel}).
The pebble flux available for a given planet is reduced by the amount already accreted by planets farther out. Once a planet reaches its pebble isolation mass, it blocks the inward pebble flux, preventing further accretion by planets located interior to it \citep{LJM2014,Bitsch2018}. We note that we neglected the fact that pebbles can cross planetary orbits under conditions of efficient fragmentation \citep[e.g.][]{Stammler23,Houge2026}.
\vspace{-1.5\baselineskip}
\paragraph{Planetary growth by gas accretion.}Planets were allowed to start accreting gas once they reached the isolation mass. The gas
accretion rate onto the planets was defined as the minimum
among three regimes: (i) the Kelvin–Helmholtz contraction
rate \citep{Ikoma2000}, for which we assumed an opacity
for the envelope $\kappa_{env}=0.1\,cm^{2}g^{-1}$ (a detailed discussion is provided in Sect. \ref{sec:discussions}),
(ii) the Hill regime, which accounts for the fact that only a fraction of the gas within the Hill sphere can be accreted \citep[e.g.][]{Tanigawa2002} following \cite{Liu2019a}, and (iii)
the gas accretion rate onto the star \citep{Manara2012}assuming a constant rate through the disk. We adopted the gap-opening
mass from Eq.7 of \cite{Kanagawa2015}, assuming a gas gap
depth of 0.08. This makes the critical mass slightly larger than
the isolation mass defined by \cite{Bitsch2018}.
We note that we assumed a low-viscosity disk characterized by a turbulent viscosity parameter $\alpha_{\rm t}=10^{-4}$, which governs the local turbulent stirring of pebbles and enters the planet-disk interaction prescriptions, including the gap-opening and gap-depth.

\subsection{Disk model}
\label{sec:diskmodel}

We explored discs with different initial dust mass budgets. The outer dust radius was chosen such that, by the time the outer embryos reached the pebble isolation mass, nearly all pebbles in the disc had drifted inwards. This condition ensures that the initial disc dust mass is approximately equal to the cumulative inward pebble flux during core growth. The adopted initial outer dust radii range between 30 and 40\,au, consistent with observational constraints on the radii of protoplanetary discs around M dwarfs \citep{Osmar2025}. This is the same assumption adopted in \cite{Sanchez2024} to account for a higher initial pebble reservoir available for planet formation, rather than directly using the dust masses inferred from observations of ultra-compact class II disks at ages of 1–2 Myr. In this work, we parameterized the pebble flux following \cite{Sanchez2026}, ensuring consistency with the observed evolution of dust masses \citep{Appelgren2023}. The adopted function is:
\begin{align}
F_{\mathrm{peb}} = F_{\mathrm{0}} \exp(-t^{2}),
\end{align}
with $F_0$ the initial pebble flux and $t$ the time in Myr. The dust masses were estimated by integrating the pebble surface density, $\Sigma_{\rm peb}$, across the dust disk, following the formalism of \cite{LJ2014}:
\begin{equation}
   \Sigma_{\rm peb}=\sqrt{\frac{2F_{\rm {peb}}\Sigma_{g}}{\sqrt{3}\epsilon_p r^{2} \Omega_k}},
\label{eq:pebdensity-sim}
\end{equation}
with $r$ the radial distance to the star, $\mathrm{\epsilon}_p=0.5$ the coagulation efficiency between pebbles, $\Omega_k$ the Keplerian angular velocity, and $\Sigma_{\rm{g}}$ the gas surface density, as described by \cite{Sanchez2024}.

\begin{figure*}
    \centering
    \includegraphics[width=0.9\textwidth]{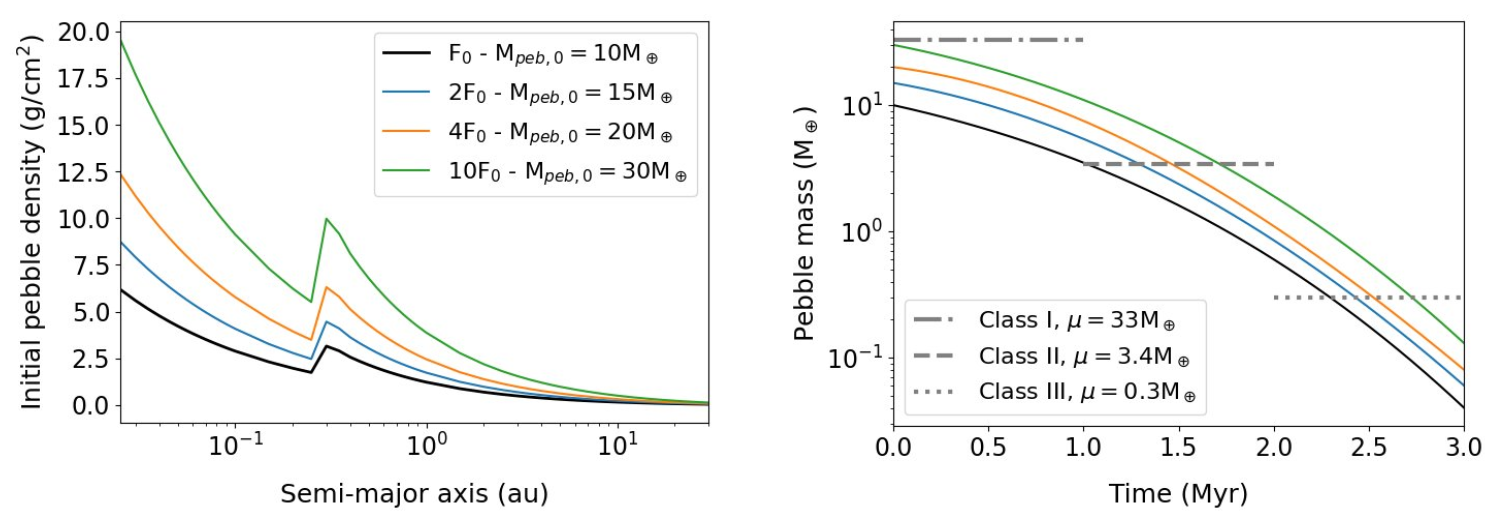}
    \caption{Left: Initial pebble surface densities along the disk for the different initial pebble fluxes ($F_0 = 5 \times 10^{-5}$\,M$_\oplus \mathrm{yr}^{-1}$) and the corresponding initial pebble masses in a 30~au dust disk. Right: Time evolution of the total pebble mass for the same initial fluxes. Horizontal lines indicate representative mean dust masses for Class I disks around FGKM stars \citep{Tycho2020}, interpreted here as upper limits, as well as for compact Class II disks \citep{Osmar2025} and Class III disks primarily around M dwarfs \citep{Michel2021}.}
    \label{fig:Dustmass}
\end{figure*}

To analyze the impact of the available mass in pebbles on the final planetary systems, we varied the initial pebble flux, starting from the reference value used in \citet{Sanchez2024}, $F_0 = 5 \times 10^{-5}\,\mathrm{M}_\oplus\mathrm{yr}^{-1}$, up to $2F_0$, $4F_0$, and $10F_0$. These fluxes correspond to initial total pebble masses of approximately 10, 15, 20, and 30\,M$_\oplus$, respectively, within a 30\,au dust disc. When integrated over the pebble-accretion phase, which lasts less than 0.3\,Myr (further details in Sect. 3), the total pebble masses increase to 14, 17, 22, and 30\,M$_\oplus$, respectively. These integrated masses correspond to initial dust disc outer radii of 39, 33, 32, and 30\,au, respectively. In Fig.~\ref{fig:Dustmass}, we show the initial pebble densities corresponding to the different initial fluxes, demonstrating that in all explored scenarios the pebble density remains consistent with mm-flux observations. Moreover, we show the time evolution of the pebble mass for the different scenarios explored. For comparison, we included the median dust mass inferred for Class I disks in the Perseus star-forming region \citep{Tycho2020}, compact Class II disks primarily around M dwarfs in Lupus \citep{Osmar2025}, and Class III disks representative of M dwarfs in multiple star-forming regions \citep{Michel2021}. These observations provide a reference for the range of dust masses expected at different stages of disk evolution and allow us to assess whether the pebble masses adopted in our simulations are broadly consistent with observations.

Pebbles were assigned Stokes numbers ($St$) estimated following \cite{LJ2014}, by equating the pebble growth timescale with the radial drift timescale. This yields $St$ across the disk between 0.01–0.04 and 0.06–0.12 for the lowest and highest initial pebble fluxes, respectively.

We adopted an evolving gas disk model proposed by \citet{Ida2016}, which describes a viscous inner disk and an irradiated outer disk (as described in \cite{Sanchez2024}). The stellar luminosity evolution, used to parametrize the gas density, temperature, and scale height of the disk, was taken from \citet{Baraffe2015}, while the accretion rate evolution follows the prescription of \citet{Manara2012}. We assumed an initial disk age of 1\,Myr and a disk lifetime of 10 Myr, consistent with observations of disks around M dwarfs \citep[e.g.,][]{Downes2015,Pfalzner2022}. To analyze the impact of the gas mass on the resulting planetary systems, we varied its value by changing the gas accretion viscosity parameter, included in the disk profiles, $\alpha_{\rm g}$ to $10^{-4}$, $5 \times 10^{-4}$ and $10^{-3}$, assuming a characteristic disk radius of 30 au, corresponding to initial gas masses 10$\%$, 5$\%$, and 1$\%$ of the stellar mass (approximately 10, 5, and 1 Jupiter masses). We note that the initial gas disk mass represents the maximum gas reservoir, which subsequently evolves and is depleted throughout the disk lifetime.

\subsection{Initial embryo distributions}

To study the impact of different initial dust and gas disk masses, we kept the same initial embryo distribution for each set of disk parameters. Each simulation started with a sample of 25 lunar-mass planetary embryos randomly distributed according to a uniform distribution between 0.1 and 2\,au, following \citet{Sanchez2024}, to include seeds both inside and outside the snowline, set at 0.3\,au according to the disk model of \citet{Ida2016}. To explore the effect of changing the spatial distribution and radial extent of the seeds, we also considered two additional samples: 32 planetary embryos between 0.1 and 5\,au, and 38 embryos between 0.1 and 10\,au. To avoid significantly increasing the total number of embryos, we maintained mutual separations of 10--15, 10--20, and 10--30 Hill radii, for the three samples, respectively, consistent with previous works \citep[e.g.][]{Kokubo1998,Coleman2019,Liu2019}. We note that the initial embryo mass adopted here is a typical value used in previous studies \citep[][]{Coleman2019,Sanchez2024,Pan2024}, assuming that embryos of such masses can form through mutual collisions among a population of small planetesimals early in the disk lifetime \citep[e.g.][]{Kokubo1998,Ogihara2009}.
In each simulation, the embryos initially located inside the snowline were assumed to be dry, while those outside contained 50$\%$ of water in mass. The same criterion applies to the pebbles regarding the location in the disk where the planetary embryo is located. All started with eccentricities $e < 0.02$ and inclinations $i < 0.5^\circ$, drawn from uniform distributions. The remaining orbital elements, argument of periastron, $\omega$, longitude of ascending node, $\Omega$, and mean anomaly, $M$, were randomly assigned from uniform distributions between 0° and 360°.
The physical density of each embryo was initially set to 5\,g\,cm$^{-3}$. Within the code, this density was updated once embryos grow via gas accretion: planets with masses between 3.5 and 15\,M$_\oplus$ were assigned 3\,g\,cm$^{-3}$, while planets more massive than 15 M$_\oplus$ were assigned 1\,g\,cm$^{-3}$. These values are motivated by Solar System planet densities and standard assumptions in the literature \citep[e.g.,][]{Izidoro2015}, and were used to compute planetary radii, which affect the outcomes of close encounters and collisions.

\subsection{N-body code characterization}

We characterized the code following \citet{Sanchez2024}, adopting the hybrid integrator that uses a second-order symplectic algorithm for interactions between objects separated by more than 3 Hill radii, and the Bulirsch–Stöer method to handle close encounters. Collisions between planets were modeled as perfect mergers. We ran 80 simulations of 50\,Myr each to study the dynamical stability of the system after the gas disk dissipated at 10\,Myr. An integration time step of 0.1\,days was adopted to resolve at least ten orbits of a planet with a 1-day period.
We considered a planet to be ejected from the system if it reached a distance of 100\,au, and to have collided with the central star if it approached closer than 0.005\,au, approximately the maximum radius of the host star of 0.1\,M$_\odot$. This value was fixed throughout the simulations to avoid numerical errors for small periastron orbits.
For each formation scenario, we ran 10 simulations to account for variations in initial pebble masses, gas disk masses, and embryo distributions. A summary of the parameters that change across the different scenarios is given in Table~\ref{tab:formation-scenarios}.

\begin{table}
\centering
\caption{Input parameters for the different formation scenarios.}
\label{tab:formation-scenarios}
\begin{tabular}{lcccc}
\hline\hline
$M_{\rm {peb,0}}$ (M$_\oplus$) & $M_{\rm{gas,0}}$ (M$_{\rm{Jup}})$ /$\alpha_{\rm g}$ & Initial embryo distribution\\
\hline
10        & 10 / $10^{-4}$ & 0.1-2~au \\
15        & 10 / $10^{-4}$ & 0.1-2~au \\
20        & 10 / $10^{-4}$ & 0.1-2~au \\
30        & 10 / $10^{-4}$ & 0.1-2~au \\
10        & 5  / $5 \times 10^{-3}$ & 0.1-2~au \\
10        & 1  / $10^{-3}$ & 0.1-2~au \\
10        & 10 / $10^{-4}$ & 0.1-5~au \\
10        & 10 / $10^{-4}$ & 0.1-10~au \\
\hline
\end{tabular}
\end{table}

\begin{figure*}
    \centering
\includegraphics[width=0.8\linewidth]{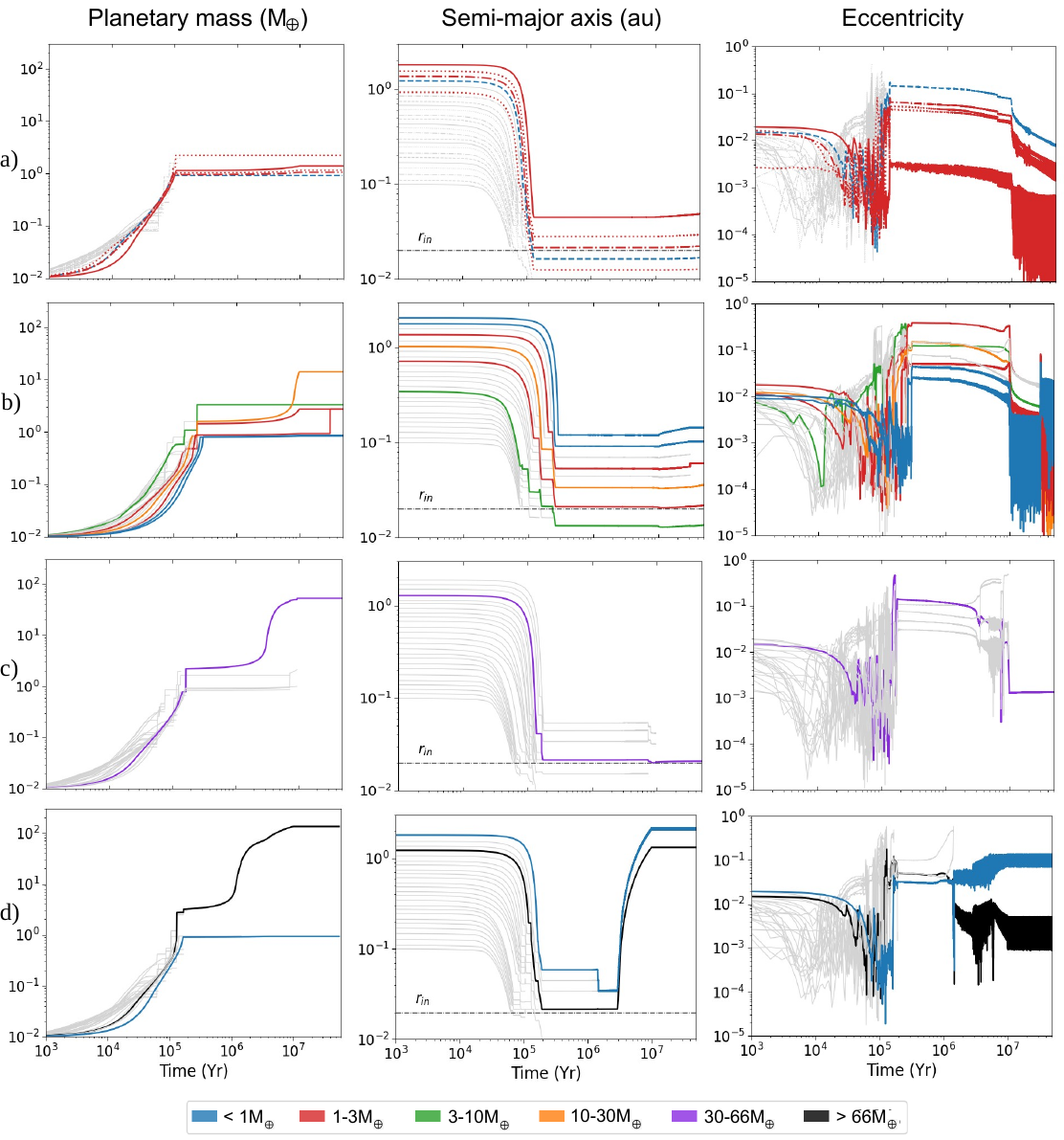}
       \caption{Evolution of planetary mass, semi-major axis, and eccentricity for representative simulated planetary systems (embryos shown in gray; surviving planets are color-coded).(a) System with only sub-Earth (blue) and Earth-mass (red) planets. (b) System with sub-Earth or Earth-mass planet together with a super-Earth (green) and a Neptune-mass planet (orange). (c) Only a sub-Saturn (violet) planet. (d) Only a cold giant planet with mass between Saturn and Jupiter (black). The inner edge of the gas disk (0.02 au) is over-plotted (horizontal dashed line).}
    \label{fig:planetevolution}
\end{figure*}

\section{Simulated planets}
\label{sec:simplanets}
We describe the dynamical evolution and formation pathways of the planetary systems formed in all the explored scenarios, highlighting the resulting planetary masses, semi-major axes, and compositions in terms of rock, water, and accreted gas. To better classify the planets formed, we define different categories based on their final masses as follows:
\begin{itemize}
    \item {sub-Earths: $M_{\rm{p}}<1\,$M$_\oplus$}
    \item {Earth-mass: 1<$M_{\rm{p}}/$M$_\oplus<3$}
     \item {super-Earth: 3<$M_{\rm{p}}/$M$_\oplus<10$}
      \item {Neptune-mass: 10<$M_{\rm{p}}/$M$_\oplus<30$}
       \item {sub-Saturn: 30<$M_{\rm{p}}/$M$_\oplus<66$}
         \item {Saturn and Jupiter-mass: $66<M_{\rm{p}}/$M$_\oplus<300$}
\end{itemize}
We note that these categories were motivated by standard mass bins used in exoplanet demographic studies \cite[e.g.][]{Howard2010,Mayor2011} and by theoretical expectations for the formation and internal structure of planets \citep[e.g.][]{Valencia2007,Petigura2017}. In particular, we adopted a mass threshold of 66\,M$_\oplus$, motivated by the predicted mass limit for outward migration \citep{Sanchez2025}.

\begin{figure}
    \centering
    \includegraphics[width=1.\linewidth]{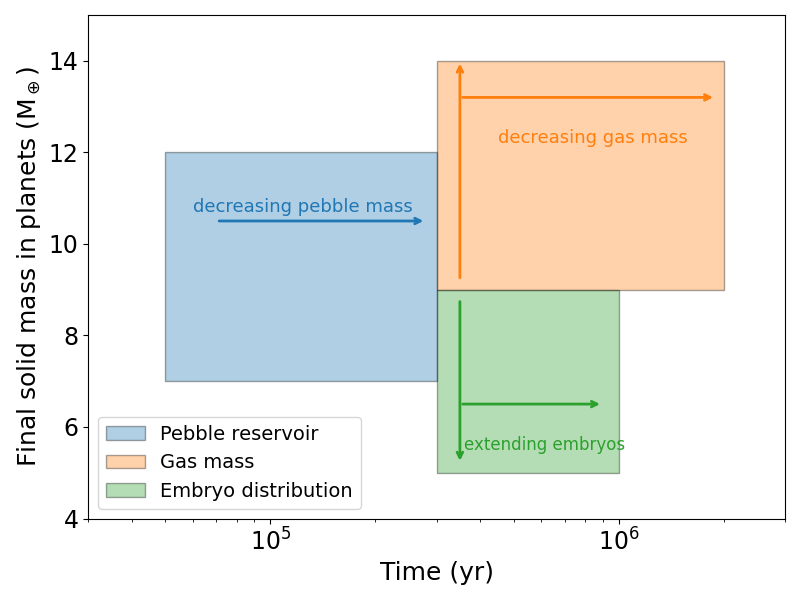}
    \caption{Final solid masses and formation times for different initial pebble reservoirs (light blue), gas masses (orange), and embryo distributions (green). Arrows indicate trends toward longer formation times for smaller pebble reservoirs, lower gas masses, and more extended embryo distributions, with the latter yielding lower final masses.}
    \label{fig:effects}
\end{figure}
\subsection{Formation pathways and dynamical history}

We analyze the dynamical evolution of systems composed of different types of planets: systems hosting only sub-Earth or Earth-mass planets; systems hosting sub-Earth or Earth-mass planets together with a super-Earth and/or Neptune-mass planet; systems that allow the formation of a sub-Saturn planet; and systems that form a cold giant planet with a mass between that of Saturn and Jupiter.

Figure \ref{fig:planetevolution} shows the evolution of the semi-major axis, planetary mass, and eccentricity of representative systems corresponding to different scenarios, assuming an initial gas mass of $M_{\rm gas} = 10$\,M$_{\rm {Jup}}$ and planetary embryos distributed up to 2\,au. In all cases, we observe rapid inward migration within the first 300,000\,years, corresponding to the time when the outermost planet reaches the isolation mass, typically around 1\,M$_\oplus$. During this phase, multiple collisions between planetary embryos occur.

If no further collisions take place after this early stage, the system settles into a compact, close-in multi-planetary configuration composed of sub-Earth and Earth-mass planets within 0.1\,au, often locked in or near resonant chains with quasi-circular orbits. When subsequent collisions occur, more massive planets can form depending on the number and timing of the impacts. Bodies that grow to between 1.5–2\,M$_\oplus$ can become super-Earth or Neptune-mass planets, depending on how early in their evolution they reach this core mass. If one body reaches 2–3\,M$_\oplus$, it can evolve into an sub-Saturn planet. In all these cases, planets remain close to the star, within 0.2\,au, on nearly circular orbits.

Finally, if a core reaches between 3–5\,M$_\oplus$ close to the inner disk edge, a giant planet can be formed ending up located at a wider orbit, around 1–5\,au. In the example shown in Fig.\ref{fig:planetevolution}, we also found a super-Earth that reached its final mass purely through core growth and collisions before migrating toward the inner disk edge. In the system where a cold giant planet formed, the giant planet captures and carries an outer sub-Earth planet during its outward migration. During this phase, the giant planet may accrete nearby rocky planets with masses of about 1\,M$_\oplus$. Although such impacts are not included in our estimates of the planet’s final composition, they are expected to contribute to the enrichment of the planetary envelope \citep[e.g.][]{Bitsch2017,Shibata2020,Danti2023}. We emphasize that once the planet reaches a mass of roughly 66\,M$_\oplus$, corresponding to a planet-to-star mass ratio of $q = 0.002$, it can reverse its migration direction and move outwards \citep{Sanchez2026}.

The formation timescales and the final core masses of the resulting planets will be affected by the initial pebble reservoir, gas disk masses, and embryo distribution. We summarize these dependencies in Fig. \ref{fig:effects}, and discuss each case in detail below.

\subsubsection{Impact of changing the initial pebble mass}

We found that larger initial pebble reservoirs drive faster inward migration, as enhanced pebble accretion produces more massive, rapidly migrating planets. For $M_{\rm peb}=30$\,M$_\oplus$, migration occurs within the first 60,000\,yr, favoring the formation of multiple 1.5–2\,M$_\oplus$ cores and compact systems with one or more Neptune-mass planets (Fig. \ref{fig:Arq-Mpeb}). Despite the difference in the total pebble mass available for accretion (further details in Sect.~\ref{sec:diskmodel}), the resulting core masses remain relatively similar because planets reach pebble isolation at comparable times and masses across the explored parameter space. Consequently, the initial pebble reservoir primarily influences the early growth and migration of planets, while their final masses are shaped more strongly by subsequent planet–planet interactions and gas accretion.

\subsubsection{Impact of changing the initial gas-disk mass}

When decreasing the initial gas disk mass, we found an increase in the total core mass of planets in the systems, together with the formation of more extended architectures and a larger number of planets located between 0.05\,au and 0.2\,au. This occurs because lower gas masses lead to slower planetary migration, within approximately 1\,Myr for the 5\,M$_{\rm Jup}$ disk (compared to $\sim$300,000\,yr for the 10\,M$_{\rm Jup}$ case), and between 1 and 2\,Myr for the 1\,M$_{\rm Jup}$ disk. In particular, for the lowest gas-mass case (1\,M$_{\rm Jup}$), we observe a distinct distribution of planetary masses, where systems consistently form Neptune-mass planets as their outermost bodies (between 0.05-0.2\,au, described in Fig. \ref{fig:Arq-Mgas}).

\subsubsection{Impact of changing the initial planetary embryos distribution}

We found that extending the initial radial distribution of planetary embryos throughout the disk, while slightly increasing their number, delays collision times and system stabilization, leading to a decrease in the total core masses in the systems.
Systems with embryos initially within 5\,au stabilize after approximately 700,000~yr, while those with embryos extending to 10\,au stabilize at around 1\,Myr. In contrast, systems with embryos confined within 2\,au reach stability earlier, after about 300,000\,yr. Overall, the systems reach mean total core masses of $\sim5$–$14$\,M$_\oplus$, below the integrated pebble mass available for accretion, which remains below 20\,M$_\oplus$ for the most extended embryo distribution.
The larger number of embryos leads to more mutual encounters, increasing the likelihood of temporary resonant chains that can overlap and eventually break. This behavior enhances the frequency of early collisions with the central star, though the total mass lost in such events remains below 2\,M$_\oplus$.

\begin{figure*}
    \centering
    \includegraphics[width=0.33\linewidth]{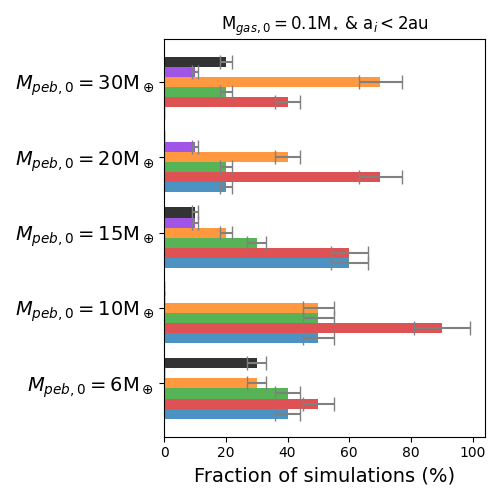}
    \includegraphics[width=0.33\linewidth]{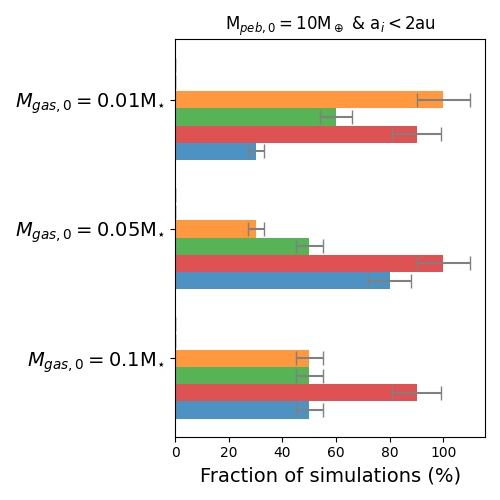}
    \includegraphics[width=0.33\linewidth]{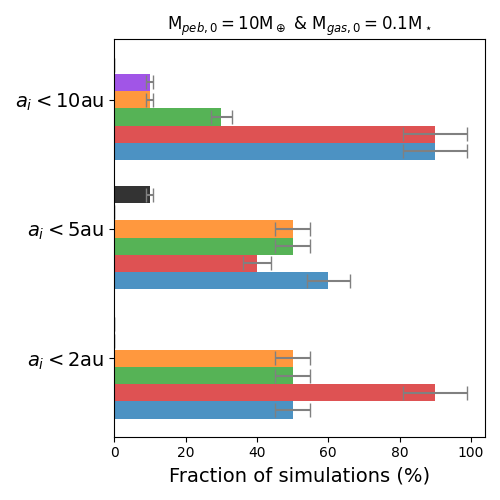}
    \caption{Fraction of simulations hosting planets of each mass category (same color pallet as Fig. \ref{fig:planetevolution}), for scenarios with different initial pebble mass reservoirs (reference values for a 30\,au dust disc; left), with different initial gas-disk mass (middle), and with different initial planetary embryo distributions (right).}
    \label{fig:histo}
\end{figure*}

\subsection{Planet occurrence in simulations}

We present the fraction of simulations that form at least one planet in each mass category for all the different scenarios explored in Fig. \ref{fig:histo}. We investigated how variations in the initial pebble mass, the initial gas disk mass, and the initial distribution of planetary embryos affect the resulting planetary occurrence. For completeness, we also included the planet occurrence from our previous study on cold giant planet formation \citep{Sanchez2026}, in which we assumed an initial pebble mass of $M_{\rm{peb}} = 6$\,M$_\oplus$ (corresponding to an initial pebble flux of $F_0/2$). We note that the resulting planetary architectures in terms of planetary masses and semi-major axes are provided in the Appendix. Since the planets remain on nearly circular and coplanar orbits in their final configurations, Fig. \ref{fig:Arq-Mgas}, \ref{fig:Arq-Mpeb} and \ref{fig:Arq-Inita} provide a clear view of the mass-distance distribution.

\subsubsection{Varying the initial pebble mass}

We can see from Fig. \ref{fig:histo} that increasing the initial pebble mass shifts the occurrence rates toward more massive planets, enhancing the frequency of Neptune-mass planets. For $10 < M_{\rm peb}/M_\oplus < 20$, Earth-mass planets remain the most common outcome, while for $M_{\rm peb}>20$\,M$_\oplus$, sub-Earth-mass planets become less frequent. Conversely, even a relatively low initial pebble reservoir of 6\,M$_\oplus$ within 30\,au can produce a broad range of planetary masses. We note that the integrated pebble mass available increases to $\sim10$\,M$_\oplus$ for the initial reservoir of 6\,M$_\oplus$, respectively, when the corresponding dust disc outer radii is extended to approximately 40\,au. Overall, these results suggest that the available pebble mass influences planetary occurrence rates, while planet–planet interactions further shape the final mass distribution.

\subsubsection{Varying the initial gas-disk mass}

From the planet occurrence shown in Fig. \ref{fig:histo}, we can also see that changing the initial gas mass—and thus the gas-disk density profile—has an impact on the final masses of the simulated planets. This is expected, since different gas-disk density profiles modify the migration pathways and growth histories of the planets. In particular, the low-mass disk scenario ($M_{\rm gas}=1$\,M$_{\rm Jup}$) produces an overabundance of close-in (within 0.2\,au) Neptune-mass planets. In contrast, more massive disks successfully reproduce compact multi-planetary systems composed predominantly of sub-Earth and Earth-mass planets.

\subsubsection{Varying the initial planetary embryo distribution}

We found that placing the planetary embryos farther from the star and with wider mutual separations, alters both the strength and frequency of planetary interactions, leading to different outcomes in planetary architectures and planet occurrence. From Fig.~\ref{fig:histo}, we see that when embryos are initially distributed out to 5\,au, cold giants and sub-Saturn planets can form. However, extending the embryo distribution to 10\,au leads to the formation of only a small fraction of planets more massive than $3~{\rm M}_\oplus$, with most simulations producing Earth-mass and sub-Earth planets. This behavior can be explained by the longer dynamical evolution timescales of systems originated from embryos located farther from the star. Such systems require more time to stabilize, leaving less time for planetary cores to grow sufficiently massive to trigger efficient gas accretion before $\sim 1$\,Myr. 

\begin{figure}
    \centering
    \includegraphics[width=1.\linewidth]{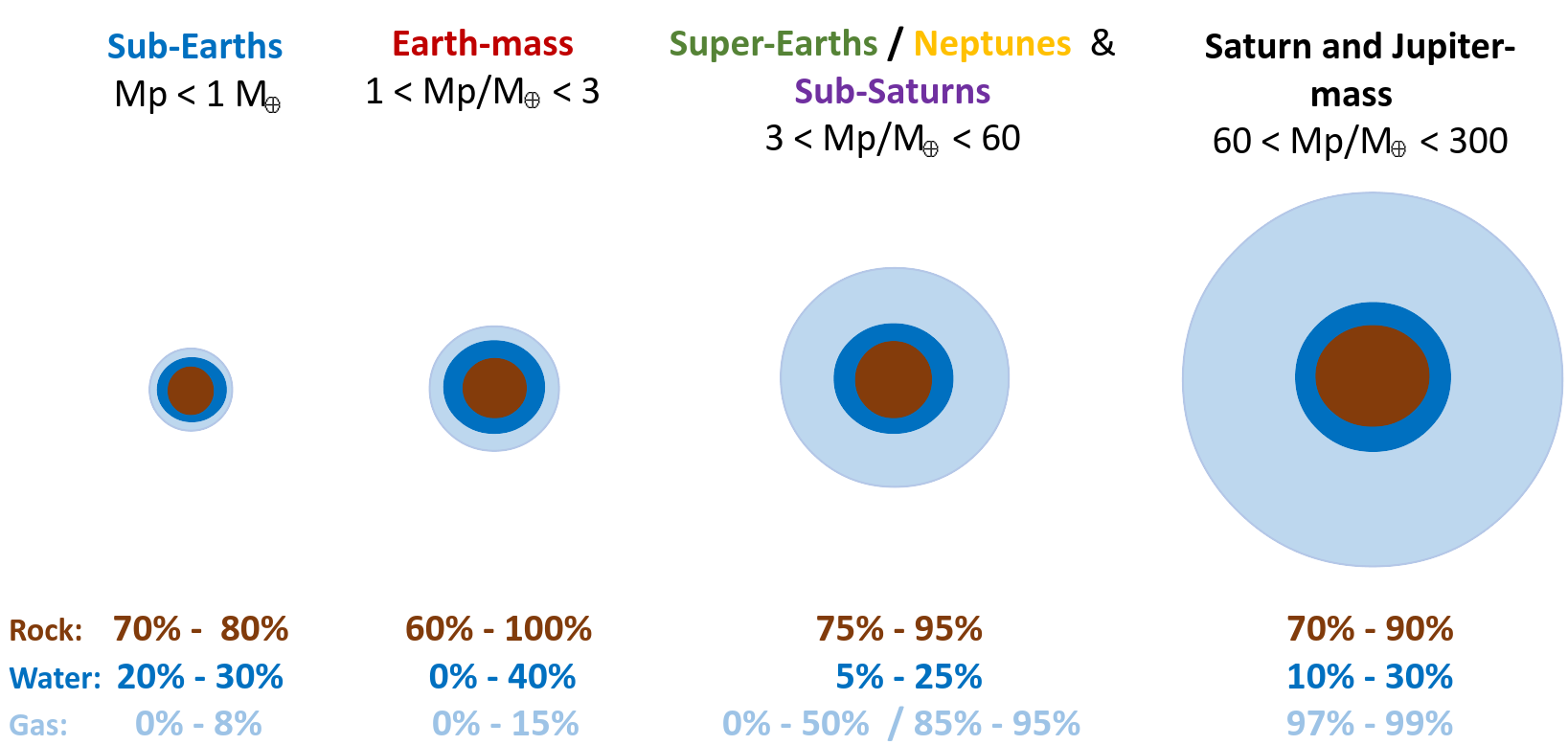}
    \caption{Illustrative planetary compositions, showing the percentage of rock and water in the core, and accreted gas in the envelope for planets in each mass category.}
    \label{fig:Planet-comp}
\end{figure}

\subsection{Planetary composition}

 Following \citet{Sanchez2024}, the simulations were initialized such that planetary embryos and pebbles inside the snowline ($r_{\rm snow} = 0.3$\,au) were rocky, while those beyond the snowline contained 50$\%$ water by mass. Accordingly, embryos accreting pebbles from inside the snowline accreted dry material, while those accreting pebbles from beyond the snowline incorporated material containing 50$\%$ water by mass. Consequently, planetary cores could be composed of a mixture of rock and water. For embryos that exceeded the isolation mass and started accreting gas, the final envelope mass depended on the planetary core mass, the embryo’s location in the disk, and the accretion time.

In Fig.~\ref{fig:Planet-comp}, we show the range in the mass fractions of rock, water (in the core), and gas (in the envelope) for each planetary category defined in Sect. \ref{sec:simplanets}, accounting for all explored scenarios. 
No qualitative differences in planetary composition are found among the different scenarios, as all simulations were initialized with the same distribution of rocky and water-rich material, Although, simulated planets with higher percentages of water are link to the scenarios in where we initially distributed the embryos father from the star.
Sub-Earth planets typically have cores composed of 70–80$\%$ rock and 20–30$\%$ water, as they tend to survive without undergoing many collisions between planets and are initially located beyond the snowline, with a mean value of 22$\%$. When located close to the inner disk and able to reach the isolation mass, these planets can accrete gas during the disk’s lifetime, up to a maximum of $\sim8\%$ of the total mass (approximately 0.06\,M$_\oplus$), although in many cases they retain no atmosphere at all, with a mean value of 2$\%$.

In contrast, Earth-mass planets can form with cores composed of 60-100$\%$ rock and 0–40$\%$ water by mass. This broad range arises because these planets undergo several planet–planet collisions and can form either from embryos initially located just inside the snowline (later migrating inward) or from those born beyond it, with a mean value of 14$\%$. Depending on their location in the disk, Earth-mass planets may be atmosphere-free or may accrete up to 15$\%$ of their total mass in gas (approximately 0.3\,M$_\oplus$), with a mean value of 10$\%$. We highlight that planets reaching such high atmospheric mass fractions may represent interesting targets for studies of planetary evolution and potential habitability (further discussed in Sect.~\ref{sec:discussions}).

Regarding the more massive planets, super-Earths, Neptune-mass, and sub-Saturn planets share similar core compositions, containing between 75–95$\%$ rock and 5–25$\%$ water in mass, with a mean value of 10$\%$. In these cases, the planets always formed from embryos or pebbles originating beyond the snowline, and therefore retained a fraction of water in their cores. The main difference between these three categories lies in the mass of their gaseous envelopes. Super-Earths can be atmosphere-free if they migrate inside the inner cavity early in their evolution, or they can accrete up to 50$\%$ of their total mass in gas if they reach a core mass of around 1.5\,M$_\oplus$ right after 1–2\,Myr, with a mean value of 28$\%$. In contrast, Neptune-mass and Sub-Saturn planets can accrete significantly larger envelopes, comprising 85–95$\%$ of their total mass, effectively becoming gas-dominated planets, with a mean value of 90$\%$. This occurs because they are able to reach planetary core masses of about 2–3\,M$_\oplus$ by 1\,Myr. Finally, giant planets with total masses between those of Saturn and Jupiter have cores composed of 70–90$\%$ rock and 10–30$\%$ water, with a mean value of 20$\%$ as they also originate from embryos initially located beyond the snowline. As expected, most of their total mass resides in gas, with $\sim98\%$ of their mass in the envelope and a core mass of approximately 5\,M$_\oplus$. We note that a planetary core mass of about 2–3\,M$_\oplus$ for Neptune-mass planets, and core masses of Saturn- and Jupiter-like planets of around 5\,M$_\oplus$, are consistent with what was found in earlier planet formation and structure models \citep[e.g.,][]{Rafikov2006, Fortney2009, Wahl2017, 2018haex.bookE..44H}. We note that our simplified compositional model neglects the possible enrichment of the envelopes by heavy elements delivered through late collisions with smaller bodies, which could increase the metallicity of giant planet atmospheres \citep[e.g.][]{Danti2023}.

\label{sec:obs}
\begin{figure*}
    \centering
    \includegraphics[width=0.45\linewidth]{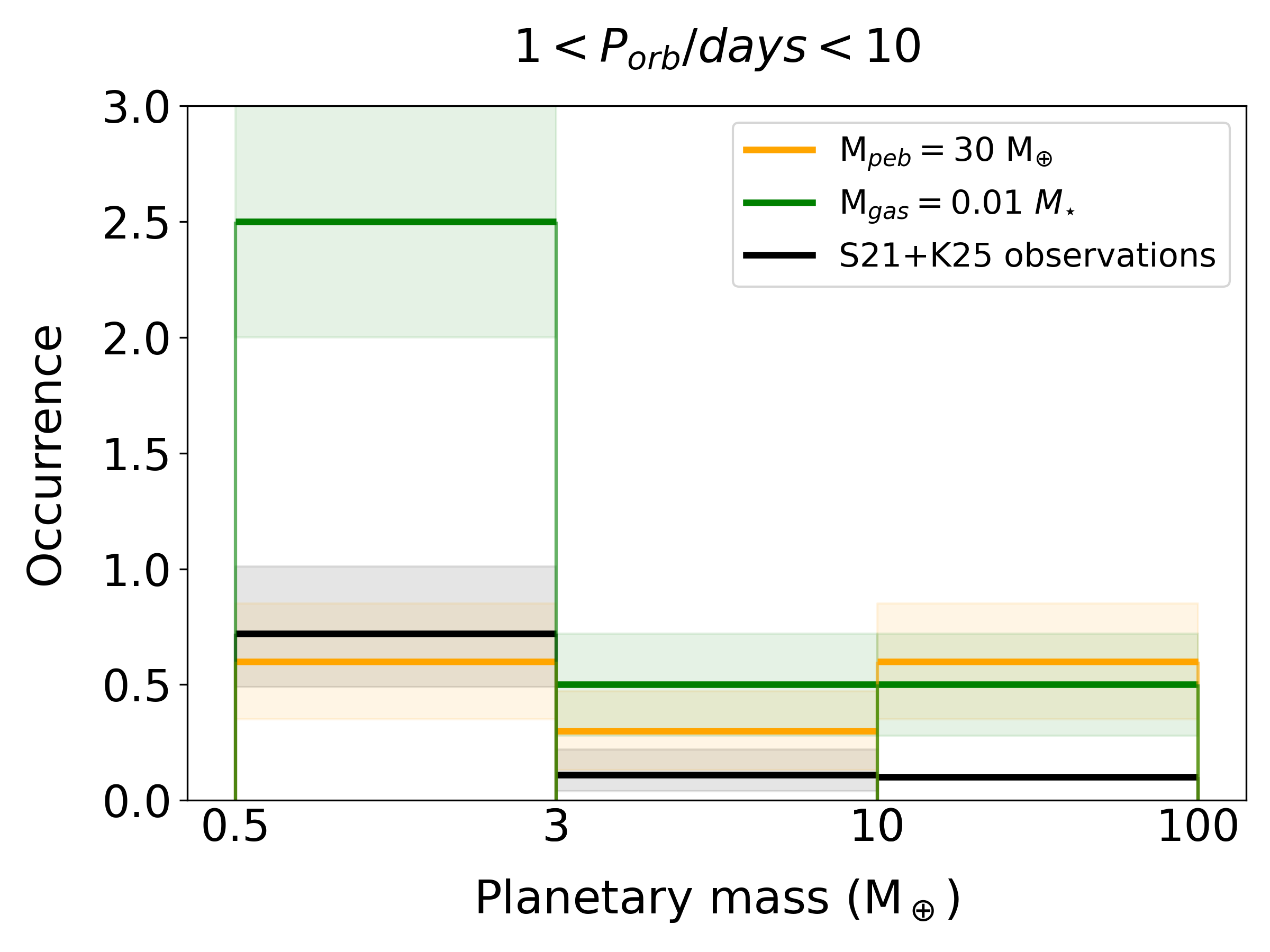}
    \includegraphics[width=0.45\linewidth]{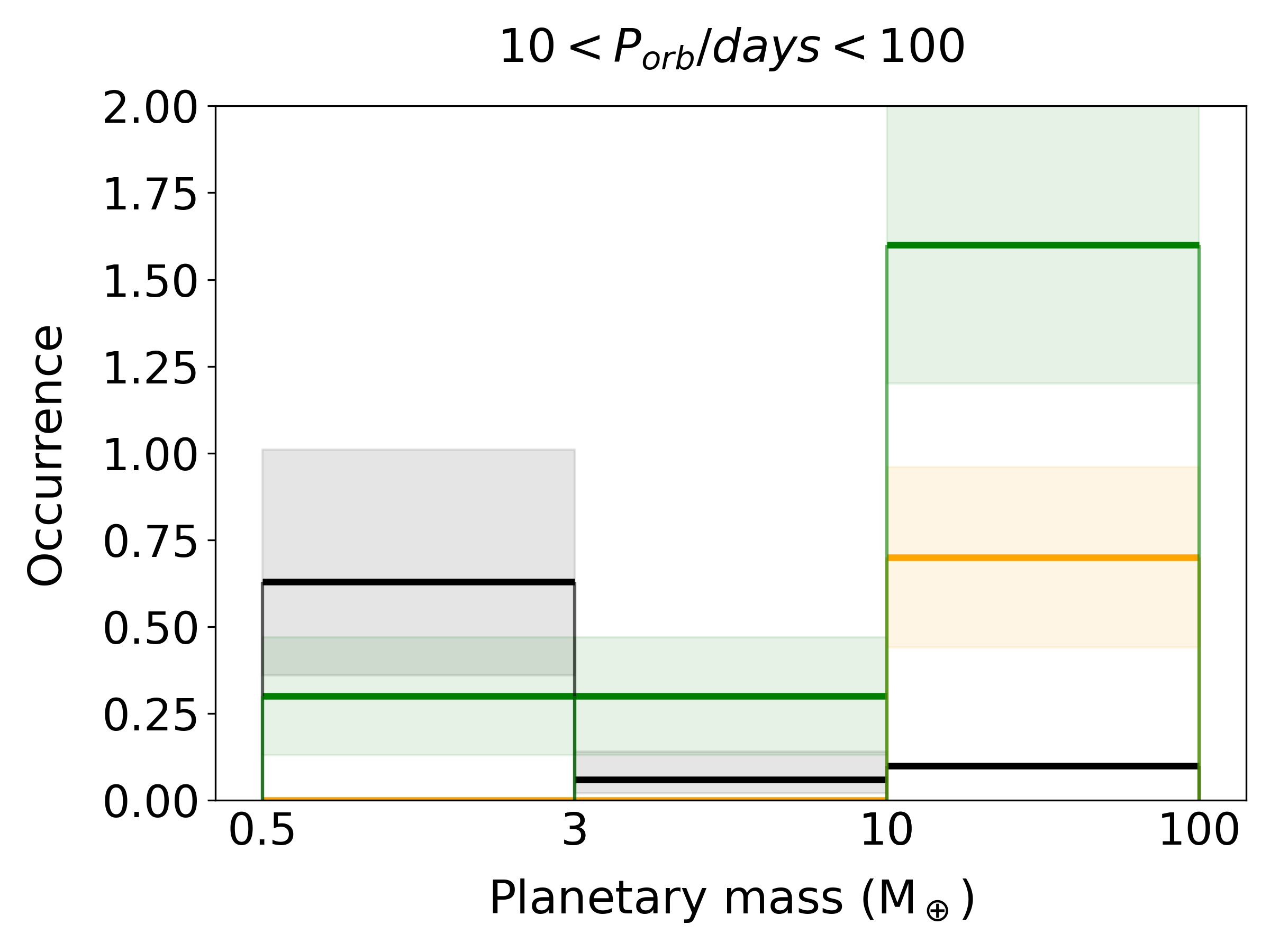}    
 \caption{Occurrence rates, expressed as the average number of planets per star in each mass bin. Observational estimates from CARMENES are taken from \cite{Sabotta2021} (S21) for planets with masses of 10–100\,M$_\oplus$ and from \cite{Kaminski2025} (K25) for planets with masses of 0.5–3 and 3–10\,M$_\oplus$ (black lines). These are compared with simulated populations from the scenario where $M_{\rm peb}=30$\,M$_\oplus$ (orange lines) and the one where $M_{\rm gas}=0.01M_\star$ (green lines), each consisting of 10 systems. Shaded regions represent the observational uncertainties (grey) and the Poisson uncertainties of the simulations (orange and green). Left: orbital periods of 1–10 days ($0.01<a/\mathrm{au}<0.042$). Right: orbital periods of 10–100 days ($0.042<a/\mathrm{au}<0.2$), assuming a 0.1\,M$_\odot$ host star.}
    \label{fig:OR-closein-excludedsim}
\end{figure*}

\begin{figure*}
    \centering
    \includegraphics[width=0.45\linewidth]{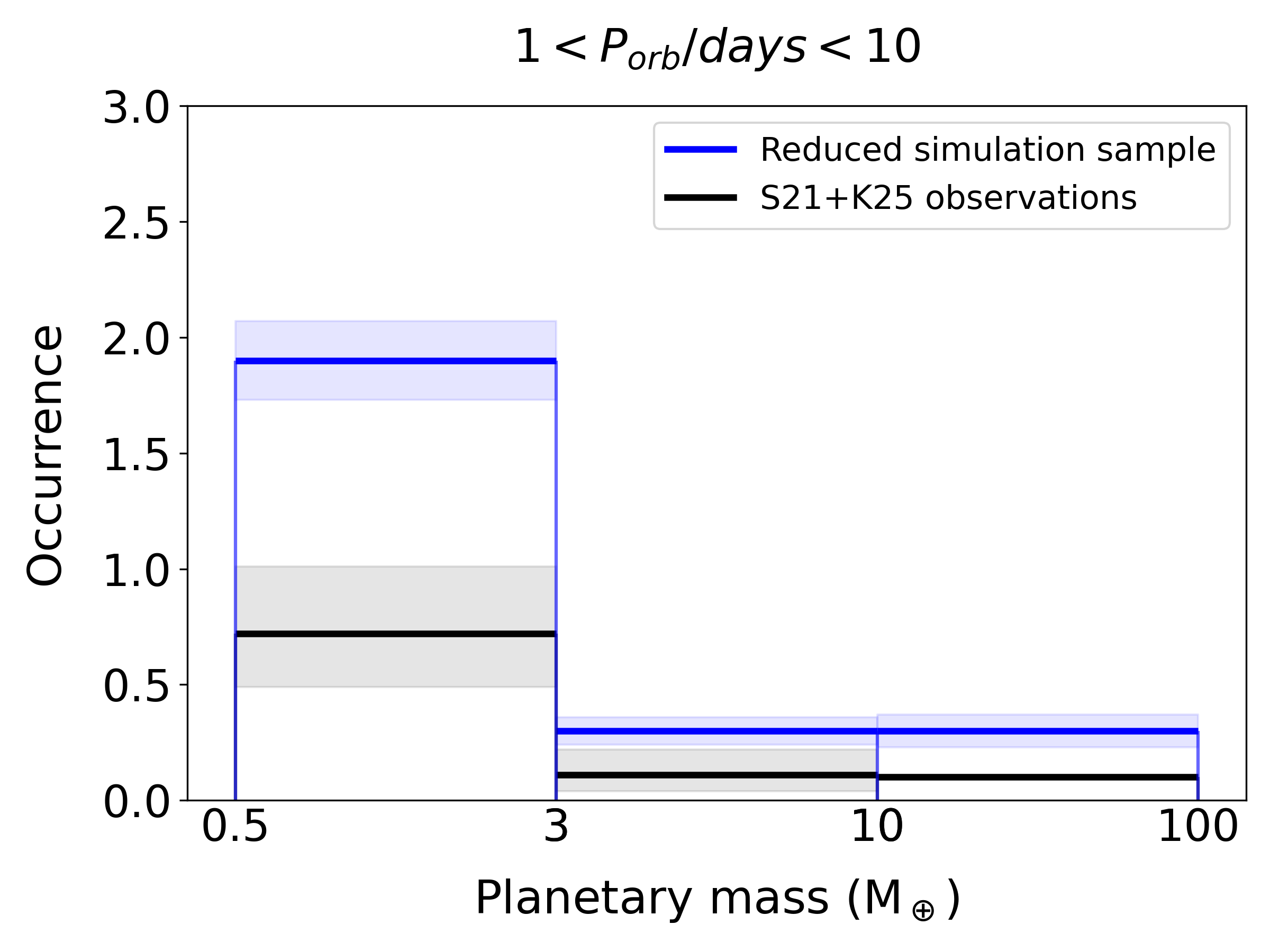}
    \includegraphics[width=0.45\linewidth]{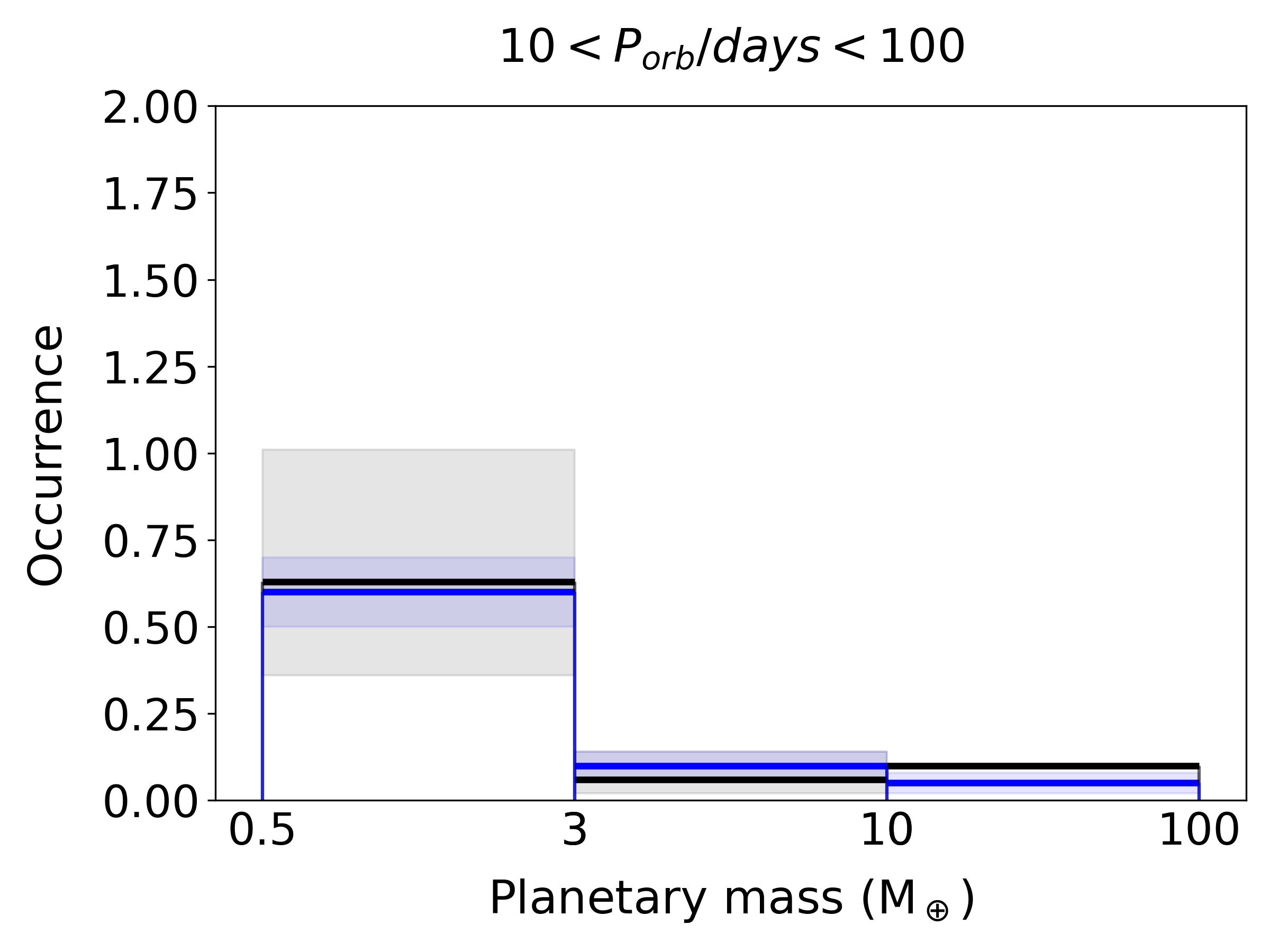}
    
 \caption{Analogous to Fig. \ref{fig:OR-closein-excludedsim}, comparing observed occurrence rates with those from the reduced sample of 70 simulated systems (blue lines), excluding the scenarios where $M_{\rm peb}=30$\,M$_\oplus$ and $M_{\rm gas}=0.01M_\star$.}
    \label{fig:OR-closein}
\end{figure*}   
\begin{figure*}
    \centering
    \includegraphics[width=0.5\textwidth]{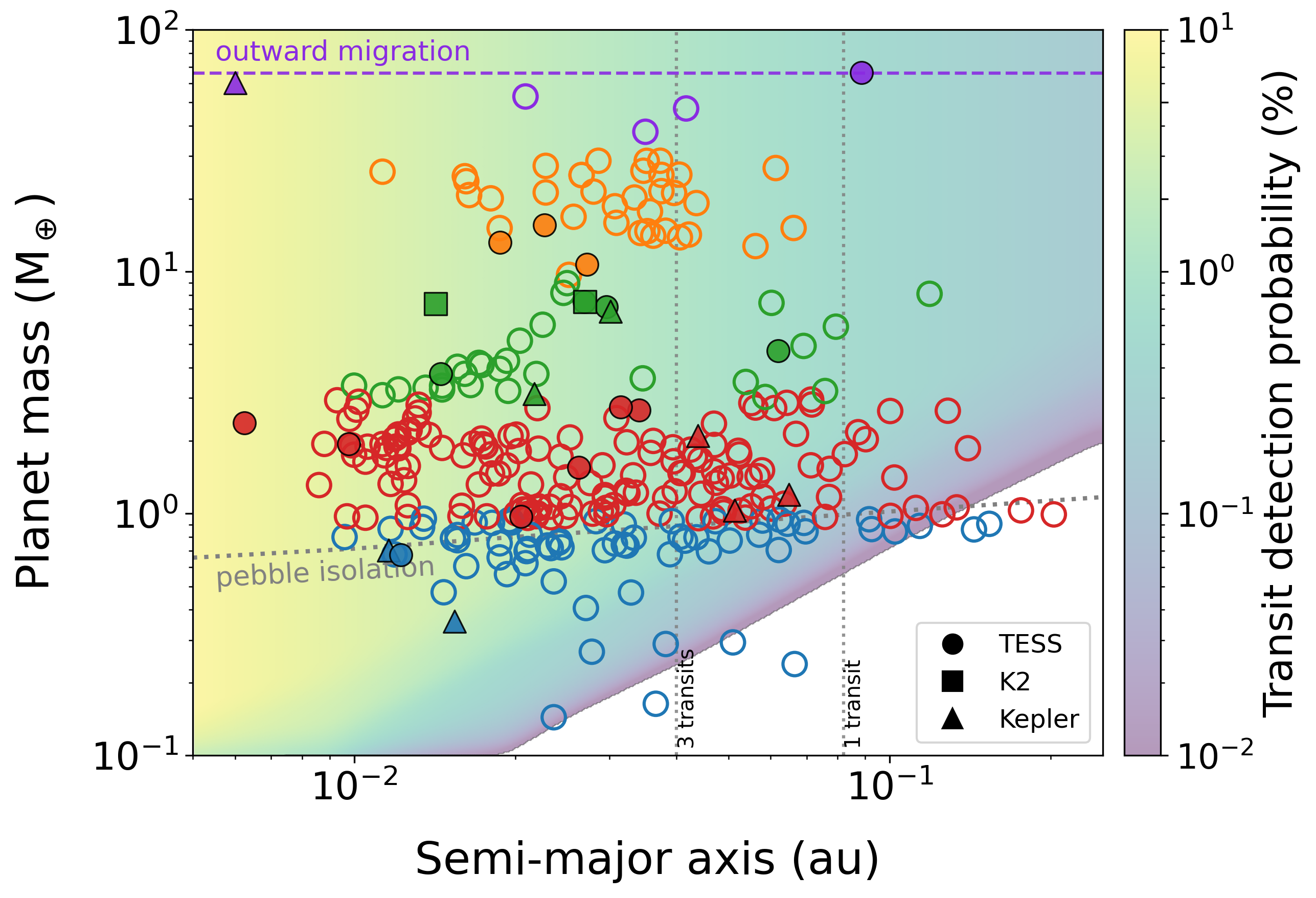}
    \includegraphics[width=0.45\textwidth]{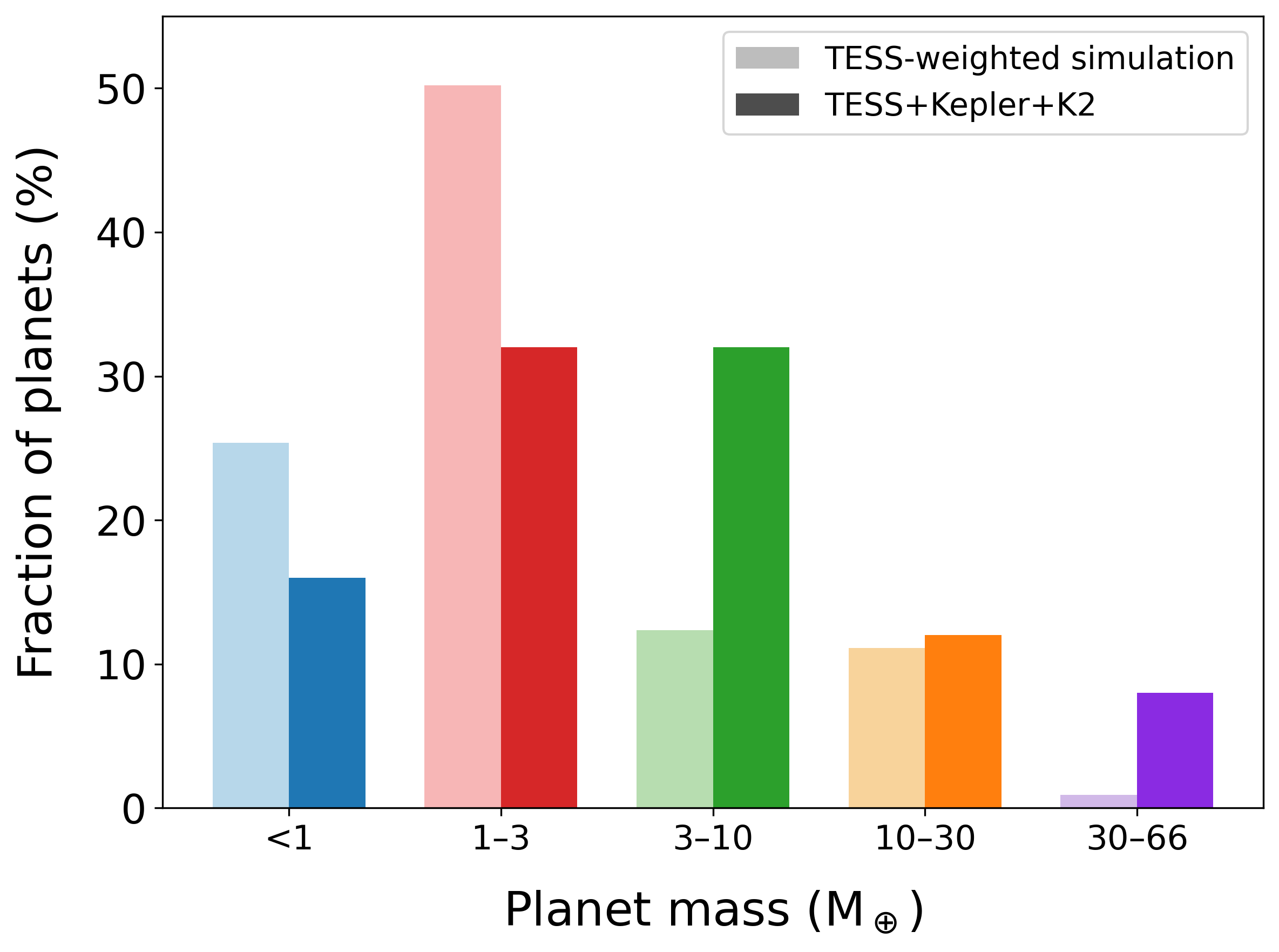}
    \caption{Comparison of confirmed planets around late M dwarfs ($0.08$–$0.2$\,M$_\odot$) detected by TESS, \textit{Kepler}, and K2 with simulated planets within 0.2\,au from the reduced sample. Left: Planetary mass versus semi-major axis, with the isolation mass (dashed gray line), the threshold for outward migration ($\sim66$\,M$_\oplus$; \cite{Sanchez2025}), and the transit detection probability using TESS detection efficiency shown in the background \cite{Saphira2026}. Vertical lines indicate the semi-major axis corresponding to orbital periods for which the Kepler mission would observe three and one transit, respectively. The white region at the bottom right represents zero probability. Right: Fraction of planets in each mass category for observed (dark colors) and simulated populations weighted by the transit detection probability accounting for the TESS detection efficiency (light colors).}
    \label{fig:Planetary-a-Histo-OR}
\end{figure*}

\section{Comparison with observations}

We compare our simulated planets (including the systems obtained from simulations with an initial pebble mass of $M_{\rm {peb}}=6$\,M$_\oplus$, which were performed by \cite{Sanchez2026} but have not been presented yet), with the observed exoplanet population around stars with masses in the range $0.08 \leq M_\star/M_\odot \leq 0.2$. We first focus on the close-in planet population ($a < 0.2$\,au), using observational occurrence-rate estimates to motivate and define the subsample of simulations used for comparison. We then compare the resulting matching sample with the observations in terms of the planetary mass and semi-major-axis distributions. Having established this comparison for the close-in population, we extend our analysis to giant planets over a broader range of orbital separations. This allows us to examine the observed and simulated exoplanet demographics and assess how the predictions of our formation models compare with the available observations.

\subsection{Close-in planet population}

\subsubsection{Occurrence rates and sample selection}

As a first comparison between the simulated and observed exoplanet populations within 0.2\,au, we considered the occurrence rates of planets with orbital periods shorter than 100 days. In Fig.~\ref{fig:OR-closein-excludedsim}, we compare the occurrence rates predicted by our simulations with observational estimates from the Calar Alto high-Resolution search for M dwarfs with
Exoearths with Near-infrared and optical Échelle Spectro-
graphs (CARMENES, \cite{Carmenes2014}). Specifically, we used the results reported by \cite{Sabotta2021} for planets with masses of 10–100\,M$_\oplus$ orbiting stars with masses below 0.34\,M$_\odot$, and those from \cite{Kaminski2025} for planets in the 0.5–3 and 3–10\,M$_\oplus$ mass ranges orbiting stars $\sim 0.1$\,M$_\odot$. The observational occurrence rate is defined as the the average of planets per star within a given mass and orbital-period range. To ensure a consistent comparison with the observations, we calculated the simulated occurrence rates using the detectability criteria adopted in \cite{Sabotta2021} and \cite{Kaminski2025}. Specifically, we used the corresponding detection-probability maps to identify simulated planets with a detection probability greater than 0.5. For each planetary-mass bin, we then weighted each detectable planet by its detection probability, sum these weighted contributions over all simulated systems, and normalize the result by the total number of simulated systems. This provides an estimate of the average number of detectable planets per star in each mass bin, accounting for the varying detection sensitivity across the simulated planet population.

Figure~\ref{fig:OR-closein-excludedsim} shows the observed occurrence-rate estimates together with those obtained from the ten simulated systems corresponding to the scenario with an initial pebble mass of $M_{\rm peb}=30$\,M$_\oplus$ and the scenario with an initial gas-disk mass of $M_{\rm gas}=0.01M_\star$. The uncertainties in the observed occurrence rates are represented by the 16th and 86th percentiles of the assumed log-uniform distributions, while Poisson uncertainties are adopted for the simulated occurrence rates.
Both scenarios show substantial discrepancies with the observed occurrence rates. The differences are particularly pronounced for planets with orbital periods between 10 and 100 days. In this range, the simulations predict occurrence rates below $30\%$ for low-mass planets ($M_{\rm p}<3$\,M$_\oplus$) for the case in which we assumed $M_{\rm{gas}}=0.01M_\star$, and down to $0\%$ for the case where $M_{\rm peb}=30$\,M$_\oplus$, compared with an observed occurrence rate of approximately $65\%$. Conversely, the simulations overproduce planets in the 10--100\,M$_\oplus$ mass range, with occurrence rates exceeding $70\%$, whereas the observational estimates place an upper limit of less than $10\%$. Given these substantial discrepancies, we exclude these two scenarios from the subsequent comparison. This occurrence-rate analysis therefore provides a constraint on the initial conditions considered for the formation of the close-in planet population.

We consequently continue the analysis with the remaining seven scenarios, corresponding to a total of 70 simulated planetary systems. In Fig.\ref{fig:OR-closein}, we compare the observed occurrence-rate estimates with those obtained from this reduced simulation sample. Overall, the remaining simulations reproduce several of the main trends inferred from the observations. The occurrence-rate estimates indicate that Earth-mass planets are the most common population, while the occurrence of sub-Neptunes and more massive planets decreases significantly around mid- to late- M dwarfs \citep[e.g.,][]{Sabotta2021,Ment2023,Kaminski2025}. These trends are also present in our simulations, which reproduce the relative decrease in occurrence toward higher planetary masses. In particular, the models reproduce the peak in the occurrence of Earth-mass planets, followed by lower occurrence rates for super-Earths, as well as the scarcity of more massive planets around late M dwarfs. However, we found a substantially higher occurrence rate for planets with masses below 3\,M$_\oplus$ than inferred from the observations for orbital periods of 1–10 days. In this mass range, the occurrence rate predicted by our simulations is almost a factor of two higher than the observational estimate. Several factors could potentially contribute to this discrepancy. First, our simulations do not include the long-term dynamical evolution of the planetary systems. Consequently, some systems that are initially stable may undergo dynamical instabilities on longer timescales, potentially leading to late planet-planet collisions or ejections and thereby reducing the number of surviving low-mass planets. Such delayed instabilities have been demonstrated in studies of the long-term evolution of compact planetary systems \citep[e.g.][]{Obertas2017}. Second, although we account for observational detectability using the sensitivity maps of the CARMENES surveys, additional observational effects may influence the recovery of low-mass planets. In particular, low-amplitude planetary signals can be difficult to distinguish from stellar activity-induced radial-velocity variations, especially when their orbital periods are close to the stellar rotation period or its aliases \citep[e.g.][]{Lafarga2021}. These effects may lead to an incomplete recovery of some planetary signals, even in regions where the detection probability is relatively high. Therefore, both the absence of long-term dynamical processing in our simulations and residual observational biases could contribute to the higher occurrence rates predicted for planets below 3\,M$_\oplus$.

\subsubsection{Planet distribution and detectability}
 
We show the distribution of planetary masses and semi-major axes for the reduced sample of simulated systems, together with confirmed exoplanets detected by Transiting Exoplanet Survey Satellite: TESS \citep{TESS}, \textit{Kepler} \citep{Kepler2010}, and K2 mission \citep{K22014}, obtained from the NASA Exoplanet Archive \footnote{\url{https://exoplanetarchive.ipac.caltech.edu/}} in the Planetary Systems Composite Parameters (PSCompPars) table, accessed August 30, 2026 in Fig.~\ref{fig:Planetary-a-Histo-OR}.
We adopted this observational subsample to provide a comparison with planets detected by space-based transit surveys. The selected TESS, \textit{Kepler}, and K2 detections comprise 25 confirmed planets out of the 72 confirmed planets in our observational sample as of the date of the archive query. The inclusion of these detections allows us to compare the properties of the simulated population with those of planets identified through transit observations, while accounting for the detection biases associated with the TESS survey.

We calculated the transit detection probability to assess the detectability of the simulated planets. Following \cite{Saphira2026}, we modeled the TESS detection efficiency as a logistic function of the transit signal-to-noise ratio, adopting a threshold of 7.3 and a steepness parameter of 1.0 \citep[e.g.,][]{Christiansen2015,Sullivan2015}. We assumed a 2-minute observing cadence and a representative photometric noise level of 2000~ppm for nearby mid- to late-M dwarfs, following \cite{Sullivan2015} and \cite{Barclay2018}. As discussed in \cite{Saphira2026}, the resulting TESS detection-efficiency distribution is qualitatively similar to that expected for Kepler. We therefore included confirmed planets discovered by TESS, \textit{Kepler}, and K2 in our observational comparison, using the combined sample to characterize the observed close-in planet population.
To account for the geometric probability of transit, we multiplied the TESS detection efficiency by the factor $R_\star/a$, where $R_\star$ is the stellar radius and $a$ is the planetary semi-major axis. We then weighted each simulated planet by its corresponding corrected detection probability and sum these weights within each planetary mass bin. This provides an estimate of the expected number of detectable simulated planets in each mass bin. We normalized these values by the total expected number of detections across all mass bins to obtain the relative contribution of each mass bin to the predicted detectable population. We performed an analogous normalization for the observed sample, calculating the fraction of confirmed planets in each mass bin relative to the total number of planets in the observational subsample. The resulting fractions for the different mass categories are also shown in Fig.~\ref{fig:Planetary-a-Histo-OR}.

The comparison with the transit detection probabilities provides an additional assessment of the potential detectability of the simulated population. When considering the overall fraction of planets with masses between 1 and 10\,M$_\oplus$, the TESS-weighted simulations are in reasonable agreement with the observed transiting population. A similarly good agreement is obtained for planets with masses between 10 and 100\,M$_\oplus$. However, when the low-mass population is considered in more detail, the TESS-weighted simulations predict a higher fraction of planets with masses below 3\,M$_\oplus$ and a lower fraction in the 3–10\,M$_\oplus$ range than observed. Notably, while the excess of planets below 3\,M$_\oplus$ was also found in the comparison with the CARMENES occurrence rates, good agreement with the radial-velocity estimates is obtained for planets more massive than 3\,M$_\oplus$. The discrepancy in the 3–10\,M$_\oplus$ range may partly reflect uncertainties in the planetary masses reported table PSCompPars of the NASA Exoplanet Archive. In particular, many of these masses were inferred from measured radii using mass-radius relationships and therefore depend on the adopted density assumptions. Such uncertainties could affect the assignment of planets to different mass bins, potentially contributing to the differences observed between the two comparisons.

 We also compared our results with the CARMENES sample \citep{Kaminski2025}, which includes eleven planets in the considered stellar-mass range, all below 3\,M$_\oplus$. This limited sample does not allow a meaningful comparison of relative occurrence rates across the full planetary mass range and was therefore excluded from the final comparison.

\begin{figure}
    \centering
    \includegraphics[width=1.\linewidth]{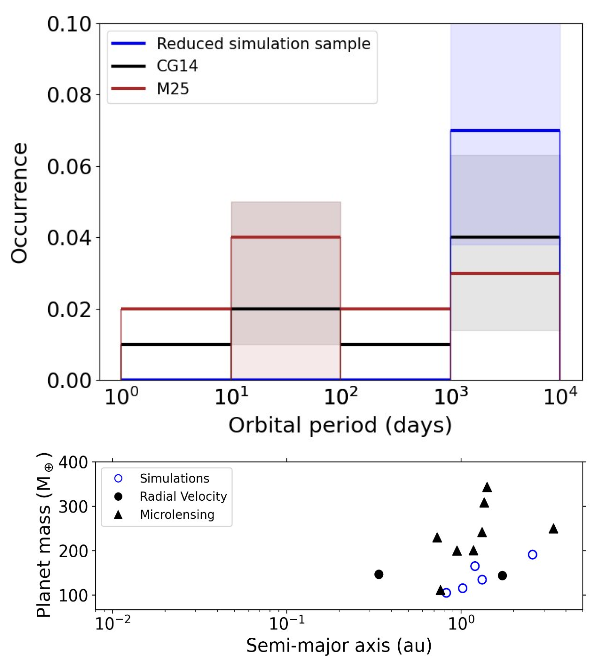}
    \caption{Comparison of simulated and observed giant planets. Top: Occurrence rates versus orbital period for simulated planets (blue) and observational estimates from radial velocity and microlensing surveys such as HARPS, OGLE, and MOA (\cite{Clanton2014}, black) together with recent estimates from HARPS (\cite{Mignon25}, brown). Shaded regions indicate observational (gray) and Poisson (light blue) uncertainties; bins without error bars denote upper limits. Bottom: Mass–semi-major-axis distribution of simulated planets (open blue circles) and observed planets detected by radial velocity (black circles) and microlensing (black triangles).}
    \label{fig:OR-giants}
\end{figure}

\subsection{Giant planets}

In our simulations, planets with masses above 66\,M$_\oplus$ form exclusively beyond 1\,au. As described in the previous sections, this is because, once planets reach this mass, their migration reverses direction and becomes outward, preventing them from remaining at smaller orbital separations and resulting in a lack of such planets within 1\,au \citep{Sanchez2026}.
Motivated by this result, we compared the occurrence rates of observed giant exoplanets with our reduced sample of simulations. In Fig.~\ref{fig:OR-giants}, we present the occurrence rates as a function of orbital period, corresponding to orbital separations 
$0.01<a/\mathrm{au}<5$ for our host star of 0.1\,M$_\odot$. For the observational sample, we used occurrence rates from radial velocity and microlensing surveys such as: the High Accuracy Radial velocity Planet Search (HARPS, \cite{Harps2003}), Optical Gravitational Lensing Experiment (OGLE, \cite{Ogle1992}), and Microlensing Observations in Astrophysics (MOA, \cite{MOA2001}), given by \cite{Clanton2014} for planets with masses between 100 and 1000\,M$_\oplus$. We additionally included the more recent occurrence rate constraints derived from HARPS for giant planets with masses between 100 and 3000\,M$_\oplus$ around stars less massive than 0.35\,M$_\odot$ \citep{Mignon25}. For planets with orbital periods between 1–10\,days and 100–1000\,days, observational occurrence rates are not accompanied by reported uncertainties and should therefore be interpreted as upper limits. For the simulated population, occurrence rates were calculated for each orbital period bin normalizing over the full set of 70 simulated planetary systems across all scenarios, with Poisson uncertainties. We note that calculating the occurrence rates using the full sample of 90 simulated planetary systems, including all explored scenarios (without excluding the cases with $M_{\rm {peb}}=30$\,M$_\oplus$ or $M_{\rm {gas}}=1$\,M$_{\rm {Jup}}$), yields very similar results, with only a slightly higher occurrence rate for planets located between 1 and 5\,au.

Our results show overall good agreement with the available occurrence-rate estimates. No giant planets form within\,1 au in our simulations, consistent with the low observational upper limits in this region. However, alternative formation channels may be required to explain the non-negligible occurrence rates inferred for giant planets with orbital periods between 10 and 100 days. At longer orbital periods, between $10^3$ and $10^4$\,days, the simulated occurrence rates are consistent with the estimates of \citet{Clanton2014} within the reported uncertainties, although the mean simulated occurrence rate is somewhat higher. The simulated rates are also higher than the upper limit reported by \citet{Mignon25}. Nevertheless, the overall agreement with the observational constraints supports the formation scenario proposed in this work, in which planet growth and migration beyond 1\,au can naturally produce cold giant planets. The difference with the lower observational constraint may indicate that different environmental conditions or formation efficiencies are required to reduce the occurrence of cold giant planets (further discussed in  Sect.~\ref{sec:discussions}).

Figure~\ref{fig:OR-giants} also shows the planetary mass–semi-major-axis distribution of the simulated and observed planets within the mass and orbital-period ranges adopted for the occurrence-rate estimates. The observed sample is extracted from the NASA Exoplanet Archive and includes planets detected through radial-velocity and microlensing observations. Within the parameter space considered here, the corresponding detection probabilities for the relevant instruments and surveys, including CARMENES and OGLE, are approximately unity. The observed sample can therefore be considered representative of the underlying planetary population in this region of parameter space, allowing for a direct comparison with the simulated planets.

\section{Discussion}
\label{sec:discussions}

Overall, our results demonstrate that the observationally motivated initial conditions explored here can produce planetary populations with properties broadly consistent with several observed features of close-in planets around late M dwarfs. In particular, this agreement is obtained for simulations with an initial pebble reservoir of $<30$\,M$_\oplus$ and an initial gas-disk mass $>1$\,M$_{\rm Jup}$, corresponding to relatively high gas surface densities (set by $\alpha_{\rm g}<10^{-3}$). Within this parameter space, close-in planets are broadly reproduced in terms of their masses, orbital separations, and occurrence rates, although some differences remain between the observational comparisons. In particular, while the simulated occurrence rates agree well with the CARMENES radial-velocity estimates for planets more massive than 3\,M$_\oplus$, they over-predict the occurrence of planets below this mass for orbital period less than 10 days. A similar excess of sub-3\,M$_\oplus$ planets is found in the comparison with transit-based estimates, whereas the simulations under-predict the occurrence of planets in the 3–10\,M$_\oplus$ range. The latter discrepancy may partly reflect uncertainties in the masses inferred from the radii of transiting planets. On the other hand, the excess of planets below 3\,M$_\oplus$ in our simulations may be related to the relatively short integration times (50\,Myr) and the fact that long-term dynamical evolution is not included, during which additional planet–planet collisions could occur and modify the mass distribution (described in Sect. \ref{sec:obs}). Nevertheless, close-in Earth-mass planets form naturally across all explored scenarios, demonstrating that their formation is a robust outcome of the initial conditions considered here. A clear transition emerges beyond 1\,au, where the simulations produce cold giant planets with masses between Saturn and Jupiter. These cold giant planets generally form in isolation in our simulations, with only one system retaining a cold giant accompanied by an inner rocky planet. In this system, the inner rocky planet migrates through the gas disk and reaches the inner disk edge during the gas-disk phase, thereby avoiding a potential close encounter or collision with the outer giant (further details in \cite{Sanchez2026}). Since this type of system has not yet been observationally identified, the occurrence of such a configuration cannot currently be constrained by observations.

Models with a large initial pebble reservoir (30~M$_\oplus$) tend to overproduce Neptune- and sub-Saturn-mass planets, while the low-mass gas-disk case ($M_{\rm gas}=1$\,M$_{\rm Jup}$) leads to an increase in planetary mass with orbital separation and an excess of close-in Neptune-mass planets. These results indicate that the explored range of initial disk conditions can naturally give rise to several of the characteristic features observed around late M dwarfs, while also highlighting the sensitivity of the resulting planetary population to the initial solid and gas reservoirs. We emphasize, however, that a broader and more extensive suite of simulations would be required to establish these trends through a statistically robust population-level comparison.

Planets less massive than Saturn with $a>0.2$\,au, do not form in isolation within our framework, suggesting that such populations may require alternative disk conditions or additional physical processes not explored here. Recent work also hints at a possible break in the occurrence rate of M-dwarf planets beyond 1\,au \citep{Claudia2026}, although such models do not include outward migration of giant planets and treat planetary growth in isolation, without N-body interactions. The exoplanet demographics in the 1–10\,au range remain poorly constrained, but will be significantly improved by future microlensing surveys, in particular with the Nancy Grace Roman Space Telescope \citep[e.g.][]{Spel2015,Akeson2019}.

We note a region of parameter space within $\sim0.02$\,au, corresponding to orbital periods shorter than $\sim3$\,days, that is depleted in planets more massive than 3\,M$_\oplus$ (as described in Fig.~\ref{fig:Planetary-a-Histo-OR}). This feature may be related to the so-called Neptune desert \citep[e.g.,][]{Mazeh2016}. In addition to this short-period depletion, the planetary mass distribution in our simulations exhibits other features that may qualitatively resemble structures observed in the radius distribution of exoplanets. In particular, we found a pronounced population of planets below 3\,M$_\oplus$, followed by a decline in the number of planets at higher masses. This transition may be qualitatively related to the radius valley, which separates the abundant population of smaller planets from larger sub-Neptunes. For M dwarfs, the radius valley is estimated to occur at approximately 1.7~R$_\oplus$ \citep{Cloutier2020,Venturini2024,Gijs2025}. Similarly, the more pronounced decline in our simulated population above 10\,M$_\oplus$ may be related to the transition toward the Neptune-sized population. This could qualitatively resemble the $\sim3$\,R$_\oplus$ radius cliff, which marks the decline in the occurrence of planets between the abundant sub-Neptune population and the rarer Neptune-sized planets. The radius cliff has been identified both in the observed exoplanet distribution and in occurrence rates corrected for survey completeness around Sun-like stars \citep[e.g.,][]{Howard2012,Peti2018,Datiilo2024,Aritra2026}, while recent studies suggest that its location may shift toward smaller radii around M dwarfs \citep{Yaptangco2026}. These possible connections remain tentative and warrant further investigation. In particular, a detailed treatment of planetary evolution and internal structure \citep[e.g.][]{Owen2019,Burn2024,Aritra2026}, incorporating the estimated rock, water, and gas mass fractions of the simulated planets, could help determine whether the features identified in the simulated mass distribution are also reflected in radius space. The importance of modeling planetary internal structure and composition is particularly relevant in light of recent observational studies combining precise radial-velocity mass measurements with compositional constraints, which suggest that planets around and below the radius gap orbiting solar-mass stars are broadly consistent with rocky compositions, with a sharp mass cut-off at approximately 10\,M$_\oplus$ \citep{Armstrong25}. Such studies highlight the importance of understanding the connection between planetary masses, internal compositions, and observed radii. In our simulations, compositional diversity, arising in part from the different accretion and collisional histories of individual planets, may similarly influence the resulting planetary radii and potentially shape the observable features of the population. A detailed investigation of these compositional and structural effects, however, is beyond the scope of this work.

In terms of planetary occurrence, our results are broadly consistent with estimates from radial velocity surveys, reproducing both the population of giant planets over a wide range of orbital periods (up to $10^{4}$\,days) and the close-in, low-mass planet population (within $10^{2}$\,days). However, the simulations tend to over-predict the occurrence of planets more massive than 10\,M$_\oplus$ on short-period orbits (1–10 days), as well as Saturn- to Jupiter-mass planets at intermediate and long periods ($10^{3}$–$10^{4}$ days). A plausible explanation for this discrepancy is the absence of pebble fragmentation in our model. In the inner regions of protoplanetary disks, silicate pebbles are expected to reach relative velocities of order 1–2 m s$^{-1}$ \citep[e.g.][]{Guttler2010}, leading to fragmentation that reduces pebble sizes and pebble flux. This, in turn, lowers the efficiency of pebble accretion and slows the growth of planetary cores \citep[e.g.][]{Birnstiel2012,Joanna2021}. Including pebble fragmentation may therefore reduce the formation efficiency of close-in planets and improve agreement with observed occurrence rates. In addition, our prescribed pebble flux does not explicitly enforce conservation of the global solid-mass reservoir, as would be the case in self-consistent dust-evolution models \citep[e.g.][]{Okuzumi2009,Birnstiel2012,Joanna2021,Nerea2024,Appelgren25}, where pebble production and depletion are coupled to the evolution of the dust reservoir. This could further affect the amount of material available for planet formation. We leave a detailed exploration of this effect in an upcoming work.

An important assumption in our gas-accretion model is the adopted envelope opacity. We assumed $\kappa_{\rm env}=0.1~{\rm cm^2\,g^{-1}}$ motivated by the fact that envelope opacities can be substantially lower than disk opacities ($1~{\rm cm^2\,g^{-1}}$, in our disk model), due to pebble filtering and subsequent grain sedimentation, coagulation, and evaporation within the planetary envelope (further discussed in \cite{Pan2024}). Adopting this relatively low opacity allows planets with core masses of $\sim5$~M$_\oplus$ to attain gas accretion rates of $10^{-5}$~M$_\oplus\,{\rm yr^{-1}}$. When the dependence of the local disk temperature is incorporated into the gas-accretion rate estimate following \citet{Piso2014}, the effective envelope opacity increases to $\kappa_{\rm env}\sim0.5~{\rm cm^2\,g^{-1}}$ at temperatures of 800~K, characteristic of the inner disk region during the first $\sim1$~Myr. Under these conditions, the same accretion rate of $10^{-5}$\,M$_\oplus\,{\rm yr^{-1}}$ is reached only when the core and envelope masses are comparable, with $M_{\rm core}=M_{\rm env}=5$\,M$_\oplus$. These results demonstrate that the assumed envelope opacity plays a critical role in determining whether relatively low-mass planetary cores can trigger runaway gas accretion within the first $\sim1$\,Myr, thereby influencing the formation of the cold giant planets produced in our simulations. Moreover, recent studies have highlighted additional physical processes that should be considered when estimating gas accretion rates onto planetary cores. For example, 3D simulations show that gas can flow through the outer planetary envelope without being accreted, resulting in net accretion rates lower than the gas flow rates \citep{Lambrechts2019b}. Furthermore, the interplay between solid-accretion heating and radiative cooling affects the envelope structure and its exchange of gas with the surrounding disk \citep{Kuwahara26}. These processes highlight the limitations of simplified gas-accretion prescriptions and their potential impact on predicted planetary masses. A systematic investigation of the effects of varying envelope opacity and incorporating a more detailed treatment of these processes is beyond the scope of this work and is deferred to future studies.

In our model, we neglect both dust and thermal torques \citep[e.g.][]{Pablo2015,Masset2017,Pablo2018}, as these effects are expected to primarily influence low-mass embryos ($\lesssim 0.5$\,M$_\oplus$) during the early stages of migration. In the context of late M dwarf systems, their impact is therefore likely limited to the initial phases of planetary growth. However, the role of these torques in shaping the early evolution of low-mass populations around M dwarfs remains unexplored and should be investigated in future work, although they have been studied for Sun-like stars in recent works \citep{Octavio2019,Octavio2023,Octavio2025}. In addition, our simulations are not extended to Gyr timescales. As a result, potential long-term dynamical instabilities are not captured, and processes such as tidal and magnetic star–planet interactions may become relevant over these timescales \citep[e.g.][]{Bolmont2012,Ahuir2021}. While the final orbital separations are not expected to change significantly, a more detailed assessment of their impact on the long-term orbital architecture of planetary systems is left for future studies.

Many of our simulated Earth-mass and super-Earth planets are able to accrete a significant atmosphere during the disk phase. The long-term evolution and potential loss of these atmospheres on Gyr timescales remains an open question. However, it could be that in cases where the atmosphere represents a high percentage of the planetary mass, some fraction of the primordial envelope may be retained \citep[e.g.][]{Johnstone2019,Word2022}. A significant number of these planets are also located within the habitable zone of their host systems \citep[e.g.][]{Kopparapu2013,Bolmont2016,Shields2016}. It is therefore of particular interest to assess the long-term atmospheric retention or loss in these objects, as this directly affects their potential habitability. Such an analysis is beyond the scope of this work and will be addressed in a future study.

\section{Conclusions}
\label{sec:conclusions}

In this work, we investigate the formation pathways of planets around a 0.1\,M$_\odot$ star using N-body simulations that account for planet–disk interactions and star–planet tidal effects. We follow the evolution of a population of planetary embryos undergoing pebble and gas accretion within long-lived disks characterized by low turbulent viscosity ($\alpha_{\rm t}=10^{-4}$) and a lifetime of 10\,Myr. Our models assume an initial pebble reservoir embedded in a compact disk (with radii $<40$\,au), with efficient pebble accretion regulated by a time-dependent pebble flux.

Our results show that planets with masses up to $\sim66$\,M$_\oplus$ can form within 0.2\,au, reproducing the observed mass and orbital distributions. These systems emerge from pebble reservoirs less than 30\,M$_\oplus$ in massive gas disks of 5–10\,M$_{\rm Jup}$. The simulated occurrence rates of planets with masses below 100 M$_\oplus$ and periods shorter than 100 days are broadly consistent with radial-velocity surveys, although an over-prediction is found for planets below 3 M$_\oplus$. Giant planets ($>100$\,M$_\oplus$) at 1–-10\,au are consistent with radial-velocity and microlensing constraints.

These findings highlight the importance of compact, low-viscosity protoplanetary disks and the initial solid and gas reservoirs, in shaping planetary populations around late M dwarfs. In addition, planet–planet interactions play a crucial role in determining the final orbital architectures and mass distributions, ultimately contributing to the diversity of planetary systems around very low-mass stars.

\begin{acknowledgements}
    This work was performed using the compute resources from
the Academic Leiden Interdisciplinary Cluster Environment (ALICE) provided
by Leiden University. This work made use of the NASA Exoplanet Archive,
which is operated by the California Institute of Technology, under contract with
the National Aeronautics and Space Administration under the Exoplanet Exploration Program. G.D.M. acknowledges support from ANID Fondecyt Regular 1252141, from ANID Basal FB210003, and from the "Programa de Inserción Académica 2025 de la Vicerrectoría Académica y Prorrectoría de la Pontificia Universidad Católica de Chile". We thank the referee for their constructive comments, which have helped us improve the clarity of this work.
   
\end{acknowledgements}

\bibliographystyle{aa} 
\bibliography{biblioUp} 

@ARTICLE{Claudia2026,
       author = {{Danti}, Claudia and {Lambrechts}, Michiel and {Diamond-Lowe}, Hannah},
        title = "{A break in planet occurrence near the pebble isolation mass should be observable by the Roman microlensing survey}",
      journal = {\aap},
         year = 2026,
        month = may,
       volume = {709},
          eid = {L8},
        pages = {L8},
          doi = {10.1051/0004-6361/202659089},
archivePrefix = {arXiv},
       eprint = {2603.28400},
 primaryClass = {astro-ph.EP},
       adsurl = {https://scixplorer.org/abs/2026A&A...709L...8D}
}

@ARTICLE{Osmar2025,
       author = {{Guerra-Alvarado}, Osmar M. and {van der Marel}, Nienke and {Williams}, Jonathan P. and {Pinilla}, Paola and {Mulders}, Gijs D. and {Lambrechts}, Michiel and {Sanchez}, Mariana},
        title = "{A high-resolution survey of protoplanetary disks in Lupus and the nature of compact disks}",
      journal = {\aap},
         year = 2025,
        month = apr,
       volume = {696},
          eid = {A232},
        pages = {A232},
          doi = {10.1051/0004-6361/202453338},
archivePrefix = {arXiv},
       eprint = {2503.19504},
 primaryClass = {astro-ph.EP},
       adsurl = {https://scixplorer.org/abs/2025A&A...696A.232G}
}

@ARTICLE{Appelgren25,
       author = {{Appelgren}, J. and {Johansen}, A. and {Lambrechts}, M. and {J{\o}rgensen}, J. and {van der Marel}, N. and {Ohashi}, N. and {Tobin}, J.},
        title = "{The evolution of the flux-size relationship in protoplanetary discs by viscous evolution and radial pebble drift}",
      journal = {\aap},
         year = 2025,
        month = feb,
       volume = {694},
          eid = {A311},
        pages = {A311},
          doi = {10.1051/0004-6361/202450923},
archivePrefix = {arXiv},
       eprint = {2501.04411},
 primaryClass = {astro-ph.EP},
       adsurl = {https://ui.adsabs.harvard.edu/abs/2025A&A...694A.311A}
}

@ARTICLE{Obertas2017,
       author = {{Obertas}, Alysa and {Van Laerhoven}, Christa and {Tamayo}, Daniel},
        title = "{The stability of tightly-packed, evenly-spaced systems of Earth-mass planets orbiting a Sun-like star}",
      journal = {\icarus},
         year = 2017,
        month = sep,
       volume = {293},
        pages = {52-58},
          doi = {10.1016/j.icarus.2017.04.010},
archivePrefix = {arXiv},
       eprint = {1703.08426},
 primaryClass = {astro-ph.EP},
       adsurl = {https://scixplorer.org/abs/2017Icar..293...52O}
}

@ARTICLE{Piso2014,
       author = {{Piso}, Ana-Maria A. and {Youdin}, Andrew N.},
        title = "{On the Minimum Core Mass for Giant Planet Formation at Wide Separations}",
      journal = {\apj},
         year = 2014,
        month = may,
       volume = {786},
       number = {1},
          eid = {21},
        pages = {21},
          doi = {10.1088/0004-637X/786/1/21},
archivePrefix = {arXiv},
       eprint = {1311.0011},
 primaryClass = {astro-ph.EP},
       adsurl = {https://ui.adsabs.harvard.edu/abs/2014ApJ...786...21P}
}

@ARTICLE{Kuwahara26,
       author = {{Kuwahara}, Ayumu and {Lambrechts}, Michiel and {Zhang}, Minghao and {Dong}, Ruobing and {Nomura}, Hideko},
        title = "{Cooling-regulated gas accretion onto gap-opening planets}",
      journal = {\aap},
         year = 2026,
        month = oct,
       volume = {714},
          eid = {A300},
        pages = {A300},
          doi = {10.1051/0004-6361/202660736},
archivePrefix = {arXiv},
       eprint = {2608.28019},
 primaryClass = {astro-ph.EP},
       adsurl = {https://scixplorer.org/abs/2026A&A...714A.300K}
}

@ARTICLE{Lambrechts2019b,
       author = {{Lambrechts}, M. and {Lega}, E. and {Nelson}, R.~P. and {Crida}, A. and {Morbidelli}, A.},
        title = "{Quasi-static contraction during runaway gas accretion onto giant planets}",
      journal = {\aap},
         year = 2019,
        month = oct,
       volume = {630},
          eid = {A82},
        pages = {A82},
          doi = {10.1051/0004-6361/201834413},
archivePrefix = {arXiv},
       eprint = {1907.06362},
 primaryClass = {astro-ph.EP},
       adsurl = {https://ui.adsabs.harvard.edu/abs/2019A&A...630A..82L}
}

@ARTICLE{Stammler23,
       author = {{Stammler}, Sebastian Markus and {Lichtenberg}, Tim and {Dr{\k{a}}{\.z}kowska}, Joanna and {Birnstiel}, Tilman},
        title = "{Leaky dust traps: How fragmentation impacts dust filtering by planets}",
      journal = {\aap},
         year = 2023,
        month = feb,
       volume = {670},
          eid = {L5},
        pages = {L5},
          doi = {10.1051/0004-6361/202245512},
archivePrefix = {arXiv},
       eprint = {2301.05505},
 primaryClass = {astro-ph.EP},
       adsurl = {https://ui.adsabs.harvard.edu/abs/2023A&A...670L...5S}
}

@ARTICLE{Houge2026,
       author = {{Houge}, Adrien and {Johansen}, Anders and {Banzatti}, Andrea and {Grant}, Sierra},
        title = "{How leaky? A large parameter study of leaky dust traps to quantify the transport of pebbles and ice in protoplanetary discs}",
      journal = {\aap},
         year = 2026,
        month = jun,
       volume = {710},
          eid = {A79},
        pages = {A79},
          doi = {10.1051/0004-6361/202659705},
archivePrefix = {arXiv},
       eprint = {2604.11925},
 primaryClass = {astro-ph.EP},
       adsurl = {https://ui.adsabs.harvard.edu/abs/2026A&A...710A..79H}
}

@ARTICLE{Okuzumi2009,
       author = {{Okuzumi}, Satoshi},
        title = "{Electric Charging of Dust Aggregates and its Effect on Dust Coagulation in Protoplanetary Disks}",
      journal = {\apj},
         year = 2009,
        month = jun,
       volume = {698},
       number = {2},
        pages = {1122-1135},
          doi = {10.1088/0004-637X/698/2/1122},
archivePrefix = {arXiv},
       eprint = {0901.2886},
 primaryClass = {astro-ph.EP},
       adsurl = {https://ui.adsabs.harvard.edu/abs/2009ApJ...698.1122O}
}

@ARTICLE{Nerea2024,
       author = {{Gurrutxaga}, Nerea and {Johansen}, Anders and {Lambrechts}, Michiel and {Appelgren}, Johan},
        title = "{Formation of wide-orbit giant planets in protoplanetary disks with a decreasing pebble flux}",
      journal = {\aap},
         year = 2024,
        month = feb,
       volume = {682},
          eid = {A43},
        pages = {A43},
          doi = {10.1051/0004-6361/202348020},
archivePrefix = {arXiv},
       eprint = {2311.04365},
 primaryClass = {astro-ph.EP},
       adsurl = {https://ui.adsabs.harvard.edu/abs/2024A&A...682A..43G}
}

@ARTICLE{Birnstiel2012,
       author = {{Birnstiel}, T. and {Klahr}, H. and {Ercolano}, B.},
        title = "{A simple model for the evolution of the dust population in protoplanetary disks}",
      journal = {\aap},
         year = 2012,
        month = mar,
       volume = {539},
          eid = {A148},
        pages = {A148},
          doi = {10.1051/0004-6361/201118136},
archivePrefix = {arXiv},
       eprint = {1201.5781},
 primaryClass = {astro-ph.EP},
       adsurl = {https://ui.adsabs.harvard.edu/abs/2012A&A...539A.148B}
}

@ARTICLE{Shibata2020,
       author = {{Shibata}, Sho and {Helled}, Ravit and {Ikoma}, Masahiro},
        title = "{The origin of the high metallicity of close-in giant exoplanets. Combined effects of resonant and aerodynamic shepherding}",
      journal = {\aap},
         year = 2020,
        month = jan,
       volume = {633},
          eid = {A33},
        pages = {A33},
          doi = {10.1051/0004-6361/201936700},
archivePrefix = {arXiv},
       eprint = {1911.02292},
 primaryClass = {astro-ph.EP},
       adsurl = {https://ui.adsabs.harvard.edu/abs/2020A&A...633A..33S}
}

@ARTICLE{Bitsch2017,
       author = {{Madhusudhan}, Nikku and {Bitsch}, Bertram and {Johansen}, Anders and {Eriksson}, Linn},
        title = "{Atmospheric signatures of giant exoplanet formation by pebble accretion}",
      journal = {\mnras},
         year = 2017,
        month = aug,
       volume = {469},
       number = {4},
        pages = {4102-4115},
          doi = {10.1093/mnras/stx1139},
archivePrefix = {arXiv},
       eprint = {1611.03083},
 primaryClass = {astro-ph.EP},
       adsurl = {https://ui.adsabs.harvard.edu/abs/2017MNRAS.469.4102M}
}

@ARTICLE{Danti2023,
       author = {{Danti}, C. and {Bitsch}, B. and {Mah}, J.},
        title = "{Composition of giant planets: The roles of pebbles and planetesimals}",
      journal = {\aap},
         year = 2023,
        month = nov,
       volume = {679},
          eid = {L7},
        pages = {L7},
          doi = {10.1051/0004-6361/202347501},
archivePrefix = {arXiv},
       eprint = {2310.02886},
 primaryClass = {astro-ph.EP},
       adsurl = {https://ui.adsabs.harvard.edu/abs/2023A&A...679L...7D}
}

@ARTICLE{Schlecker2022,
       author = {{Schlecker}, M. and {Burn}, R. and {Sabotta}, S. and {Seifert}, A. and {Henning}, Th. and {Emsenhuber}, A. and {Mordasini}, C. and {Reffert}, S. and {Shan}, Y. and {Klahr}, H.},
        title = "{RV-detected planets around M dwarfs: Challenges for core accretion models}",
      journal = {\aap},
         year = 2022,
        month = aug,
       volume = {664},
          eid = {A180},
        pages = {A180},
          doi = {10.1051/0004-6361/202142543},
archivePrefix = {arXiv},
       eprint = {2205.12971},
 primaryClass = {astro-ph.EP},
       adsurl = {https://ui.adsabs.harvard.edu/abs/2022A&A...664A.180S}
}

@ARTICLE{Pan2025,
       author = {{Pan}, Mengrui and {Liu}, Beibei and {Jiang}, Linjie and {Xie}, Jiwei and {Zhu}, Wei and {Ribas}, Ignasi},
        title = "{Dependence of Planet Populations on Stellar Mass and Metallicity: A Pebble-accretion-based Planet Population Synthesis Model}",
      journal = {\apj},
         year = 2025,
        month = may,
       volume = {985},
       number = {1},
          eid = {7},
        pages = {7},
          doi = {10.3847/1538-4357/adc7a9},
archivePrefix = {arXiv},
       eprint = {2504.00296},
 primaryClass = {astro-ph.EP},
       adsurl = {https://ui.adsabs.harvard.edu/abs/2025ApJ...985....7P}
}

@ARTICLE{Dugaro2016,
       author = {{Dugaro}, A. and {de El{\'\i}a}, G.~C. and {Brunini}, A. and {Guilera}, O.~M.},
        title = "{Terrestrial planets and water delivery around low-mass stars}",
      journal = {\aap},
         year = 2016,
        month = nov,
       volume = {596},
          eid = {A54},
        pages = {A54},
          doi = {10.1051/0004-6361/201628355},
       adsurl = {https://ui.adsabs.harvard.edu/abs/2016A&A...596A..54D}
}

@ARTICLE{Harps2003,
       author = {{Mayor}, M. and {Pepe}, F. and {Queloz}, D. and {Bouchy}, F. and {Rupprecht}, G. and {Lo Curto}, G. and {Avila}, G. and {Benz}, W. and {Bertaux}, J.-L. and {Bonfils}, X. and et al.},
        title = "{Setting New Standards with HARPS}",
      journal = {The Messenger},
         year = 2003,
        month = dec,
       volume = {114},
        pages = {20-24},
       adsurl = {https://scixplorer.org/abs/2003Msngr.114...20M}
}

@INPROCEEDINGS{Carmenes2014,
       author = {{Quirrenbach}, A. and {Amado}, P.~J. and {Caballero}, J.~A. and {Mundt}, R. and {Reiners}, A. and {Ribas}, I. and {Seifert}, W. and {Abril}, M. and {Aceituno}, J. and {Alonso-Floriano}, F.~J. and et al.},
        title = "{CARMENES instrument overview}",
    booktitle = {Ground-based and Airborne Instrumentation for Astronomy V},
         year = 2014,
       editor = {{Ramsay}, Suzanne K. and {McLean}, Ian S. and {Takami}, Hideki},
       series = {Society of Photo-Optical Instrumentation Engineers (SPIE) Conference Series},
       volume = {9147},
        month = jul,
          eid = {91471F},
        pages = {91471F},
          doi = {10.1117/12.2056453},
       adsurl = {https://scixplorer.org/abs/2014SPIE.9147E..1FQ}
}

@ARTICLE{Kepler2010,
       author = {{Borucki}, William J. and {Koch}, David and {Basri}, Gibor and {Batalha}, Natalie and {Brown}, Timothy and {Caldwell}, Douglas and {Caldwell}, John and {Christensen-Dalsgaard}, J{\o}rgen and {Cochran}, William D. and {DeVore}, Edna and et al.},
        title = "{Kepler Planet-Detection Mission: Introduction and First Results}",
      journal = {Science},
         year = 2010,
        month = feb,
       volume = {327},
       number = {5968},
        pages = {977},
          doi = {10.1126/science.1185402},
       adsurl = {https://scixplorer.org/abs/2010Sci...327..977B}
}

@ARTICLE{MOA2001,
       author = {{Bond}, I.~A. and {Abe}, F. and {Dodd}, R.~J. and {Hearnshaw}, J.~B. and {Honda}, M. and {Jugaku}, J. and {Kilmartin}, P.~M. and {Marles}, A. and {Masuda}, K. and {Matsubara}, Y. and et al.},
        title = "{Real-time difference imaging analysis of MOA Galactic bulge observations during 2000}",
      journal = {\mnras},
         year = 2001,
        month = nov,
       volume = {327},
       number = {3},
        pages = {868-880},
          doi = {10.1046/j.1365-8711.2001.04776.x},
archivePrefix = {arXiv},
       eprint = {astro-ph/0102181},
 primaryClass = {astro-ph},
       adsurl = {https://scixplorer.org/abs/2001MNRAS.327..868B}
}

@ARTICLE{K22014,
       author = {{Howell}, Steve B. and {Sobeck}, Charlie and {Haas}, Michael and {Still}, Martin and {Barclay}, Thomas and {Mullally}, Fergal and {Troeltzsch}, John and {Aigrain}, Suzanne and {Bryson}, Stephen T. and {Caldwell}, Doug and et al.},
        title = "{The K2 Mission: Characterization and Early Results}",
      journal = {\pasp},
         year = 2014,
        month = apr,
       volume = {126},
       number = {938},
        pages = {398},
          doi = {10.1086/676406},
archivePrefix = {arXiv},
       eprint = {1402.5163},
 primaryClass = {astro-ph.IM},
       adsurl = {https://scixplorer.org/abs/2014PASP..126..398H}
}

@ARTICLE{Ogle1992,
       author = {{Udalski}, A. and {Szymanski}, M. and {Kaluzny}, J. and {Kubiak}, M. and {Mateo}, Mario},
        title = "{The Optical Gravitational Lensing Experiment}",
      journal = {\actaa},
         year = 1992,
        month = oct,
       volume = {42},
        pages = {253-284},
       adsurl = {https://scixplorer.org/abs/1992AcA....42..253U}
}

@ARTICLE{Emsen2021,
       author = {{Emsenhuber}, Alexandre and {Mordasini}, Christoph and {Burn}, Remo and {Alibert}, Yann and {Benz}, Willy and {Asphaug}, Erik},
        title = "{The New Generation Planetary Population Synthesis (NGPPS). I. Bern global model of planet formation and evolution, model tests, and emerging planetary systems}",
      journal = {\aap},
         year = 2021,
        month = dec,
       volume = {656},
          eid = {A69},
        pages = {A69},
          doi = {10.1051/0004-6361/202038553},
archivePrefix = {arXiv},
       eprint = {2007.05561},
 primaryClass = {astro-ph.EP},
       adsurl = {https://ui.adsabs.harvard.edu/abs/2021A&A...656A..69E}
}

@ARTICLE{Saphira2026,
       author = {{Brandenberger}, S.~N. and {Sanchez}, M. and {Van der Marel}, N. and {Vidotto}, A.~A. and {Miguel}, Y.},
        title = "{The role of inner disk edges in shaping ultra-short-period planet systems around late M dwarfs}",
      journal = {\aap},
         year = 2026,
        month = may,
       volume = {709},
          eid = {A115},
        pages = {A115},
          doi = {10.1051/0004-6361/202558380},
archivePrefix = {arXiv},
       eprint = {2603.26204},
 primaryClass = {astro-ph.EP},
       adsurl = {https://scixplorer.org/abs/2026A&A...709A.115B}
}

@ARTICLE{Sanchez2026,
       author = {{Sanchez}, M. and {van der Marel}, N. and {Lambrechts}, M. and {Paardekooper}, S. and {Miguel}, Y.},
        title = "{Formation of cold giant planets around late M dwarfs via core accretion and the fate of inner rocky worlds}",
      journal = {\aap},
         year = 2026,
        month = jan,
       volume = {705},
          eid = {A120},
        pages = {A120},
          doi = {10.1051/0004-6361/202557519},
archivePrefix = {arXiv},
       eprint = {2512.06115},
 primaryClass = {astro-ph.EP},
       adsurl = {https://ui.adsabs.harvard.edu/abs/2026A&A...705A.120S}
}

@ARTICLE{Michel2021,
       author = {{Michel}, Arnaud and {van der Marel}, Nienke and {Matthews}, Brenda C.},
        title = "{Bridging the Gap between Protoplanetary and Debris Disks: Separate Evolution of Millimeter and Micrometer-sized Dust}",
      journal = {\apj},
         year = 2021,
        month = nov,
       volume = {921},
       number = {1},
          eid = {72},
        pages = {72},
          doi = {10.3847/1538-4357/ac1bbb},
archivePrefix = {arXiv},
       eprint = {2104.05894},
 primaryClass = {astro-ph.EP},
       adsurl = {https://ui.adsabs.harvard.edu/abs/2021ApJ...921...72M}
}

@ARTICLE{Tycho2020,
       author = {{Tychoniec}, {\L}ukasz and {Manara}, Carlo F. and {Rosotti}, Giovanni P. and {van Dishoeck}, Ewine F. and {Cridland}, Alexander J. and {Hsieh}, Tien-Hao and {Murillo}, Nadia M. and {Segura-Cox}, Dominique and {van Terwisga}, Sierk E. and {Tobin}, John J.},
        title = "{Dust masses of young disks: constraining the initial solid reservoir for planet formation}",
      journal = {\aap},
         year = 2020,
        month = aug,
       volume = {640},
          eid = {A19},
        pages = {A19},
          doi = {10.1051/0004-6361/202037851},
archivePrefix = {arXiv},
       eprint = {2006.02812},
 primaryClass = {astro-ph.EP},
       adsurl = {https://ui.adsabs.harvard.edu/abs/2020A&A...640A..19T}
}

@ARTICLE{Kaminski2025,
       author = {{Kaminski}, A. and {Sabotta}, S. and {Kemmer}, J. and {Chaturvedi}, P. and {Burn}, R. and {Morales}, J.~C. and {Caballero}, J.~A. and {Ribas}, I. and {Reiners}, A. and {Quirrenbach}, A. and {Amado}, P.~J. and {B{\'e}jar}, V.~J.~S. and {Dreizler}, S. and {Guenther}, E.~W. and {Hatzes}, A.~P. and {Henning}, Th. and {K{\"u}rster}, M. and {Montes}, D. and {Nagel}, E. and {Pall{\'e}}, E. and {Pinter}, V. and {Reffert}, S. and {Schlecker}, M. and {Shan}, Y. and {Trifonov}, T. and {Osorio}, M.~R. Zapatero and {Zechmeister}, M.},
        title = "{The CARMENES search for exoplanets around M dwarfs: Occurrence rates of Earth-like planets around very low-mass stars}",
      journal = {\aap},
         year = 2025,
        month = apr,
       volume = {696},
          eid = {A101},
        pages = {A101},
          doi = {10.1051/0004-6361/202453381},
archivePrefix = {arXiv},
       eprint = {2504.03364},
 primaryClass = {astro-ph.EP},
       adsurl = {https://ui.adsabs.harvard.edu/abs/2025A&A...696A.101K}
}

@ARTICLE{Peti2018,
       author = {{Petigura}, Erik A. and {Marcy}, Geoffrey W. and {Winn}, Joshua N. and {Weiss}, Lauren M. and {Fulton}, Benjamin J. and {Howard}, Andrew W. and {Sinukoff}, Evan and {Isaacson}, Howard and {Morton}, Timothy D. and {Johnson}, John Asher},
        title = "{The California-Kepler Survey. IV. Metal-rich Stars Host a Greater Diversity of Planets}",
      journal = {\aj},
         year = 2018,
        month = feb,
       volume = {155},
       number = {2},
          eid = {89},
        pages = {89},
          doi = {10.3847/1538-3881/aaa54c},
archivePrefix = {arXiv},
       eprint = {1712.04042},
 primaryClass = {astro-ph.EP},
       adsurl = {https://ui.adsabs.harvard.edu/abs/2018AJ....155...89P}
}

@ARTICLE{Spel2015,
       author = {{Spergel}, D. and {Gehrels}, N. and {Baltay}, C. and {Bennett}, D. and {Breckinridge}, J. and {Donahue}, M. and {Dressler}, A. and {Gaudi}, B.~S. and {Greene}, T. and {Guyon}, O. and {Hirata}, C. and {Kalirai}, J. and {Kasdin}, N.~J. and {Macintosh}, B. and {Moos}, W. and {Perlmutter}, S. and {Postman}, M. and {Rauscher}, B. and {Rhodes}, J. and {Wang}, Y. and {Weinberg}, D. and {Benford}, D. and {Hudson}, M. and {Jeong}, W.-S. and {Mellier}, Y. and {Traub}, W. and {Yamada}, T. and {Capak}, P. and {Colbert}, J. and {Masters}, D. and {Penny}, M. and {Savransky}, D. and {Stern}, D. and {Zimmerman}, N. and {Barry}, R. and {Bartusek}, L. and {Carpenter}, K. and {Cheng}, E. and {Content}, D. and {Dekens}, F. and {Demers}, R. and {Grady}, K. and {Jackson}, C. and {Kuan}, G. and {Kruk}, J. and {Melton}, M. and {Nemati}, B. and {Parvin}, B. and {Poberezhskiy}, I. and {Peddie}, C. and {Ruffa}, J. and {Wallace}, J.~K. and {Whipple}, A. and {Wollack}, E. and {Zhao}, F.},
        title = "{Wide-Field InfrarRed Survey Telescope-Astrophysics Focused Telescope Assets WFIRST-AFTA 2015 Report}",
      journal = {arXiv e-prints},
         year = 2015,
        month = mar,
          eid = {arXiv:1503.03757},
        pages = {arXiv:1503.03757},
          doi = {10.48550/arXiv.1503.03757},
archivePrefix = {arXiv},
       eprint = {1503.03757},
 primaryClass = {astro-ph.IM},
       adsurl = {https://ui.adsabs.harvard.edu/abs/2015arXiv150303757S}
}

@ARTICLE{Johnstone2019,
       author = {{Johnstone}, C.~P. and {Khodachenko}, M.~L. and {L{\"u}ftinger}, T. and {Kislyakova}, K.~G. and {Lammer}, H. and {G{\"u}del}, M.},
        title = "{Extreme hydrodynamic losses of Earth-like atmospheres in the habitable zones of very active stars}",
      journal = {\aap},
         year = 2019,
        month = apr,
       volume = {624},
          eid = {L10},
        pages = {L10},
          doi = {10.1051/0004-6361/201935279},
archivePrefix = {arXiv},
       eprint = {1904.01063},
 primaryClass = {astro-ph.EP},
       adsurl = {https://ui.adsabs.harvard.edu/abs/2019A&A...624L..10J}
}

@ARTICLE{Bolmont2016,
       author = {{Bolmont}, Emeline and {Libert}, Anne-Sophie and {Leconte}, Jeremy and {Selsis}, Franck},
        title = "{Habitability of planets on eccentric orbits: Limits of the mean flux approximation}",
      journal = {\aap},
         year = 2016,
        month = jun,
       volume = {591},
          eid = {A106},
        pages = {A106},
          doi = {10.1051/0004-6361/201628073},
archivePrefix = {arXiv},
       eprint = {1604.06091},
 primaryClass = {astro-ph.EP},
       adsurl = {https://ui.adsabs.harvard.edu/abs/2016A&A...591A.106B}
}

@ARTICLE{Shields2016,
       author = {{Shields}, Aomawa L. and {Ballard}, Sarah and {Johnson}, John Asher},
        title = "{The habitability of planets orbiting M-dwarf stars}",
      journal = {\physrep},
         year = 2016,
        month = dec,
       volume = {663},
        pages = {1},
          doi = {10.1016/j.physrep.2016.10.003},
archivePrefix = {arXiv},
       eprint = {1610.05765},
 primaryClass = {astro-ph.EP},
       adsurl = {https://ui.adsabs.harvard.edu/abs/2016PhR...663....1S}
}

@ARTICLE{Word2022,
       author = {{Wordsworth}, Robin and {Kreidberg}, Laura},
        title = "{Atmospheres of Rocky Exoplanets}",
      journal = {\araa},
         year = 2022,
        month = aug,
       volume = {60},
        pages = {159-201},
          doi = {10.1146/annurev-astro-052920-125632},
archivePrefix = {arXiv},
       eprint = {2112.04663},
 primaryClass = {astro-ph.EP},
       adsurl = {https://ui.adsabs.harvard.edu/abs/2022ARA&A..60..159W}
}

@ARTICLE{Masset2017,
       author = {{Masset}, Fr{\'e}d{\'e}ric S.},
        title = "{Coorbital thermal torques on low-mass protoplanets}",
      journal = {\mnras},
         year = 2017,
        month = dec,
       volume = {472},
       number = {4},
        pages = {4204-4219},
          doi = {10.1093/mnras/stx2271},
archivePrefix = {arXiv},
       eprint = {1708.09807},
 primaryClass = {astro-ph.EP},
       adsurl = {https://ui.adsabs.harvard.edu/abs/2017MNRAS.472.4204M}
}

@ARTICLE{Pablo2015,
       author = {{Ben{\'\i}tez-Llambay}, Pablo and {Masset}, Fr{\'e}d{\'e}ric and {Koenigsberger}, Gloria and {Szul{\'a}gyi}, Judit},
        title = "{Planet heating prevents inward migration of planetary cores}",
      journal = {\nat},
         year = 2015,
        month = apr,
       volume = {520},
       number = {7545},
        pages = {63-65},
          doi = {10.1038/nature14277},
archivePrefix = {arXiv},
       eprint = {1510.01778},
 primaryClass = {astro-ph.EP},
       adsurl = {https://ui.adsabs.harvard.edu/abs/2015Natur.520...63B}
}

@ARTICLE{Octavio2019,
       author = {{Guilera}, O.~M. and {Cuello}, N. and {Montesinos}, M. and {Miller Bertolami}, M.~M. and {Ronco}, M.~P. and {Cuadra}, J. and {Masset}, F.~S.},
        title = "{Thermal torque effects on the migration of growing low-mass planets}",
      journal = {\mnras},
         year = 2019,
        month = jul,
       volume = {486},
       number = {4},
        pages = {5690-5708},
          doi = {10.1093/mnras/stz1158},
archivePrefix = {arXiv},
       eprint = {1904.11047},
 primaryClass = {astro-ph.EP},
       adsurl = {https://ui.adsabs.harvard.edu/abs/2019MNRAS.486.5690G}
}

@ARTICLE{Octavio2023,
       author = {{Guilera}, Octavio M. and {Benitez-Llambay}, Pablo and {Miller Bertolami}, Marcelo M. and {Pessah}, Martin E.},
        title = "{Quantifying the Impact of the Dust Torque on the Migration of Low-mass Planets}",
      journal = {\apj},
         year = 2023,
        month = aug,
       volume = {953},
       number = {1},
          eid = {97},
        pages = {97},
          doi = {10.3847/1538-4357/acd2cb},
archivePrefix = {arXiv},
       eprint = {2305.02140},
 primaryClass = {astro-ph.EP},
       adsurl = {https://ui.adsabs.harvard.edu/abs/2023ApJ...953...97G}
}

@ARTICLE{Octavio2025,
       author = {{Guilera}, Octavio M. and {Benitez-Llambay}, Pablo and {Miller Bertolami}, Marcelo M. and {Pessah}, Martin E.},
        title = "{Quantifying the Impact of the Dust Torque on the Migration of Low-mass Planets. II. The Role of Pebble Accretion in Planet Growth within a Global Planet Formation Model}",
      journal = {\apj},
         year = 2025,
        month = jun,
       volume = {986},
       number = {2},
          eid = {199},
        pages = {199},
          doi = {10.3847/1538-4357/add92a},
archivePrefix = {arXiv},
       eprint = {2501.16169},
 primaryClass = {astro-ph.EP},
       adsurl = {https://ui.adsabs.harvard.edu/abs/2025ApJ...986..199G}
}

@ARTICLE{Pablo2018,
       author = {{Ben{\'\i}tez-Llambay}, Pablo and {Pessah}, Martin E.},
        title = "{Torques Induced by Scattered Pebble-flow in Protoplanetary Disks}",
      journal = {\apjl},
         year = 2018,
        month = mar,
       volume = {855},
       number = {2},
          eid = {L28},
        pages = {L28},
          doi = {10.3847/2041-8213/aab2ae},
archivePrefix = {arXiv},
       eprint = {1801.07913},
 primaryClass = {astro-ph.EP},
       adsurl = {https://ui.adsabs.harvard.edu/abs/2018ApJ...855L..28B}
}

@ARTICLE{Ahuir2021,
       author = {{Ahuir}, J. and {Strugarek}, A. and {Brun}, A.-S. and {Mathis}, S.},
        title = "{Magnetic and tidal migration of close-in planets. Influence of secular evolution on their population}",
      journal = {\aap},
         year = 2021,
        month = jun,
       volume = {650},
          eid = {A126},
        pages = {A126},
          doi = {10.1051/0004-6361/202040173},
archivePrefix = {arXiv},
       eprint = {2104.01004},
 primaryClass = {astro-ph.EP},
       adsurl = {https://ui.adsabs.harvard.edu/abs/2021A&A...650A.126A}
}

@ARTICLE{Bolmont2012,
       author = {{Bolmont}, E. and {Raymond}, S.~N. and {Leconte}, J. and {Matt}, S.~P.},
        title = "{Effect of the stellar spin history on the tidal evolution of close-in planets}",
      journal = {\aap},
         year = 2012,
        month = aug,
       volume = {544},
          eid = {A124},
        pages = {A124},
          doi = {10.1051/0004-6361/201219645},
archivePrefix = {arXiv},
       eprint = {1207.2127},
 primaryClass = {astro-ph.EP},
       adsurl = {https://ui.adsabs.harvard.edu/abs/2012A&A...544A.124B}
}

@ARTICLE{Joanna2021,
       author = {{Dr{\k{a}}{\.z}kowska}, J. and {Stammler}, S.~M. and {Birnstiel}, T.},
        title = "{How dust fragmentation may be beneficial to planetary growth by pebble accretion}",
      journal = {\aap},
         year = 2021,
        month = mar,
       volume = {647},
          eid = {A15},
        pages = {A15},
          doi = {10.1051/0004-6361/202039925},
archivePrefix = {arXiv},
       eprint = {2101.01728},
 primaryClass = {astro-ph.EP},
       adsurl = {https://ui.adsabs.harvard.edu/abs/2021A&A...647A..15D}
}

@ARTICLE{Akeson2019,
       author = {{Akeson}, Rachel and {Armus}, Lee and {Bachelet}, Etienne and {Bailey}, Vanessa and {Bartusek}, Lisa and {Bellini}, Andrea and {Benford}, Dominic and {Bennett}, David and {Bhattacharya}, Aparna and {Bohlin}, Ralph and {Boyer}, Martha and {Bozza}, Valerio and {Bryden}, Geoffrey and {Calchi Novati}, Sebastiano and {Carpenter}, Kenneth and {Casertano}, Stefano and {Choi}, Ami and {Content}, David and {Dayal}, Pratika and {Dressler}, Alan and {Dor{\'e}}, Olivier and {Fall}, S. Michael and {Fan}, Xiaohui and {Fang}, Xiao and {Filippenko}, Alexei and {Finkelstein}, Steven and {Foley}, Ryan and {Furlanetto}, Steven and {Kalirai}, Jason and {Gaudi}, B. Scott and {Gilbert}, Karoline and {Girard}, Julien and {Grady}, Kevin and {Greene}, Jenny and {Guhathakurta}, Puragra and {Heinrich}, Chen and {Hemmati}, Shoubaneh and {Hendel}, David and {Henderson}, Calen and {Henning}, Thomas and {Hirata}, Christopher and {Ho}, Shirley and {Huff}, Eric and {Hutter}, Anne and {Jansen}, Rolf and {Jha}, Saurabh and {Johnson}, Samson and {Jones}, David and {Kasdin}, Jeremy and {Kelly}, Patrick and {Kirshner}, Robert and {Koekemoer}, Anton and {Kruk}, Jeffrey and {Lewis}, Nikole and {Macintosh}, Bruce and {Madau}, Piero and {Malhotra}, Sangeeta and {Mandel}, Kaisey and {Massara}, Elena and {Masters}, Daniel and {McEnery}, Julie and {McQuinn}, Kristen and {Melchior}, Peter and {Melton}, Mark and {Mennesson}, Bertrand and {Peeples}, Molly and {Penny}, Matthew and {Perlmutter}, Saul and {Pisani}, Alice and {Plazas}, Andr{\'e}s and {Poleski}, Radek and {Postman}, Marc and {Ranc}, Cl{\'e}ment and {Rauscher}, Bernard and {Rest}, Armin and {Roberge}, Aki and {Robertson}, Brant and {Rodney}, Steven and {Rhoads}, James and {Rhodes}, Jason and {Ryan}, Jr., Russell and {Sahu}, Kailash and {Sand}, David and {Scolnic}, Dan and {Seth}, Anil and {Shvartzvald}, Yossi and {Siellez}, Karelle and {Smith}, Arfon and {Spergel}, David and {Stassun}, Keivan and {Street}, Rachel and {Strolger}, Louis-Gregory and {Szalay}, Alexander and {Trauger}, John and {Troxel}, M.~A. and {Turnbull}, Margaret and {van der Marel}, Roeland and {von der Linden}, Anja and {Wang}, Yun and {Weinberg}, David and {Williams}, Benjamin and {Windhorst}, Rogier and {Wollack}, Edward and {Wu}, Hao-Yi and {Yee}, Jennifer and {Zimmerman}, Neil},
        title = "{The Wide Field Infrared Survey Telescope: 100 Hubbles for the 2020s}",
      journal = {arXiv e-prints},
         year = 2019,
        month = feb,
          eid = {arXiv:1902.05569},
        pages = {arXiv:1902.05569},
          doi = {10.48550/arXiv.1902.05569},
archivePrefix = {arXiv},
       eprint = {1902.05569},
 primaryClass = {astro-ph.IM},
       adsurl = {https://ui.adsabs.harvard.edu/abs/2019arXiv190205569A}
}

@ARTICLE{Datiilo2024,
       author = {{Dattilo}, Anne and {Batalha}, Natalie M.},
        title = "{A Unified Treatment of Kepler Occurrence to Trace Planet Evolution. II. The Radius Cliff Formed by Atmospheric Escape}",
      journal = {\aj},
         year = 2024,
        month = jun,
       volume = {167},
       number = {6},
          eid = {288},
        pages = {288},
          doi = {10.3847/1538-3881/ad434c},
archivePrefix = {arXiv},
       eprint = {2404.15172},
 primaryClass = {astro-ph.EP},
       adsurl = {https://ui.adsabs.harvard.edu/abs/2024AJ....167..288D}
}

@ARTICLE{Howard2010,
       author = {{Howard}, Andrew W. and {Marcy}, Geoffrey W. and {Johnson}, John Asher and {Fischer}, Debra A. and {Wright}, Jason T. and {Isaacson}, Howard and {Valenti}, Jeff A. and {Anderson}, Jay and {Lin}, Doug N.~C. and {Ida}, Shigeru},
        title = "{The Occurrence and Mass Distribution of Close-in Super-Earths, Neptunes, and Jupiters}",
      journal = {Science},
         year = 2010,
        month = oct,
       volume = {330},
       number = {6004},
        pages = {653},
          doi = {10.1126/science.1194854},
archivePrefix = {arXiv},
       eprint = {1011.0143},
 primaryClass = {astro-ph.EP},
       adsurl = {https://scixplorer.org/abs/2010Sci...330..653H}
}

@ARTICLE{Howard2012,
       author = {{Howard}, Andrew W. and {Marcy}, Geoffrey W. and {Bryson}, Stephen T. and {Jenkins}, Jon M. and {Rowe}, Jason F. and {Batalha}, Natalie M. and {Borucki}, William J. and {Koch}, David G. and {Dunham}, Edward W. and {Gautier}, III, Thomas N. and {Van Cleve}, Jeffrey and {Cochran}, William D. and {Latham}, David W. and {Lissauer}, Jack J. and {Torres}, Guillermo and {Brown}, Timothy M. and {Gilliland}, Ronald L. and {Buchhave}, Lars A. and {Caldwell}, Douglas A. and {Christensen-Dalsgaard}, J{\o}rgen and {Ciardi}, David and {Fressin}, Francois and {Haas}, Michael R. and {Howell}, Steve B. and {Kjeldsen}, Hans and {Seager}, Sara and {Rogers}, Leslie and {Sasselov}, Dimitar D. and {Steffen}, Jason H. and {Basri}, Gibor S. and {Charbonneau}, David and {Christiansen}, Jessie and {Clarke}, Bruce and {Dupree}, Andrea and {Fabrycky}, Daniel C. and {Fischer}, Debra A. and {Ford}, Eric B. and {Fortney}, Jonathan J. and {Tarter}, Jill and {Girouard}, Forrest R. and {Holman}, Matthew J. and {Johnson}, John Asher and {Klaus}, Todd C. and {Machalek}, Pavel and {Moorhead}, Althea V. and {Morehead}, Robert C. and {Ragozzine}, Darin and {Tenenbaum}, Peter and {Twicken}, Joseph D. and {Quinn}, Samuel N. and {Isaacson}, Howard and {Shporer}, Avi and {Lucas}, Philip W. and {Walkowicz}, Lucianne M. and {Welsh}, William F. and {Boss}, Alan and {Devore}, Edna and {Gould}, Alan and {Smith}, Jeffrey C. and {Morris}, Robert L. and {Prsa}, Andrej and {Morton}, Timothy D. and {Still}, Martin and {Thompson}, Susan E. and {Mullally}, Fergal and {Endl}, Michael and {MacQueen}, Phillip J.},
        title = "{Planet Occurrence within 0.25 AU of Solar-type Stars from Kepler}",
      journal = {\apjs},
         year = 2012,
        month = aug,
       volume = {201},
       number = {2},
          eid = {15},
        pages = {15},
          doi = {10.1088/0067-0049/201/2/15},
archivePrefix = {arXiv},
       eprint = {1103.2541},
 primaryClass = {astro-ph.EP},
       adsurl = {https://ui.adsabs.harvard.edu/abs/2012ApJS..201...15H}
}

@ARTICLE{Gijs2025,
       author = {{Parashivamurthy}, Harshitha M. and {Mulders}, Gijs D.},
        title = "{Radius valley scaling among low-mass stars with TESS}",
      journal = {\aap},
         year = 2025,
        month = oct,
       volume = {703},
          eid = {A8},
        pages = {A8},
          doi = {10.1051/0004-6361/202554006},
archivePrefix = {arXiv},
       eprint = {2507.07181},
 primaryClass = {astro-ph.EP},
       adsurl = {https://ui.adsabs.harvard.edu/abs/2025A&A...703A...8P}
}

@ARTICLE{Aritra2026,
       author = {{Chakrabarty}, Aritra and {Mulders}, Gijs D. and {Aguichine}, Artyom and {Batalha}, Natalie},
        title = "{The Radius Cliff is a Waterfall: Explaining Sub-Neptune Exoplanets with Steam Worlds}",
      journal = {\apj},
         year = 2026,
        month = mar,
       volume = {999},
       number = {2},
          eid = {188},
        pages = {188},
          doi = {10.3847/1538-4357/ae3da8},
archivePrefix = {arXiv},
       eprint = {2602.11923},
 primaryClass = {astro-ph.EP},
       adsurl = {https://ui.adsabs.harvard.edu/abs/2026ApJ...999..188C}
}

@ARTICLE{Mazeh2016,
       author = {{Mazeh}, T. and {Holczer}, T. and {Faigler}, S.},
        title = "{Dearth of short-period Neptunian exoplanets: A desert in period-mass and period-radius planes}",
      journal = {\aap},
         year = 2016,
        month = may,
       volume = {589},
          eid = {A75},
        pages = {A75},
          doi = {10.1051/0004-6361/201528065},
archivePrefix = {arXiv},
       eprint = {1602.07843},
 primaryClass = {astro-ph.EP},
       adsurl = {https://ui.adsabs.harvard.edu/abs/2016A&A...589A..75M}
}

@ARTICLE{Pfalzner2022,
       author = {{Pfalzner}, Susanne and {Dehghani}, Shahrzad and {Michel}, Arnaud},
        title = "{Most Planets Might Have More than 5 Myr of Time to Form}",
      journal = {\apjl},
         year = 2022,
        month = nov,
       volume = {939},
       number = {1},
          eid = {L10},
        pages = {L10},
          doi = {10.3847/2041-8213/ac9839},
archivePrefix = {arXiv},
       eprint = {2210.02420},
 primaryClass = {astro-ph.GA},
       adsurl = {https://ui.adsabs.harvard.edu/abs/2022ApJ...939L..10P}
}

@ARTICLE{Sanchez2025,
       author = {{Sanchez}, M. and {Paardekooper}, S. and {van der Marel}, N. and {Ben{\'\i}tez-Llambay}, P. and {Mulders}, G.~D.},
        title = "{New migration patterns in high planet─star mass ratio systems in discs with low viscosity}",
      journal = {\aap},
         year = 2025,
        month = nov,
       volume = {703},
          eid = {A169},
        pages = {A169},
          doi = {10.1051/0004-6361/202555041},
archivePrefix = {arXiv},
       eprint = {2509.15719},
 primaryClass = {astro-ph.EP},
       adsurl = {https://ui.adsabs.harvard.edu/abs/2025A&A...703A.169S}
}

@ARTICLE{Mignon25,
       author = {{Mignon}, L. and {Delfosse}, X. and {Meunier}, N. and {Chaverot}, G. and {Burn}, R. and {Bonfils}, X. and {Bouchy}, F. and {Astudillo-Defru}, N. and {Lo Curto}, G. and {Gaisne}, G. and {Udry}, S. and {Forveille}, T. and {Segransan}, D. and {Lovis}, C. and {Santos}, N.~C. and {Mayor}, M.},
        title = "{Radial velocity homogeneous analysis of M dwarfs observed with HARPS: II. Detection limits and planetary occurrence statistics}",
      journal = {\aap},
         year = 2025,
        month = aug,
       volume = {700},
          eid = {A146},
        pages = {A146},
          doi = {10.1051/0004-6361/202451142},
archivePrefix = {arXiv},
       eprint = {2502.06553},
 primaryClass = {astro-ph.EP},
       adsurl = {https://ui.adsabs.harvard.edu/abs/2025A&A...700A.146M}
}

@ARTICLE{Owen2019,
       author = {{Owen}, James E.},
        title = "{Atmospheric Escape and the Evolution of Close-In Exoplanets}",
      journal = {Annual Review of Earth and Planetary Sciences},
         year = 2019,
        month = may,
       volume = {47},
        pages = {67-90},
          doi = {10.1146/annurev-earth-053018-060246},
archivePrefix = {arXiv},
       eprint = {1807.07609},
 primaryClass = {astro-ph.EP},
       adsurl = {https://ui.adsabs.harvard.edu/abs/2019AREPS..47...67O}
}

@ARTICLE{Sullivan2015,
       author = {{Sullivan}, Peter W. and {Winn}, Joshua N. and {Berta-Thompson}, Zachory K. and {Charbonneau}, David and {Deming}, Drake and {Dressing}, Courtney D. and {Latham}, David W. and {Levine}, Alan M. and {McCullough}, Peter R. and {Morton}, Timothy and {Ricker}, George R. and {Vanderspek}, Roland and {Woods}, Deborah},
        title = "{The Transiting Exoplanet Survey Satellite: Simulations of Planet Detections and Astrophysical False Positives}",
      journal = {\apj},
         year = 2015,
        month = aug,
       volume = {809},
       number = {1},
          eid = {77},
        pages = {77},
          doi = {10.1088/0004-637X/809/1/77},
archivePrefix = {arXiv},
       eprint = {1506.03845},
 primaryClass = {astro-ph.EP},
       adsurl = {https://ui.adsabs.harvard.edu/abs/2015ApJ...809...77S}
}

@ARTICLE{Barclay2018,
       author = {{Barclay}, Thomas and {Pepper}, Joshua and {Quintana}, Elisa V.},
        title = "{A Revised Exoplanet Yield from the Transiting Exoplanet Survey Satellite (TESS)}",
      journal = {\apjs},
         year = 2018,
        month = nov,
       volume = {239},
       number = {1},
          eid = {2},
        pages = {2},
          doi = {10.3847/1538-4365/aae3e9},
archivePrefix = {arXiv},
       eprint = {1804.05050},
 primaryClass = {astro-ph.EP},
       adsurl = {https://ui.adsabs.harvard.edu/abs/2018ApJS..239....2B}
}

@ARTICLE{Christiansen2015,
       author = {{Christiansen}, Jessie L. and {Clarke}, Bruce D. and {Burke}, Christopher J. and {Seader}, Shawn and {Jenkins}, Jon M. and {Twicken}, Joseph D. and {Catanzarite}, Joseph D. and {Smith}, Jeffrey C. and {Batalha}, Natalie M. and {Haas}, Michael R. and {Thompson}, Susan E. and {Campbell}, Jennifer R. and {Sabale}, Anima and {Kamal Uddin}, AKM},
        title = "{Measuring Transit Signal Recovery in the Kepler Pipeline II: Detection Efficiency as Calculated in One Year of Data}",
      journal = {\apj},
         year = 2015,
        month = sep,
       volume = {810},
       number = {2},
          eid = {95},
        pages = {95},
          doi = {10.1088/0004-637X/810/2/95},
archivePrefix = {arXiv},
       eprint = {1507.05097},
 primaryClass = {astro-ph.EP},
       adsurl = {https://ui.adsabs.harvard.edu/abs/2015ApJ...810...95C}
}

@ARTICLE{Guttler2010,
       author = {{G{\"u}ttler}, C. and {Blum}, J. and {Zsom}, A. and {Ormel}, C.~W. and {Dullemond}, C.~P.},
        title = "{The outcome of protoplanetary dust growth: pebbles, boulders, or planetesimals?. I. Mapping the zoo of laboratory collision experiments}",
      journal = {\aap},
         year = 2010,
        month = apr,
       volume = {513},
          eid = {A56},
        pages = {A56},
          doi = {10.1051/0004-6361/200912852},
archivePrefix = {arXiv},
       eprint = {0910.4251},
 primaryClass = {astro-ph.EP},
       adsurl = {https://ui.adsabs.harvard.edu/abs/2010A&A...513A..56G}
}

@ARTICLE{Rafikov2006,
       author = {{Rafikov}, Roman R.},
        title = "{Atmospheres of Protoplanetary Cores: Critical Mass for Nucleated Instability}",
      journal = {\apj},
         year = 2006,
        month = sep,
       volume = {648},
       number = {1},
        pages = {666-682},
          doi = {10.1086/505695},
archivePrefix = {arXiv},
       eprint = {astro-ph/0405507},
 primaryClass = {astro-ph},
       adsurl = {https://ui.adsabs.harvard.edu/abs/2006ApJ...648..666R}
}

@ARTICLE{Wahl2017,
       author = {{Wahl}, S.~M. and {Hubbard}, W.~B. and {Militzer}, B. and {Guillot}, T. and {Miguel}, Y. and {Movshovitz}, N. and {Kaspi}, Y. and {Helled}, R. and {Reese}, D. and {Galanti}, E. and {Levin}, S. and {Connerney}, J.~E. and {Bolton}, S.~J.},
        title = "{Comparing Jupiter interior structure models to Juno gravity measurements and the role of a dilute core}",
      journal = {\grl},
         year = 2017,
        month = may,
       volume = {44},
       number = {10},
        pages = {4649-4659},
          doi = {10.1002/2017GL073160},
archivePrefix = {arXiv},
       eprint = {1707.01997},
 primaryClass = {astro-ph.EP},
       adsurl = {https://ui.adsabs.harvard.edu/abs/2017GeoRL..44.4649W}
}

@INCOLLECTION{2018haex.bookE..44H,
       author = {{Helled}, Ravit and {Guillot}, Tristan},
        title = "{Internal Structure of Giant and Icy Planets: Importance of Heavy Elements and Mixing}",
    booktitle = {Handbook of Exoplanets},
         year = 2018,
       editor = {{Deeg}, Hans J. and {Belmonte}, Juan Antonio},
          eid = {44},
        pages = {44},
          doi = {10.1007/978-3-319-55333-7_44},
       adsurl = {https://ui.adsabs.harvard.edu/abs/2018haex.bookE..44H}
}

@ARTICLE{Fortney2009,
       author = {{Fortney}, Jonathan J. and {Nettelmann}, Nadine},
        title = "{The Interior Structure, Composition, and Evolution of Giant Planets}",
      journal = {\ssr},
         year = 2010,
        month = may,
       volume = {152},
       number = {1-4},
        pages = {423-447},
          doi = {10.1007/s11214-009-9582-x},
archivePrefix = {arXiv},
       eprint = {0912.0533},
 primaryClass = {astro-ph.EP},
       adsurl = {https://ui.adsabs.harvard.edu/abs/2010SSRv..152..423F}
}

@ARTICLE{Izidoro2015,
       author = {{Izidoro}, Andr{\'e} and {Morbidelli}, Alessandro and {Raymond}, Sean N. and {Hersant}, Franck and {Pierens}, Arnaud},
        title = "{Accretion of Uranus and Neptune from inward-migrating planetary embryos blocked by Jupiter and Saturn}",
      journal = {\aap},
         year = 2015,
        month = oct,
       volume = {582},
          eid = {A99},
        pages = {A99},
          doi = {10.1051/0004-6361/201425525},
archivePrefix = {arXiv},
       eprint = {1506.03029},
 primaryClass = {astro-ph.EP},
       adsurl = {https://ui.adsabs.harvard.edu/abs/2015A&A...582A..99I}
}

@ARTICLE{Han2024,
       author = {{Han}, Cheongho and {Udalski}, Andrzej and {Lee}, Chung-Uk and {Zang}, Weicheng and {Albrow}, Michael D. and {Chung}, Sun-Ju and {Gould}, Andrew and {Hwang}, Kyu-Ha and {Jung}, Youn Kil and {Ryu}, Yoon-Hyun and {Shvartzvald}, Yossi and {Shin}, In-Gu and {Yee}, Jennifer C. and {Yang}, Hongjing and {Cha}, Sang-Mok and {Kim}, Doeon and {Kim}, Dong-Jin and {Kim}, Seung-Lee and {Lee}, Dong-Joo and {Lee}, Yongseok and {Park}, Byeong-Gon and {Pogge}, Richard W. and {Mr{\'o}z}, Przemek and {Szyma{\'n}ski}, Micha{\l} K. and {Skowron}, Jan and {Poleski}, Rados{\l}aw and {Soszy{\'n}ski}, Igor and {Pietrukowicz}, Pawe{\l} and {Koz{\l}owski}, Szymon and {Rybicki}, Krzysztof A. and {Iwanek}, Patryk and {Ulaczyk}, Krzysztof and {Wrona}, Marcin and {Gromadzki}, Mariusz and {Mr{\'o}z}, Mateusz},
        title = "{KMT-2023-BLG-0416, KMT-2023-BLG-1454, KMT-2023-BLG-1642: Microlensing planets identified from partially covered signals}",
      journal = {\aap},
         year = 2024,
        month = mar,
       volume = {683},
          eid = {A187},
        pages = {A187},
          doi = {10.1051/0004-6361/202348245},
archivePrefix = {arXiv},
       eprint = {2401.08904},
 primaryClass = {astro-ph.EP},
       adsurl = {https://ui.adsabs.harvard.edu/abs/2024A&A...683A.187H}
}

@ARTICLE{Morales2025,
       author = {{Morales}, J.~C. and {Ribas}, I. and {Reffert}, S. and {Perger}, M. and {Dreizler}, S. and {Anglada-Escud{\'e}}, G. and {B{\'e}jar}, V.~J.~S. and {Herrero}, E. and {Kemmer}, J. and {Kuzuhara}, M. and {Lafarga}, M. and {Livingston}, J.~H. and {Murgas}, F. and {Ogunwale}, B.~B. and {Tal-Or}, L. and {Trifonov}, T. and {Vanaverbeke}, S. and {Amado}, P.~J. and {Quirrenbach}, A. and {Reiners}, A. and {Caballero}, J.~A. and {Ag{\"u}{\'\i} Fern{\'a}ndez}, J.~F. and {Banegas}, J. and {Chaturvedi}, P. and {Dufoer}, S. and {Hatzes}, A.~P. and {Henning}, Th. and {Rodr{\'\i}guez-L{\'o}pez}, C. and {Schweitzer}, A. and {Solano}, E. and {Zechmeister}, M. and {Harakawa}, H. and {Kotani}, T. and {Omiya}, M. and {Sato}, B. and {Tamura}, M.},
        title = "{The CARMENES search for exoplanets around M dwarfs: Revisiting the GJ 317, GJ463, and GJ 3512 systems and two newly discovered planets orbiting GJ9773 and GJ 508.2}",
      journal = {\aap},
         year = 2025,
        month = aug,
       volume = {700},
          eid = {A242},
        pages = {A242},
          doi = {10.1051/0004-6361/202554992},
archivePrefix = {arXiv},
       eprint = {2507.15516},
 primaryClass = {astro-ph.EP},
       adsurl = {https://ui.adsabs.harvard.edu/abs/2025A&A...700A.242M}
}

@ARTICLE{Delrez2022,
       author = {{Delrez}, L. and {Murray}, C.~A. and {Pozuelos}, F.~J. and {Narita}, N. and {Ducrot}, E. and {Timmermans}, M. and {Watanabe}, N. and {Burgasser}, A.~J. and {Hirano}, T. and {Rackham}, B.~V. and {Stassun}, K.~G. and {Van Grootel}, V. and {Aganze}, C. and {Cointepas}, M. and {Howell}, S. and {Kaltenegger}, L. and {Niraula}, P. and {Sebastian}, D. and {Almenara}, J.~M. and {Barkaoui}, K. and {Baycroft}, T.~A. and {Bonfils}, X. and {Bouchy}, F. and {Burdanov}, A. and {Caldwell}, D.~A. and {Charbonneau}, D. and {Ciardi}, D.~R. and {Collins}, K.~A. and {Daylan}, T. and {Demory}, B. -O. and {de Wit}, J. and {Dransfield}, G. and {Fajardo-Acosta}, S.~B. and {Fausnaugh}, M. and {Fukui}, A. and {Furlan}, E. and {Garcia}, L.~J. and {Gnilka}, C.~L. and {G{\'o}mez Maqueo Chew}, Y. and {G{\'o}mez-Mu{\~n}oz}, M.~A. and {G{\"u}nther}, M.~N. and {Harakawa}, H. and {Heng}, K. and {Hooton}, M.~J. and {Hori}, Y. and {Ikoma}, M. and {Jehin}, E. and {Jenkins}, J.~M. and {Kagetani}, T. and {Kawauchi}, K. and {Kimura}, T. and {Kodama}, T. and {Kotani}, T. and {Krishnamurthy}, V. and {Kudo}, T. and {Kunovac}, V. and {Kusakabe}, N. and {Latham}, D.~W. and {Littlefield}, C. and {McCormac}, J. and {Melis}, C. and {Mori}, M. and {Murgas}, F. and {Palle}, E. and {Pedersen}, P.~P. and {Queloz}, D. and {Ricker}, G. and {Sabin}, L. and {Schanche}, N. and {Schroffenegger}, U. and {Seager}, S. and {Shiao}, B. and {Sohy}, S. and {Standing}, M.~R. and {Tamura}, M. and {Theissen}, C.~A. and {Thompson}, S.~J. and {Triaud}, A.~H.~M.~J. and {Vanderspek}, R. and {Vievard}, S. and {Wells}, R.~D. and {Winn}, J.~N. and {Zou}, Y. and {Z{\'u}{\~n}iga-Fern{\'a}ndez}, S. and {Gillon}, M.},
        title = "{Two temperate super-Earths transiting a nearby late-type M dwarf}",
      journal = {\aap},
         year = 2022,
        month = nov,
       volume = {667},
          eid = {A59},
        pages = {A59},
          doi = {10.1051/0004-6361/202244041},
archivePrefix = {arXiv},
       eprint = {2209.02831},
 primaryClass = {astro-ph.EP},
       adsurl = {https://ui.adsabs.harvard.edu/abs/2022A&A...667A..59D}
}

@ARTICLE{Hori2024,
       author = {{Hori}, Yasunori and {Fukui}, Akihiko and {Hirano}, Teruyuki and {Narita}, Norio and {de Leon}, Jerome P. and {Ishikawa}, Hiroyuki Tako and {Hartman}, Joel D. and {Morello}, Giuseppe and {Garc{\'\i}a}, Nestor Abreu and {{\'A}lvarez Hern{\'a}ndez}, Leticia and {B{\'e}jar}, V{\'\i}ctor J.~S. and {Calatayud-Borras}, Y{\'e}ssica and {Carleo}, Ilaria and {Enoc}, Gareb and {Esparza-Borges}, Emma and {Fukuda}, Izuru and {Gal{\'a}n}, Daniel and {Gerald{\'\i}a-Gonz{\'a}lez}, Samuel and {Hayashi}, Yuya and {Ikoma}, Masahiro and {Ikuta}, Kai and {Isogai}, Keisuke and {Kagetani}, Taiki and {Kawai}, Yugo and {Kawauchi}, Kiyoe and {Kimura}, Tadahiro and {Kodama}, Takanori and {Korth}, Judith and {Kusakabe}, Nobuhiko and {Laza-Ramos}, Andr{\'e}s and {Livingston}, John H. and {Luque}, Rafael and {Miyakawa}, Kohei and {Mori}, Mayuko and {Murgas}, Felipe and {Orell-Miquel}, Jaume and {Palle}, Enric and {Parviainen}, Hannu and {Pel{\'a}ez-Torres}, Alberto and {Puig-Subir{\`a}}, Marta and {S{\'a}nchez-Benavente}, Manuel and {Sosa-Guill{\'e}n}, Paula and {Stangret}, Monika and {Terada}, Yuka and {Mu{\~n}oz Torres}, Sara and {Watanabe}, Noriharu and {Bakos}, Gaspar {\'A}. and {Barkaoui}, Khalid and {Beichman}, Charles and {Benkhaldoun}, Zouhair and {Boyle}, Andrew W. and {Ciardi}, David R. and {Clark}, Catherine A. and {Collins}, Karen A. and {Collins}, Kevin I. and {Conti}, Dennis M. and {Crossfield}, Ian J.~M. and {Everett}, Mark E. and {Furlan}, Elise and {Ghachoui}, Mourad and {Gillon}, Micha{\"e}l and {Gonzales}, Erica J. and {Higuera}, Jesus and {Horne}, Keith and {Howell}, Steve B. and {Jehin}, Emmanu{\"e}l and {Lester}, Kathryn V. and {Lund}, Michael B. and {Matson}, Rachel and {Matthews}, Elisabeth C. and {Pozuelos}, Francisco J. and {Safonov}, Boris S. and {Schlieder}, Joshua E. and {Schwarz}, Richard P. and {Sefako}, Ramotholo and {Srdoc}, Gregor and {Strakhov}, Ivan A. and {Timmermans}, Mathilde and {Waalkes}, William C. and {Ziegler}, Carl and {Charbonneau}, David and {Essack}, Zahra and {Guerrero}, Natalia M. and {Harakawa}, Hiroki and {Hedges}, Christina and {Ishizuka}, Masato and {Jenkins}, Jon M. and {Konishi}, Mihoko and {Kotani}, Takayuki and {Kudo}, Tomoyuki and {Kurokawa}, Takashi and {Kuzuhara}, Masayuki and {Nishikawa}, Jun and {Omiya}, Masashi and {Ricker}, George R. and {Seager}, Sara and {Serizawa}, Takuma and {Striegel}, Stephanie and {Tamura}, Motohide and {Ueda}, Akitoshi and {Vanderspek}, Roland and {Vievard}, S{\'e}bastien and {Winn}, Joshua N.},
        title = "{The Discovery and Follow-up of Four Transiting Short-period Sub-Neptunes Orbiting M Dwarfs}",
      journal = {\aj},
         year = 2024,
        month = jun,
       volume = {167},
       number = {6},
          eid = {289},
        pages = {289},
          doi = {10.3847/1538-3881/ad4115},
archivePrefix = {arXiv},
       eprint = {2405.12637},
 primaryClass = {astro-ph.EP},
       adsurl = {https://ui.adsabs.harvard.edu/abs/2024AJ....167..289H}
}

@ARTICLE{Suarez2025,
       author = {{Su{\'a}rez Mascare{\~n}o}, Alejandro and {Artigau}, {\'E}tienne and {Mignon}, Lucile and {Delfosse}, Xavier and {Cook}, Neil J. and {Bouchy}, Fran{\c{c}}ois and {Doyon}, Ren{\'e} and {Gonz{\'a}lez Hern{\'a}ndez}, Jonay I. and {Vandal}, Thomas and {de Castro Le{\~a}o}, Izan and {Stefanov}, Atanas K. and {Faria}, Jo{\~a}o and {Cadieux}, Charles and {Lamontagne}, Pierrot and {Baron}, Fr{\'e}d{\'e}rique and {Barros}, Susana C.~C. and {Benneke}, Bj{\"o}rn and {Bonfils}, Xavier and {Bryan}, Marta and {Martins}, Bruno L. Canto and {Cloutier}, Ryan and {Cowan}, Nicolas B. and {de Freitas}, Daniel Brito and {De Medeiros}, Jose Renan and {Delgado-Mena}, Elisa and {Figueira}, Pedro and {Dumusque}, Xavier and {Ehrenreich}, David and {Lafreni{\`e}re}, David and {Lovis}, Christophe and {Malo}, Lison and {Melo}, Claudio and {Mordasini}, Christoph and {Pepe}, Francesco and {Rebolo}, Rafael and {Rowe}, Jason and {Santos}, Nuno C. and {S{\'e}gransan}, Damien and {Udry}, St{\'e}phane and {Valencia}, Diana and {Wade}, Gregg and {Abreu}, Manuel and {Aguiar}, Jos{\'e} L.~A. and {Al Moulla}, Khaled and {Allain}, Guillaume and {Allart}, Romain and {Arial}, Tomy and {Auger}, Hugues and {Bazinet}, Luc and {Blind}, Nicolas and {Bohlender}, David and {Boisse}, Isabelle and {Boucher}, Anne and {Bourrier}, Vincent and {Bovay}, S{\'e}bastien and {Broeg}, Christopher and {Brousseau}, Denis and {Cabral}, Alexandre and {Carmona}, Andres and {Carteret}, Yann and {Challita}, Zalpha and {Chazelas}, Bruno and {Coelho}, Jo{\~a}o and {Cointepas}, Marion and {Conod}, Uriel and {Cristo}, Eduardo and {Silva}, Ana Rita Costa and {Darveau-Bernier}, Antoine and {Dauplaise}, Laurie and {Delisle}, Jean-Baptiste and {de Lima Gomes}, Roseane and {Forveille}, Thierry and {Frensch}, Yolanda G.~C. and {T{\'e}mich}, F{\'e}lix Gracia and {Fontinele}, Dasaev O. and {Gagn{\'e}}, Jonathan and {Genest}, Fr{\'e}d{\'e}ric and {Genolet}, Ludovic and {Gomes da Silva}, Jo{\~a}o and {Grieves}, Nolan and {Hernandez}, Olivier and {Hobson}, Melissa J. and {Hoeijmakers}, H. Jens and {Hubin}, Norbert and {Jahandar}, Farbod and {Jayawardhana}, Ray and {K{\"a}ufl}, Hans-Ulrich and {Kerley}, Dan and {Kolb}, Johann and {Krishnamurthy}, Vigneshwaran and {Kung}, Benjamin and {L'Heureux}, Alexandrine and {Larue}, Pierre and {Leath}, Henry and {Lim}, Olivia and {Lo Curto}, Gaspare and {Martins}, Allan M. and {Matthews}, Jaymie and {Mayer}, Jean-S{\'e}bastien and {Messias}, Yuri S. and {Metchev}, Stan and {Moranta}, Leslie and {Mounzer}, Dany and {Nari}, Nicola and {Nielsen}, Louise D. and {Osborn}, Ares and {Ouellet}, Mathieu and {Otegi}, Jon and {Parc}, L{\'e}na and {Pasquini}, Luca and {Passegger}, Vera M. and {Pelletier}, Stefan and {Peroux}, C{\'e}line and {Piaulet-Ghorayeb}, Caroline and {Plotnykov}, Mykhaylo and {Pompei}, Emanuela and {Poulin-Girard}, Anne-Sophie and {Rasilla}, Jos{\'e} Luis and {Reshetov}, Vladimir and {Saint-Antoine}, Jonathan and {Sarajlic}, Mirsad and {Saviane}, Ivo and {Schnell}, Robin and {Segovia}, Alex and {Seidel}, Julia and {Silber}, Armin and {Sinclair}, Peter and {Sordet}, Michael and {Sosnowska}, Danuta and {Srivastava}, Avidaan and {Teixeira}, M{\'a}rcio A. and {Thibault}, Simon and {Vall{\'e}e}, Philippe and {Vaulato}, Valentina and {Wardenier}, Joost P. and {Wehbe}, Bachar and {Weisserman}, Drew and {Wevers}, Ivan and {Wildi}, Fran{\c{c}}ois and {Yariv}, Vincent and {Zins}, G{\'e}rard},
        title = "{Diving into the planetary system of Proxima with NIRPS: Breaking the metre per second barrier in the infrared}",
      journal = {\aap},
         year = 2025,
        month = aug,
       volume = {700},
          eid = {A11},
        pages = {A11},
          doi = {10.1051/0004-6361/202553728},
archivePrefix = {arXiv},
       eprint = {2507.21751},
 primaryClass = {astro-ph.EP},
       adsurl = {https://ui.adsabs.harvard.edu/abs/2025A&A...700A..11S}
}

@ARTICLE{Basant2025,
       author = {{Basant}, Ritvik and {Luque}, Rafael and {Bean}, Jacob L. and {Seifahrt}, Andreas and {Brady}, Madison and {Zhao}, Lily L. and {Brown}, Nina and {Das}, Tanya and {St{\"u}rmer}, Julian and {Kasper}, David and {Gupta}, Rohan and {Stef{\'a}nsson}, Gu{\dj}mundur},
        title = "{Four Sub-Earth Planets Orbiting Barnard's Star from MAROON-X and ESPRESSO}",
      journal = {\apjl},
         year = 2025,
        month = mar,
       volume = {982},
       number = {1},
          eid = {L1},
        pages = {L1},
          doi = {10.3847/2041-8213/adb8d5},
archivePrefix = {arXiv},
       eprint = {2503.08095},
 primaryClass = {astro-ph.EP},
       adsurl = {https://ui.adsabs.harvard.edu/abs/2025ApJ...982L...1B}
}

@ARTICLE{Han2019,
       author = {{Han}, Cheongho and {Bennett}, David P. and {Udalski}, Andrzej and {Gould}, Andrew and {Bond}, Ian A. and {Shvartzvald}, Yossi and {Nikolaus}, Kay-Sebastian and {Hundertmark}, Markus and {Bozza}, Valerio and {Cassan}, Arnaud and {Hirao}, Yuki and {Bachelet}, Etienne and {Fouqu{\'e}}, Pascal and {Authors}, Leading and {Albrow}, Michael D. and {Chung}, Sun-Ju and {Hong}, Kyeongsoo and {Hwang}, Kyu-Ha and {Lee}, Chung-Uk and {Ryu}, Yoon-Hyun and {Shin}, In-Gu and {Yee}, Jennifer C. and {Jung}, Youn Kil and {Cha}, Sang-Mok and {Kim}, Doeon and {Kim}, Dong-Jin and {Kim}, Hyoun-Woo and {Kim}, Seung-Lee and {Lee}, Dong-Joo and {Lee}, Yongseok and {Park}, Byeong-Gon and {Pogge}, Richard W. and {KMTNet Collaboration} and {Mr{\'o}z}, Przemek and {Szyma{\'n}ski}, Micha{\l} K. and {Skowron}, Jan and {Poleski}, Radek and {Soszy{\'n}ski}, Igor and {Pietrukowicz}, Pawe{\l} and {Koz{\l}owski}, Szymon and {Ulaczyk}, Krzysztof and {Rybicki}, Krzysztof A. and {Iwanek}, Patryk and {Wrona}, Marcin and {OGLE Collaboration} and {Abe}, Fumio and {Barry}, Richard and {Bhattacharya}, Aparna and {Donachie}, Martin and {Fukui}, Akihiko and {Itow}, Yoshitaka and {Kawasaki}, Kohei and {Kondo}, Iona and {Koshimoto}, Naoki and {Li}, Man Cheung Alex and {Matsubara}, Yutaka and {Muraki}, Yasushi and {Miyazaki}, Shota and {Nagakane}, Masayuki and {Ranc}, Cl{\'e}ment and {Rattenbury}, Nicholas J. and {Suematsu}, Haruno and {Sullivan}, Denis J. and {Sumi}, Takahiro and {Suzuki}, Daisuke and {Tristram}, Paul J. and {Yonehara}, Atsunori and {MOA Collaboration} and {Mao}, Shude and {Wang}, Tianshu and {Zang}, Weicheng and {Zhu}, Wei and {Penny}, Matthew T. and {CFHT Collaboration} and {Beichman}, Charles A. and {Bryden}, Geoffery and {Calchi Novati}, Sebastiano and {Gaudi}, B. Scott and {Henderson}, Calen B. and {Jacklin}, Savannah and {Stassun}, Keivan G. and {UKIRT Microlensing Team}},
        title = "{OGLE-2018-BLG-1011Lb,c: Microlensing Planetary System with Two Giant Planets Orbiting a Low-mass Star}",
      journal = {\aj},
         year = 2019,
        month = sep,
       volume = {158},
       number = {3},
          eid = {114},
        pages = {114},
          doi = {10.3847/1538-3881/ab2f74},
archivePrefix = {arXiv},
       eprint = {1907.01741},
 primaryClass = {astro-ph.EP},
       adsurl = {https://ui.adsabs.harvard.edu/abs/2019AJ....158..114H}
}

@ARTICLE{Liu2019a,
       author = {{Liu}, Beibei and {Lambrechts}, Michiel and {Johansen}, Anders and {Liu}, Fan},
        title = "{Super-Earth masses sculpted by pebble isolation around stars of different masses}",
      journal = {\aap},
         year = 2019,
        month = dec,
       volume = {632},
          eid = {A7},
        pages = {A7},
          doi = {10.1051/0004-6361/201936309},
archivePrefix = {arXiv},
       eprint = {1909.00759},
 primaryClass = {astro-ph.EP},
       adsurl = {https://ui.adsabs.harvard.edu/abs/2019A&A...632A...7L}
}

@ARTICLE{Tanigawa2002,
       author = {{Tanigawa}, Takayuki and {Watanabe}, Sei-ichiro},
        title = "{Gas Accretion Flows onto Giant Protoplanets: High-Resolution Two-dimensional Simulations}",
      journal = {\apj},
         year = 2002,
        month = nov,
       volume = {580},
       number = {1},
        pages = {506-518},
          doi = {10.1086/343069},
       adsurl = {https://ui.adsabs.harvard.edu/abs/2002ApJ...580..506T}
}

@ARTICLE{Ikoma2000,
       author = {{Ikoma}, Masahiro and {Nakazawa}, Kiyoshi and {Emori}, Hiroyuki},
        title = "{Formation of Giant Planets: Dependences on Core Accretion Rate and Grain Opacity}",
      journal = {\apj},
         year = 2000,
        month = jul,
       volume = {537},
       number = {2},
        pages = {1013-1025},
          doi = {10.1086/309050},
       adsurl = {https://ui.adsabs.harvard.edu/abs/2000ApJ...537.1013I}
}

@ARTICLE{Clanton2014,
       author = {{Clanton}, Christian and {Gaudi}, B. Scott},
        title = "{Synthesizing Exoplanet Demographics from Radial Velocity and Microlensing Surveys. II. The Frequency of Planets Orbiting M Dwarfs}",
      journal = {\apj},
         year = 2014,
        month = aug,
       volume = {791},
       number = {2},
          eid = {91},
        pages = {91},
          doi = {10.1088/0004-637X/791/2/91},
archivePrefix = {arXiv},
       eprint = {1404.7500},
 primaryClass = {astro-ph.EP},
       adsurl = {https://ui.adsabs.harvard.edu/abs/2014ApJ...791...91C}
}

@ARTICLE{Stef2023,
       author = {{Stef{\'a}nsson}, Gu{\dh}mundur and {Mahadevan}, Suvrath and {Miguel}, Yamila and {Robertson}, Paul and {Delamer}, Megan and {Kanodia}, Shubham and {Ca{\~n}as}, Caleb I. and {Winn}, Joshua N. and {Ninan}, Joe P. and {Terrien}, Ryan C. and {Holcomb}, Rae and {Ford}, Eric B. and {Zawadzki}, Brianna and {Bowler}, Brendan P. and {Bender}, Chad F. and {Cochran}, William D. and {Diddams}, Scott and {Endl}, Michael and {Fredrick}, Connor and {Halverson}, Samuel and {Hearty}, Fred and {Hill}, Gary J. and {Lin}, Andrea S.~J. and {Metcalf}, Andrew J. and {Monson}, Andrew and {Ramsey}, Lawrence and {Roy}, Arpita and {Schwab}, Christian and {Wright}, Jason T. and {Zeimann}, Gregory},
        title = "{A Neptune-mass exoplanet in close orbit around a very low-mass star challenges formation models}",
      journal = {Science},
         year = 2023,
        month = dec,
       volume = {382},
       number = {6674},
        pages = {1031-1035},
          doi = {10.1126/science.abo0233},
archivePrefix = {arXiv},
       eprint = {2303.13321},
 primaryClass = {astro-ph.EP},
       adsurl = {https://ui.adsabs.harvard.edu/abs/2023Sci...382.1031S}
}

@ARTICLE{Lafarga2021,
       author = {{Lafarga}, M. and {Ribas}, I. and {Reiners}, A. and {Quirrenbach}, A. and {Amado}, P.~J. and {Caballero}, J.~A. and {Azzaro}, M. and {B{\'e}jar}, V.~J.~S. and {Cort{\'e}s-Contreras}, M. and {Dreizler}, S. and et al.},
        title = "{The CARMENES search for exoplanets around M dwarfs. Mapping stellar activity indicators across the M dwarf domain}",
      journal = {\aap},
         year = 2021,
        month = aug,
       volume = {652},
          eid = {A28},
        pages = {A28},
          doi = {10.1051/0004-6361/202140605},
archivePrefix = {arXiv},
       eprint = {2105.13467},
 primaryClass = {astro-ph.SR},
       adsurl = {https://scixplorer.org/abs/2021A&A...652A..28L}
}

@ARTICLE{Armstrong25,
       author = {{Armstrong}, David J. and {Osborn}, Ares and {Burn}, Remo and {Venturini}, Julia and {Adibekyan}, Vardan and {Bonfanti}, Andrea and {Burt}, Jennifer A. and {Collins}, Karen A. and {Delgado Mena}, Elisa and {Hadjigeorghiou}, Andreas and et al.},
        title = "{The NCORES programme: precise planetary masses, null results, and insight into the planet mass distribution near the radius gap}",
      journal = {\mnras},
         year = 2025,
        month = mar,
       volume = {537},
       number = {4},
        pages = {3175-3193},
          doi = {10.1093/mnras/staf175},
archivePrefix = {arXiv},
       eprint = {2501.14355},
 primaryClass = {astro-ph.EP},
       adsurl = {https://scixplorer.org/abs/2025MNRAS.537.3175A}
}

@ARTICLE{Sabotta2021,
       author = {{Sabotta}, S. and {Schlecker}, M. and {Chaturvedi}, P. and {Guenther}, E.~W. and {Mu{\~n}oz Rodr{\'\i}guez}, I. and {Mu{\~n}oz S{\'a}nchez}, J.~C. and {Caballero}, J.~A. and {Shan}, Y. and {Reffert}, S. and {Ribas}, I. and {Reiners}, A. and {Hatzes}, A.~P. and {Amado}, P.~J. and {Klahr}, H. and {Morales}, J.~C. and {Quirrenbach}, A. and {Henning}, Th. and {Dreizler}, S. and {Pall{\'e}}, E. and {Perger}, M. and {Azzaro}, M. and {Jeffers}, S.~V. and {Kaminski}, A. and {K{\"u}rster}, M. and {Lafarga}, M. and {Montes}, D. and {Passegger}, V.~M. and {Zechmeister}, M.},
        title = "{The CARMENES search for exoplanets around M dwarfs. Planet occurrence rates from a subsample of 71 stars}",
      journal = {\aap},
         year = 2021,
        month = sep,
       volume = {653},
          eid = {A114},
        pages = {A114},
          doi = {10.1051/0004-6361/202140968},
archivePrefix = {arXiv},
       eprint = {2107.03802},
 primaryClass = {astro-ph.EP},
       adsurl = {https://ui.adsabs.harvard.edu/abs/2021A&A...653A.114S}
}

@ARTICLE{Burn2021,
       author = {{Burn}, R. and {Schlecker}, M. and {Mordasini}, C. and {Emsenhuber}, A. and {Alibert}, Y. and {Henning}, T. and {Klahr}, H. and {Benz}, W.},
        title = "{The New Generation Planetary Population Synthesis (NGPPS). IV. Planetary systems around low-mass stars}",
      journal = {\aap},
         year = 2021,
        month = dec,
       volume = {656},
          eid = {A72},
        pages = {A72},
          doi = {10.1051/0004-6361/202140390},
archivePrefix = {arXiv},
       eprint = {2105.04596},
 primaryClass = {astro-ph.EP},
       adsurl = {https://ui.adsabs.harvard.edu/abs/2021A&A...656A..72B}
}

@ARTICLE{Sanchez2024,
       author = {{Sanchez}, M. and {van der Marel}, N. and {Lambrechts}, M. and {Mulders}, G.~D. and {Guerra-Alvarado}, O.~M.},
        title = "{Rocky planet formation in compact disks around M dwarfs}",
      journal = {\aap},
         year = 2024,
        month = sep,
       volume = {689},
          eid = {A236},
        pages = {A236},
          doi = {10.1051/0004-6361/202450350},
archivePrefix = {arXiv},
       eprint = {2406.07760},
 primaryClass = {astro-ph.EP},
       adsurl = {https://ui.adsabs.harvard.edu/abs/2024A&A...689A.236S}
}

@ARTICLE{Kanagawa2015,
       author = {{Kanagawa}, Kazuhiro D. and {Muto}, Takayuki and {Tanaka}, Hidekazu and {Tanigawa}, Takayuki and {Takeuchi}, Taku and {Tsukagoshi}, Takashi and {Momose}, Munetake},
        title = "{Mass Estimates of a Giant Planet in a Protoplanetary Disk from the Gap Structures}",
      journal = {\apjl},
         year = 2015,
        month = jun,
       volume = {806},
       number = {1},
          eid = {L15},
        pages = {L15},
          doi = {10.1088/2041-8205/806/1/L15},
archivePrefix = {arXiv},
       eprint = {1505.04482},
 primaryClass = {astro-ph.EP},
       adsurl = {https://ui.adsabs.harvard.edu/abs/2015ApJ...806L..15K}
}

@ARTICLE{Kanagawa2018,
       author = {{Kanagawa}, Kazuhiro D. and {Tanaka}, Hidekazu and {Szuszkiewicz}, Ewa},
        title = "{Radial Migration of Gap-opening Planets in Protoplanetary Disks. I. The Case of a Single Planet}",
      journal = {\apj},
         year = 2018,
        month = jul,
       volume = {861},
       number = {2},
          eid = {140},
        pages = {140},
          doi = {10.3847/1538-4357/aac8d9},
archivePrefix = {arXiv},
       eprint = {1805.11101},
 primaryClass = {astro-ph.EP},
       adsurl = {https://ui.adsabs.harvard.edu/abs/2018ApJ...861..140K}
}

@ARTICLE{Burn2024,
       author = {{Burn}, Remo and {Mordasini}, Christoph and {Mishra}, Lokesh and {Haldemann}, Jonas and {Venturini}, Julia and {Emsenhuber}, Alexandre and {Henning}, Thomas},
        title = "{A radius valley between migrated steam worlds and evaporated rocky cores}",
      journal = {Nature Astronomy},
         year = 2024,
        month = apr,
       volume = {8},
        pages = {463-471},
          doi = {10.1038/s41550-023-02183-7},
archivePrefix = {arXiv},
       eprint = {2401.04380},
 primaryClass = {astro-ph.EP},
       adsurl = {https://ui.adsabs.harvard.edu/abs/2024NatAs...8..463B}
}

@ARTICLE{Venturini2024,
       author = {{Venturini}, J. and {Ronco}, M.~P. and {Guilera}, O.~M. and {Haldemann}, J. and {Mordasini}, C. and {Miller Bertolami}, M.},
        title = "{A fading radius valley towards M dwarfs, a persistent density valley across stellar types}",
      journal = {\aap},
         year = 2024,
        month = jun,
       volume = {686},
          eid = {L9},
        pages = {L9},
          doi = {10.1051/0004-6361/202349088},
archivePrefix = {arXiv},
       eprint = {2404.01967},
 primaryClass = {astro-ph.EP},
       adsurl = {https://ui.adsabs.harvard.edu/abs/2024A&A...686L...9V}
}

@ARTICLE{Ment2023,
       author = {{Ment}, Kristo and {Charbonneau}, David},
        title = "{The Occurrence Rate of Terrestrial Planets Orbiting Nearby Mid-to-late M Dwarfs from TESS Sectors 1-42}",
      journal = {\aj},
         year = 2023,
        month = jun,
       volume = {165},
       number = {6},
          eid = {265},
        pages = {265},
          doi = {10.3847/1538-3881/acd175},
archivePrefix = {arXiv},
       eprint = {2302.04242},
 primaryClass = {astro-ph.EP},
       adsurl = {https://ui.adsabs.harvard.edu/abs/2023AJ....165..265M}
}

@ARTICLE{Pan2024,
       author = {{Pan}, Mengrui and {Liu}, Beibei and {Johansen}, Anders and {Ogihara}, Masahiro and {Wang}, Su and {Ji}, Jianghui and {Wang}, Sharon X. and {Feng}, Fabo and {Ribas}, Ignasi},
        title = "{Forming giant planets around late-M dwarfs: Pebble accretion and planet-planet collision}",
      journal = {\aap},
         year = 2024,
        month = feb,
       volume = {682},
          eid = {A89},
        pages = {A89},
          doi = {10.1051/0004-6361/202347664},
archivePrefix = {arXiv},
       eprint = {2311.10317},
 primaryClass = {astro-ph.EP},
       adsurl = {https://ui.adsabs.harvard.edu/abs/2024A&A...682A..89P}
}

@ARTICLE{Ogihara2009,
       author = {{Ogihara}, Masahiro and {Ida}, Shigeru},
        title = "{N-Body Simulations of Planetary Accretion Around M Dwarf Stars}",
      journal = {\apj},
         year = 2009,
        month = jul,
       volume = {699},
       number = {1},
        pages = {824-838},
          doi = {10.1088/0004-637X/699/1/824},
archivePrefix = {arXiv},
       eprint = {0904.4543},
 primaryClass = {astro-ph.EP},
       adsurl = {https://ui.adsabs.harvard.edu/abs/2009ApJ...699..824O}
}

@ARTICLE{TESS, author= {{Ricker}, George R. and {Winn}, Joshua N. and {Vanderspek}, Roland and {Latham}, David W. and {Bakos}, G{\'a}sp{\'a}r {\'A}. and {Bean}, Jacob L. and {Berta-Thompson}, Zachory K. and {Brown}, Timothy M. and {Buchhave}, Lars and {Butler}, Nathaniel R. and {Butler}, R. Paul and {Chaplin}, William J. and {Charbonneau}, David and {Christensen-Dalsgaard}, J{\o}rgen and {Clampin}, Mark and {Deming}, Drake and {Doty}, John and {De Lee}, Nathan and {Dressing}, Courtney and {Dunham}, Edward W. and {Endl}, Michael and {Fressin}, Francois and {Ge}, Jian and {Henning}, Thomas and {Holman}, Matthew J. and {Howard}, Andrew W. and {Ida}, Shigeru and {Jenkins}, Jon M. and {Jernigan}, Garrett and {Johnson}, John Asher and {Kaltenegger}, Lisa and {Kawai}, Nobuyuki and {Kjeldsen}, Hans and {Laughlin}, Gregory and {Levine}, Alan M. and {Lin}, Douglas and {Lissauer}, Jack J. and {MacQueen}, Phillip and {Marcy}, Geoffrey and {McCullough}, Peter R. and {Morton}, Timothy D. and {Narita}, Norio and {Paegert}, Martin and {Palle}, Enric and {Pepe}, Francesco and {Pepper}, Joshua and {Quirrenbach}, Andreas and {Rinehart}, Stephen A. and {Sasselov}, Dimitar and {Sato}, Bun'ei and {Seager}, Sara and {Sozzetti}, Alessandro and {Stassun}, Keivan G. and {Sullivan}, Peter and {Szentgyorgyi}, Andrew and {Torres}, Guillermo and {Udry}, Stephane and {Villasenor}, Joel},
        title = "{Transiting Exoplanet Survey Satellite (TESS)}",
      journal = {Journal of Astronomical Telescopes, Instruments, and Systems},
         year = 2015,
        month = jan,
       volume = {1},
          eid = {014003},
        pages = {014003},
          doi = {10.1117/1.JATIS.1.1.014003},
       adsurl = {https://ui.adsabs.harvard.edu/abs/2015JATIS...1a4003R}
}

@ARTICLE{Kokubo1998,
       author = {{Kokubo}, Eiichiro and {Ida}, Shigeru},
        title = "{Oligarchic Growth of Protoplanets}",
      journal = {\icarus},
         year = 1998,
        month = jan,
       volume = {131},
       number = {1},
        pages = {171-178},
          doi = {10.1006/icar.1997.5840},
       adsurl = {https://ui.adsabs.harvard.edu/abs/1998Icar..131..171K}
}

@ARTICLE{Cloutier2020,
       author = {{Cloutier}, Ryan and {Menou}, Kristen},
        title = "{Evolution of the Radius Valley around Low-mass Stars from Kepler and K2}",
      journal = {\aj},
         year = 2020,
        month = may,
       volume = {159},
       number = {5},
          eid = {211},
        pages = {211},
          doi = {10.3847/1538-3881/ab8237},
archivePrefix = {arXiv},
       eprint = {1912.02170},
 primaryClass = {astro-ph.EP},
       adsurl = {https://ui.adsabs.harvard.edu/abs/2020AJ....159..211C}
}

@ARTICLE{Mulders2021,
       author = {{Mulders}, Gijs D. and {Dr{\k{a}}{\.z}kowska}, Joanna and {van der Marel}, Nienke and {Ciesla}, Fred J. and {Pascucci}, Ilaria},
        title = "{Why Do M Dwarfs Have More Transiting Planets?}",
      journal = {\apjl},
         year = 2021,
        month = oct,
       volume = {920},
       number = {1},
          eid = {L1},
        pages = {L1},
          doi = {10.3847/2041-8213/ac2947},
archivePrefix = {arXiv},
       eprint = {2110.02971},
 primaryClass = {astro-ph.EP},
       adsurl = {https://ui.adsabs.harvard.edu/abs/2021ApJ...920L...1M}
}

@INCOLLECTION{Mulders2018,
       author = {{Mulders}, Gijs D.},
        title = "{Planet Populations as a Function of Stellar Properties}",
    booktitle = {Handbook of Exoplanets},
         year = 2018,
       editor = {{Deeg}, Hans J. and {Belmonte}, Juan Antonio},
          eid = {153},
        pages = {153},
          doi = {10.1007/978-3-319-55333-7_153},
       adsurl = {https://ui.adsabs.harvard.edu/abs/2018haex.bookE.153M}
}

@ARTICLE{Banzatti2023,
       author = {{Banzatti}, Andrea and {Pontoppidan}, Klaus M. and {Carr}, John S. and {Jellison}, Evan and {Pascucci}, Ilaria and {Najita}, Joan R. and {Mu{\~n}oz-Romero}, Carlos E. and {{\"O}berg}, Karin I. and {Kalyaan}, Anusha and {Pinilla}, Paola and {Krijt}, Sebastiaan and {Long}, Feng and {Lambrechts}, Michiel and {Rosotti}, Giovanni and {Herczeg}, Gregory J. and {Salyk}, Colette and {Zhang}, Ke and {Bergin}, Edwin A. and {Ballering}, Nicholas P. and {Meyer}, Michael R. and {Bruderer}, Simon and {Jdiscs Collaboration}},
        title = "{JWST Reveals Excess Cool Water near the Snow Line in Compact Disks, Consistent with Pebble Drift}",
      journal = {\apjl},
         year = 2023,
        month = nov,
       volume = {957},
       number = {2},
          eid = {L22},
        pages = {L22},
          doi = {10.3847/2041-8213/acf5ec},
archivePrefix = {arXiv},
       eprint = {2307.03846},
 primaryClass = {astro-ph.EP},
       adsurl = {https://ui.adsabs.harvard.edu/abs/2023ApJ...957L..22B}
}

@ARTICLE{Banzatti2020,
       author = {{Banzatti}, Andrea and {Pascucci}, Ilaria and {Bosman}, Arthur D. and {Pinilla}, Paola and {Salyk}, Colette and {Herczeg}, Gregory J. and {Pontoppidan}, Klaus M. and {Vazquez}, Ivan and {Watkins}, Andrew and {Krijt}, Sebastiaan and {Hendler}, Nathan and {Long}, Feng},
        title = "{Hints for Icy Pebble Migration Feeding an Oxygen-rich Chemistry in the Inner Planet-forming Region of Disks}",
      journal = {\apj},
         year = 2020,
        month = nov,
       volume = {903},
       number = {2},
          eid = {124},
        pages = {124},
          doi = {10.3847/1538-4357/abbc1a},
archivePrefix = {arXiv},
       eprint = {2009.13525},
 primaryClass = {astro-ph.EP},
       adsurl = {https://ui.adsabs.harvard.edu/abs/2020ApJ...903..124B}
}

@ARTICLE{Pinilla2013,
       author = {{Pinilla}, P. and {Birnstiel}, T. and {Benisty}, M. and {Ricci}, L. and {Natta}, A. and {Dullemond}, C.~P. and {Dominik}, C. and {Testi}, L.},
        title = "{Explaining millimeter-sized particles in brown dwarf disks}",
      journal = {\aap},
         year = 2013,
        month = jun,
       volume = {554},
          eid = {A95},
        pages = {A95},
          doi = {10.1051/0004-6361/201220875},
archivePrefix = {arXiv},
       eprint = {1304.6638},
 primaryClass = {astro-ph.EP},
       adsurl = {https://ui.adsabs.harvard.edu/abs/2013A&A...554A..95P}
}

@ARTICLE{Appelgren2023,
       author = {{Appelgren}, J. and {Lambrechts}, M. and {van der Marel}, N.},
        title = "{Disc population synthesis: Decrease in the solid mass reservoir through pebble drift}",
      journal = {\aap},
         year = 2023,
        month = may,
       volume = {673},
          eid = {A139},
        pages = {A139},
          doi = {10.1051/0004-6361/202245252},
       adsurl = {https://ui.adsabs.harvard.edu/abs/2023A&A...673A.139A}
}

@article{Yaptangco2026,
    author  = {Yaptangco and others},
    title   = {},
    journal = {MNRAS},
    year    = {2026},
    note    = {Accepted for publication}
}

@ARTICLE{Valencia2007,
       author = {{Valencia}, Diana and {Sasselov}, Dimitar D. and {O'Connell}, Richard J.},
        title = "{Radius and Structure Models of the First Super-Earth Planet}",
      journal = {\apj},
         year = 2007,
        month = feb,
       volume = {656},
       number = {1},
        pages = {545-551},
          doi = {10.1086/509800},
archivePrefix = {arXiv},
       eprint = {astro-ph/0610122},
 primaryClass = {astro-ph},
       adsurl = {https://scixplorer.org/abs/2007ApJ...656..545V}
}

@ARTICLE{Petigura2017,
       author = {{Petigura}, Erik A. and {Sinukoff}, Evan and {Lopez}, Eric D. and {Crossfield}, Ian J.~M. and {Howard}, Andrew W. and {Brewer}, John M. and {Fulton}, Benjamin J. and {Isaacson}, Howard T. and {Ciardi}, David R. and {Howell}, Steve B. and et al.},
        title = "{Four Sub-Saturns with Dissimilar Densities: Windows into Planetary Cores and Envelopes}",
      journal = {\aj},
         year = 2017,
        month = apr,
       volume = {153},
       number = {4},
          eid = {142},
        pages = {142},
          doi = {10.3847/1538-3881/aa5ea5},
archivePrefix = {arXiv},
       eprint = {1702.00013},
 primaryClass = {astro-ph.EP},
       adsurl = {https://scixplorer.org/abs/2017AJ....153..142P}
}

@ARTICLE{Mayor2011,
       author = {{Mayor}, M. and {Marmier}, M. and {Lovis}, C. and {Udry}, S. and {S{\'e}gransan}, D. and {Pepe}, F. and {Benz}, W. and {Bertaux}, J. -L. and {Bouchy}, F. and {Dumusque}, X. and {Lo Curto}, G. and {Mordasini}, C. and {Queloz}, D. and {Santos}, N.~C.},
        title = "{The HARPS search for southern extra-solar planets XXXIV. Occurrence, mass distribution and orbital properties of super-Earths and Neptune-mass planets}",
      journal = {arXiv e-prints},
         year = 2011,
        month = sep,
          eid = {arXiv:1109.2497},
        pages = {arXiv:1109.2497},
          doi = {10.48550/arXiv.1109.2497},
archivePrefix = {arXiv},
       eprint = {1109.2497},
 primaryClass = {astro-ph.EP},
       adsurl = {https://ui.adsabs.harvard.edu/abs/2011arXiv1109.2497M}
}

@ARTICLE{Sanchez2022,
       author = {{S{\'a}nchez}, Mariana B. and {de El{\'\i}a}, Gonzalo C. and {Downes}, Juan Jos{\'e}},
        title = "{Gas disk interactions, tides and relativistic effects in the rocky planet formation at the substellar mass limit}",
      journal = {\aap},
         year = 2022,
        month = jul,
       volume = {663},
          eid = {A20},
        pages = {A20},
          doi = {10.1051/0004-6361/202142304},
archivePrefix = {arXiv},
       eprint = {2203.13389},
 primaryClass = {astro-ph.EP},
       adsurl = {https://ui.adsabs.harvard.edu/abs/2022A&A...663A..20S}
}

@ARTICLE{Bitsch2018,
       author = {{Bitsch}, Bertram and {Morbidelli}, Alessandro and {Johansen}, Anders and {Lega}, Elena and {Lambrechts}, Michiel and {Crida}, Aur{\'e}lien},
        title = "{Pebble-isolation mass: Scaling law and implications for the formation of super-Earths and gas giants}",
      journal = {\aap},
         year = 2018,
        month = apr,
       volume = {612},
          eid = {A30},
        pages = {A30},
          doi = {10.1051/0004-6361/201731931},
archivePrefix = {arXiv},
       eprint = {1801.02341},
 primaryClass = {astro-ph.EP},
       adsurl = {https://ui.adsabs.harvard.edu/abs/2018A&A...612A..30B}
}

@ARTICLE{LJM2014,
       author = {{Lambrechts}, M. and {Johansen}, A. and {Morbidelli}, A.},
        title = "{Separating gas-giant and ice-giant planets by halting pebble accretion}",
      journal = {\aap},
         year = 2014,
        month = dec,
       volume = {572},
          eid = {A35},
        pages = {A35},
          doi = {10.1051/0004-6361/201423814},
archivePrefix = {arXiv},
       eprint = {1408.6087},
 primaryClass = {astro-ph.EP},
       adsurl = {https://ui.adsabs.harvard.edu/abs/2014A&A...572A..35L}
}

@ARTICLE{LJ2014,
       author = {{Lambrechts}, M. and {Johansen}, A.},
        title = "{Forming the cores of giant planets from the radial pebble flux in protoplanetary discs}",
      journal = {\aap},
         year = 2014,
        month = dec,
       volume = {572},
          eid = {A107},
        pages = {A107},
          doi = {10.1051/0004-6361/201424343},
archivePrefix = {arXiv},
       eprint = {1408.6094},
 primaryClass = {astro-ph.EP},
       adsurl = {https://ui.adsabs.harvard.edu/abs/2014A&A...572A.107L}
}

@ARTICLE{OL2018,
       author = {{Ormel}, Chris W. and {Liu}, Beibei},
        title = "{Catching drifting pebbles. II. A stochastic equation of motion for pebbles}",
      journal = {\aap},
         year = 2018,
        month = aug,
       volume = {615},
          eid = {A178},
        pages = {A178},
          doi = {10.1051/0004-6361/201732562},
archivePrefix = {arXiv},
       eprint = {1803.06150},
 primaryClass = {astro-ph.EP},
       adsurl = {https://ui.adsabs.harvard.edu/abs/2018A&A...615A.178O}
}

\begin{appendix} 
\label{sec:appendix}
\section{Simulated planetary architectures}

For completeness, we present the final planetary system architectures in terms of final planetary mass and semi-major axis for all the simulated planetary systems. Since the planets remain on nearly circular and coplanar orbits in their final configurations, the figure provides a clear view of the mass–distance distribution. We also include the architectures corresponding to an initial pebble mass of $M_{\rm {peb}}=6$\,M$_\oplus$, which correspond to the systems formed in our previous study on cold giant planet formation \citep{Sanchez2026}.

\begin{figure}
    \centering
    \includegraphics[width=0.75\linewidth]{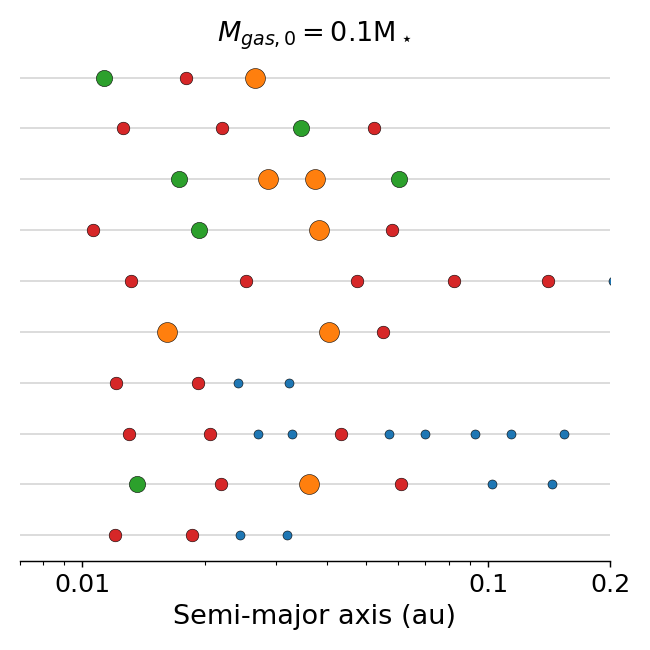}\\
     \includegraphics[width=0.75\linewidth]{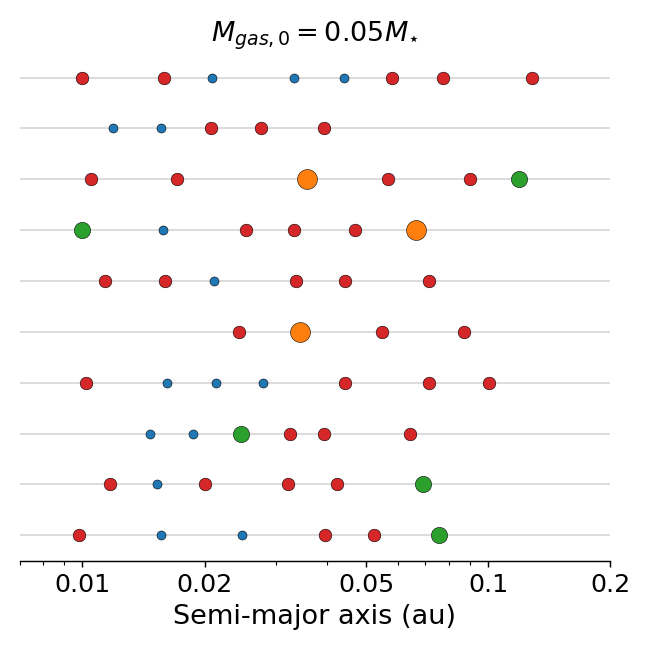}\\
      \includegraphics[width=0.75\linewidth]{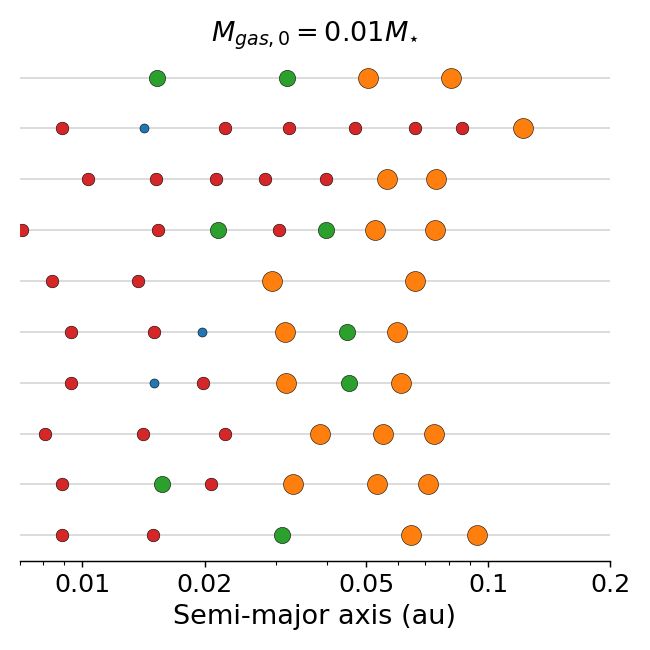}\\
    \caption{Final semi-major axes of planetary systems at 50\,Myr for different initial gas-disk masses: $M_{\rm{gas}} = 10$, 5, and 1 \,M$_{\rm{Jup}}$, corresponding to 10$\%$, 5$\%$, and 1$\%$ of the stellar mass, respectively. Planets are shown by category using distinct colors and sizes: sub-Earths (blue), Earth-mass (red), super-Earths (green), Neptune-mass (orange), sub-Saturns (violet), and cold Giants (black).}
    \label{fig:Arq-Mgas}
\end{figure}

Figure~\ref{fig:Arq-Mgas} shows the final planetary masses and semi-major axes of the systems formed with initial gas disk masses of 1, 5, and 10\,M$_{\rm Jup}$, assuming an initial pebble mass $M_{\rm{peb}}=10$\,M$_\oplus$ and embryos initially located within 2~au. Our results show that planetary multiplicity increases as the initial gas mass decreases. For massive disks ($M_{\rm { gas}}\geq5$\,M$_{\rm Jup}$), there is no correlation between planetary mass and distance from the star. However, in the low-mass disk scenario ($M_{\rm {gas}}=1$\,M$_{\rm {Jup}}$), more massive planets tend to form farther from the star. The more massive disks successfully reproduce the formation of compact, multi-planetary systems composed of sub-Earth and Earth-mass planets.

\begin{figure*}
\centering
    \includegraphics[width=0.33\linewidth]{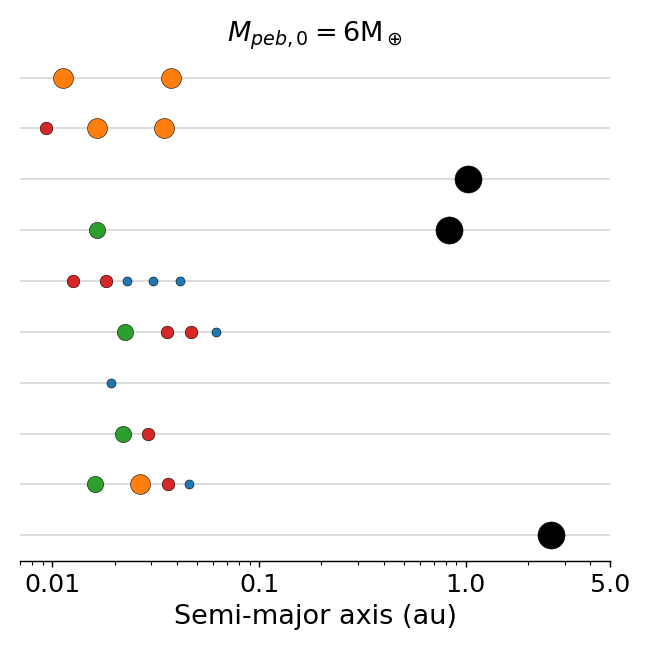}
    \includegraphics[width=0.33\linewidth]{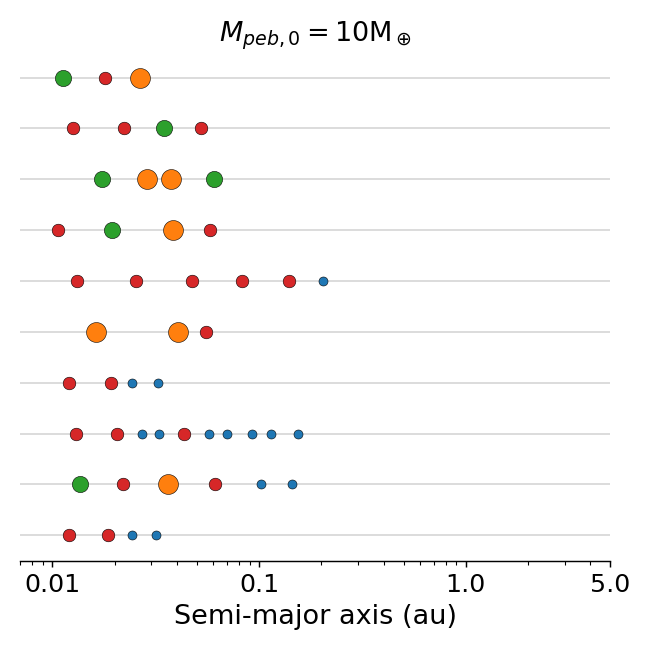}
    \includegraphics[width=0.33\linewidth]{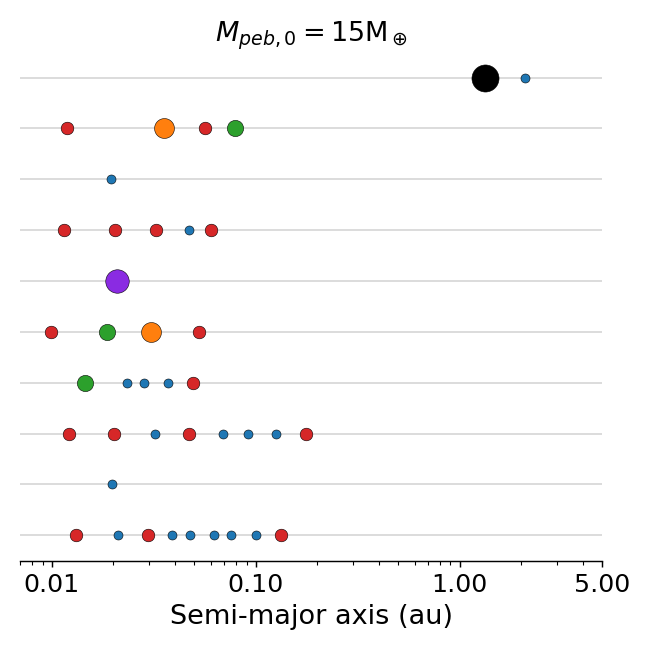}\\
     \includegraphics[width=0.35\linewidth]{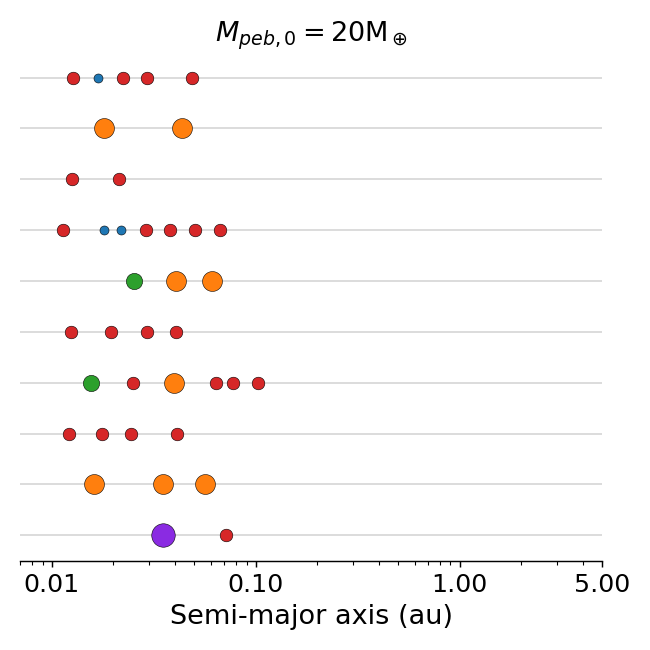}
    \includegraphics[width=0.35\linewidth]{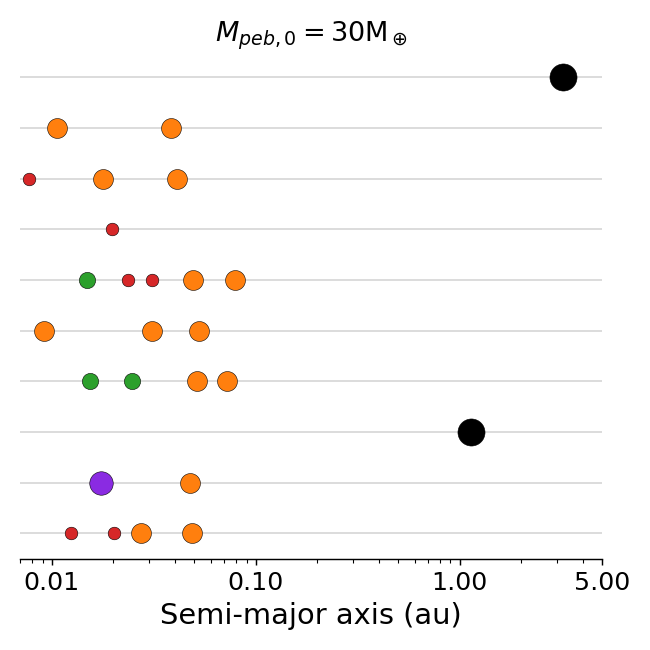}
    \caption{Final semi-major axes of planetary systems at 50\,Myr for different initial pebble masses: $M_{\rm{peb}} =$ 6, 10, 15, 20, and 30\,M$_\oplus$, within a 30 au dust disk. Planets are shown by category using distinct colors and sizes as Fig. \ref{fig:Arq-Mgas}.}
    \label{fig:Arq-Mpeb}
\end{figure*}

Figure~\ref{fig:Arq-Mpeb} shows the architectures for all simulations associated with different initial pebble masses, assuming an initial gas mass of $M_{\rm{gas}}=10$\,M$_{\rm{Jup}}$, and embryos initially located within 2\,au. In systems where the planetary masses remain below $M_{\rm p}<66$\,M$_\oplus$, the configurations are compact, with all planets located within 0.2\,au. Considering the system multiplicity, Earth-mass multi-planetary systems form only when the initial pebble mass is $M_{\rm peb}<20$\,M$_\oplus$. Isolated cold giant planets, with final masses between 100 and 300\,M$_{\oplus}$ are located between 1 and 5\,au.

\begin{figure*}
    \centering
    \includegraphics[width=0.33\linewidth]{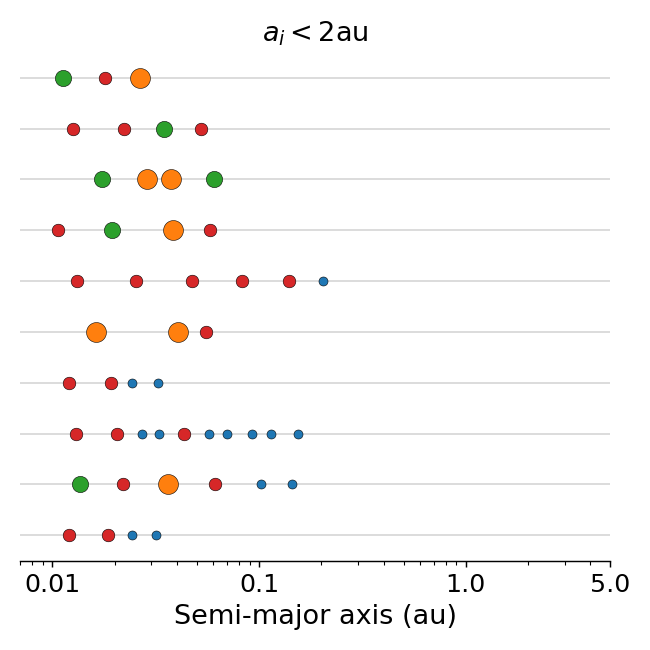}
     \includegraphics[width=0.33\linewidth]{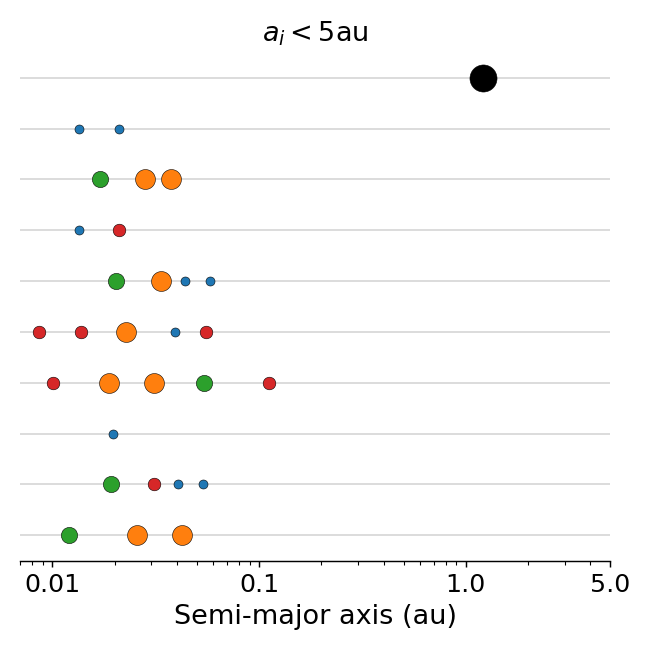}
      \includegraphics[width=0.33\linewidth]{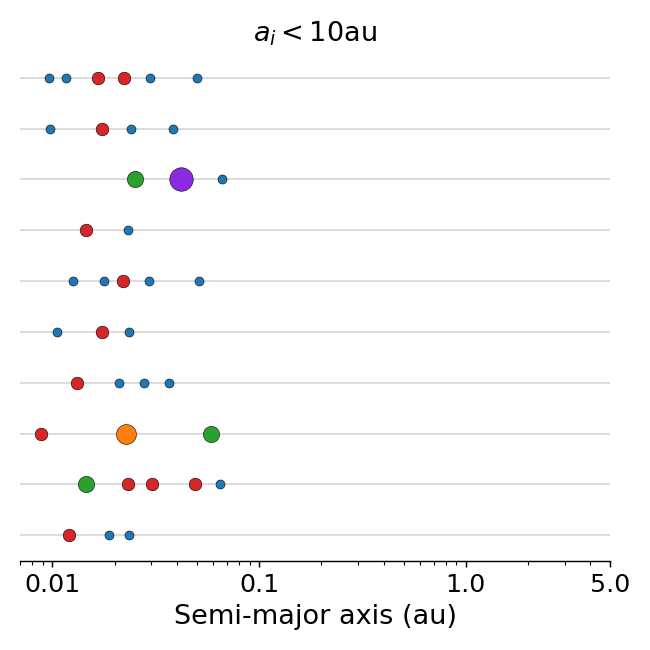}
    \caption{Final semi-major axes of planetary systems at 50\,Myr for different initial planetary embryos distributions: $a_{\rm{i}} < 2$, 5, and 10\,au. Planets are shown by category using distinct colors and sizes as Fig. \ref{fig:Arq-Mgas}.}
    \label{fig:Arq-Inita}
\end{figure*}

Figure~\ref{fig:Arq-Inita} shows the final planetary masses as a function of their distance from the star for different initial embryo distributions, assuming $M_{\rm{peb}}=10$\,M$_\oplus$ and $M_{\rm{gas}}=10$\,M$_{\rm{Jup}}$. Extending the embryo distribution up to 10\,au increase the number of multi-planetary systems composed of sub-Earth and Earth-mass planets, due to less planet-planet collisions.

We note that in all simulations producing compact multi-planetary systems, the orbital spacing between planets leads to outcomes consistent with \cite{Sanchez2024}. As shown in that work, the period ratios of adjacent planets do not reproduce the observed spacing in the 3–10 ratio range. This discrepancy may arise from the lack of long-term (several gigayears) integrations in our models, during which additional dynamical evolution and late collisions could occur, particularly in systems with near-commensurable orbits. Alternatively, from an observational perspective, this mismatch may reflect incompleteness in current surveys, where planets could remain undetected due to observational biases and limited signal-to-noise in radial velocity or transit surveys.

Regarding the orbital periods of the innermost planets, we recover results consistent with \cite{Sanchez2024}, as none 
of the simulated systems produce planets with periods in the 3--10\,day range. In this work, we assume the same fixed inner edge of the disk at 0.02\,au. However, a recent study \citep{Saphira2026} have shown that both the location and temporal evolution of the disk inner edge play a key role in setting the orbital period of the innermost planet. Therefore, incorporating an inward-evolving inner edge of the gas disk, potentially coupled with different initial stellar rotation periods, may help to better reproduce the observed distribution of innermost planets.

\end{appendix}

\end{document}